%% file: paper.tex
\documentclass[twocolumn]{aastex701}
\usepackage[utf8]{inputenc}
\usepackage{amsmath}
\usepackage{natbib}
\usepackage{bm}
\usepackage{multirow}
\usepackage{comment}
\usepackage{paralist}
 \usepackage{mathtools}

\newcommand{\p}{\partial}

\newcommand{\ii}{\mathrm{i}}
\newcommand{\C}{\mathcal{C}^\lambda}

\newcommand{\avg}[1]{\langle{#1}\rangle}

\newcommand{\zhat}{\hat{z}}

\newcommand{\real}[1]{\operatorname{Re}\left(#1\right)}
\newcommand{\reynolds}{\operatorname{Re}}
\newcommand{\peclet}{\operatorname{Pe}}
\newcommand{\nrsq}{\mathcal{N}^2}

\newcommand{\taus}{\tau_\mathrm{s}}

\newcommand{\w}{ \widetilde{W}}

\newcommand{\bmv}{\bm{v}}
\newcommand{\bmu}{\bm{u}}

\newcommand{\xhat}{\hat{\bm{x}}}
\newcommand{\yhat}{\hat{\bm{y}}}

\newcommand{\kappaT}{\kappa_\mathrm{T}}
\newcommand{\sbar}{\overline{\sigma}}
\newcommand{\vprime}{\bm{v}^\prime}
\newcommand{\vxprime}{v_x^\prime}
\newcommand{\vyprime}{v_y^\prime}
\newcommand{\vzprime}{v_z^\prime}
\newcommand{\rossby}{\operatorname{Ro}}

\defcitealias{teed21}{TL21}

\shorttitle{Convective overstability}
\shortauthors{Lin and Lehmann}

\begin{document}

\title{Locally global simulations of the convective overstability}

\author[0000-0002-8597-4386]{Min-Kai Lin}
\email{mklin@asiaa.sinica.edu.tw}
\affiliation{Institute of Astronomy and Astrophysics, Academia Sinica, Taipei City, 10617, Taiwan, R.O.C.}
\affiliation{Physics Division, National Center for Theoretical Sciences, Taipei City, 10617, Taiwan, R.O.C.}
\affiliation{Tsung-Dao Lee Institute, Shanghai Jiao Tong University, Shanghai, P.R.C.}
\affiliation{{School of Natural Sciences, Institute for Advanced Study, 1 Einstein Drive, New Jersey 08540, USA}}

\author[0000-0002-0496-3539]{Marius Lehmann}
\email{mlehmann@asiaa.sinica.edu.tw}
\affiliation{Department of Physics and Astronomy, Iowa State University, Ames, IA 50010, USA}
\affiliation{Institute of Astronomy and Astrophysics, Academia Sinica, Taipei City, 10617, Taiwan, R.O.C.}

\begin{abstract}
The convective overstability (COS) is a hydrodynamic instability in the midplane of protoplanetary disks driven by a negatively squared radial buoyancy frequency ($N_r^2<0$), combined
with finite thermal relaxation. It has been suggested that the COS can promote planetesimal formation by generating dust-trapping zonal flows and vortices. However, most COS models assume an unstable disk profile throughout the computational domain, a condition unlikely to hold over extended regions in a real disk. Instead, $N_r^2$ is typically positive in the midplane, but it may be interrupted at localized features such as gap edges. To address this, we simulate the COS in a \textit{locally global} model: a compressible
shearing box initialized with customized profiles of $N_r^2$ that evolve self-consistently. We complement these with selected Boussinesq models to isolate the role
of compressibility. For a uniformly unstable disk with constant $N_r^2=-0.05\Omega^2$, where $\Omega$ is the orbital frequency, axisymmetric runs show that compressibility reduces the amplitude of zonal and elevator flows. In three dimensions, strong vortices form for moderate thermal diffusion rates with P\'{e}clet number $\peclet=10$, which produce a {kinematic Reynolds stress $\alpha$ a few times $10^{-3}$}. In models where $N_r^2<0$ is localized in a gap embedded in an otherwise stable disk with $N_r^2>0$, we find vortex formation only for sufficiently deep or wide gaps. However, {these vortices generally do not present true pressure maxima, in which case dust-trapping is expected  to compete against radial drift.}
{Our results suggest that COS-assisted planetesimal formation may be less efficient than implied by models where $N_r^2<0$ everywhere.}
\end{abstract}

\section{Introduction}\label{intro}
Planets are formed in gaseous protoplanetary disks (PPDs) around young stars \citep{drazkowska23}. Gas dynamics in PPDs play a fundamental role in growing dust grains into planetesimals and protoplanets, and in the subsequent evolution of planetary systems through disk-planet interaction \citep{paardekooper23}.

More specifically, small-scale turbulent stirring of pebbles and their trapping by large-scale flow structures, such as vortices and pressure bumps, can impede or facilitate planetesimal formation, respectively \citep{johansen14}. Furthermore, turbulence may mitigate rapid inward migration and the loss of protoplanets \citep{nelson04,baruteau11c,wu24b}, while vortices can scatter protoplanets, complicating their orbital migration \citep{li09,lin10,mcnally19,lehmann26}. Understanding the nature of turbulence and flow structures in PPDs is therefore essential.

PPDs are weakly ionized \citep{lesur20}, which allows for purely hydrodynamic instabilities to manifest \citep{lesur23}. Several mechanisms have recently been studied, including the Vertical Shear Instability \citep[VSI,][]{nelson13,barker15,lin15}, the Convective Overstability \citep[COS,][]{klahr14,lyra14,latter16}, and the Zombie Vortex Instability \citep[][]{marcus13,marcus15,barranco2018}. Their occurrence generally depends on the disk's radial and vertical structure, its thermal response, and the spatial structure of the perturbations under consideration \citep{lehmann23, klahr26a, klahr26b}.

In this work, we focus on the COS. This is an overstability of inertial waves as fluid parcels exchange heat with the surrounding disk and undergo buoyant accelerations that amplify oscillation amplitudes. In the disk midplane, the COS requires a radial disk profile such that the squared buoyancy frequency is
\begin{align}
N_r^2 \equiv -\frac{1}{\gamma\rho }\frac{\p P}{\p r}\frac{\p S}{\p r} < 0,\label{Nr2_def}
\end{align}
where $P$ is the gas pressure, $\rho$ is the gas density, $S \equiv \ln{\left(P/\rho^\gamma\right)}$ is the dimensionless entropy, $\gamma$ is the adiabatic index, and $r$ is the cylindrical radius from the star. Growth rates are maximized when the gas thermal or cooling timescale is comparable to the orbital timescale. The latter condition may apply to several au \citep{lyra19}, making it directly relevant to planet formation and evolution.

The COS has mostly been studied in local disk models
(\citealp{raettig15,raettig21,lyra24, teed21}, hereafter \citetalias{teed21}; \citealp{lin25}).
These show that the COS can produce zonal flows and vortices that trap dust and aid planetesimal formation. Here, the effect of an unstable $N_r^2$ is treated as a fixed, uniform driving term that is independent of the evolving gas dynamics. These radially buoyant local models can be incompressible or compressible, but only the former can be rigorously derived from the global disk equations in the so-called Boussinesq approximation \citep{latter17b}. In contrast, gas compressibility is necessary to correctly capture spiral density waves and angular momentum transport.
To overcome these limitations, we recently carried out unstratified global cylindrical compressible simulations of COS-active disks \citep{lehmann24,lehmann25,lehmann26}, which confirmed basic local results. However, we also found that the COS can significantly modify the underlying disk profile and that the instability can be non-local.  Specifically, \citet{lehmann24} found that applying damping zones near the radial boundaries can suppress the COS, even though most of the disk meets the instability criteria.

\cite{lehmann24} considered one model where $N_r^2<0$ only in a finite annulus within an otherwise $N_r^2>0$ disk, and found that COS activity can still overshoot into the apparently stable exterior regions with $N_r^2>0$. This setup is arguably more realistic than having $N_r^2<0$ throughout the domain (as in local models), since such a condition usually corresponds to flat or rising density profiles, which may not hold across extended regions of the disk \citepalias{teed21}. This motivates a detailed study of the COS in non-smooth disks.

In this work, we adopt a \textit{locally global} approach that combines the convenience of local models with the natural inclusion of buoyancy and compressibility in global models. Specifically, we retain the Cartesian shearing-box geometry, but
feature precise initial buoyancy frequency profiles that evolve self-consistently, enabling controlled numerical experiments. A similar strategy was employed by \cite{lesur10} to simulate the Sub-critical Baroclinic Instability (SBI) --- a non-linear counterpart of the COS  \citep{peterson07a,peterson07b}.

This paper is organized as follows. In \S\ref{model}, we present the basic equations describing our locally global compressible model and a complementary fully local Boussinesq model.
We describe our numerical methods in \S\ref{numerical_methods}. In \S\ref{results_constN}, we present axisymmetric and three-dimensional (3D) simulations with a constant and negative $N_r^2$, focusing on the comparison between compressible and Boussinesq models and the dependence on thermal diffusion. In \S\ref{results_gap}, we examine disks containing a finite buoyancy gap embedded in an otherwise stable region, and examine their linear stability and propensity for vortex formation. We find that both  compressibility and stable disk regions weaken the COS, suggesting that previous models may overestimate the COS's impact. We discuss the implications of our results for planetesimal formation in \S\ref{discussion} and summarize in \S\ref{summary}.

\input{model}
\input{results}
\input{summary}

\begin{acknowledgments}
This work is supported by the National Science and Technology Council (grants 114-2112-M-001-018-, 115-2112-M-001-007-, 114-2124-M-002-003-, 115-2124-M-002-014-{, 115-2918-I-001-001-}), an Academia Sinica Career Development Award (AS-CDA-110-M06), and an Academia Sinica Grand Challenge Seed Program (AS-GCS-115-M02). {ML acknowledges support from the National Science Foundation under Grant No.\ 2407762.} Simulations were performed on the Kawas cluster at ASIAA, the Academia Sinica Grid Computing clusters, and the National Center for High-performance Computing (NCHC). We thank NCHC for providing computational and storage resources. {MKL thanks the Tsung-Dao Lee Institute for its hospitality, and an anonymous donor for support during the 2026--2027 academic year at the Institute for Advanced Study, where parts of this work were completed.  We are grateful to Wladimir Lyra for a constructive report that led to substantial improvements and clarifications.}
\end{acknowledgments}

\appendix \label{appendix}
\input{appendix}

\bibliographystyle{aasjournalv7}
\bibliography{ref}

\end{document}

%% file: model.tex
\section{Basic equations}\label{model}
 We consider a 3D PPD orbiting a star of mass $M_*$ with cylindrical coordinates $(r,\phi,z)$ centered on the star. The gas has density $\rho$, pressure $P$, and {constant adiabatic index $\gamma = 7/5$}. We assume an ideal gas with $P=\mathcal{R}\rho T = (\gamma-1)e$, where $\mathcal{R}$ is the gas constant, $T$ is the temperature, and $e$ is the internal energy density. We neglect self-gravity, magnetic fields, and dust.

 {We assume an underlying source of turbulence provides an effective floor viscosity with an equivalent alpha parameter of $\alpha_\mathrm{visc}=10^{-5}$ (see \S\S\ref{viscosity_model} and \ref{parameters}). This is needed for numerical stability in spectral simulations, but we also include it in grid simulations
 for a fair comparison between codes and with \citetalias{teed21}'s viscous models.}

\subsection{Locally global compressible model}

We adapt the shearing box framework \citep{goldreich65} to focus on a small disk patch centered at a fiducial radius $r_0$ in the midplane, $(r_0, \phi_0 - \Omega_0 t, 0)$, where $\Omega_0\equiv \sqrt{GM_*/r_0^3}$ is the local Keplerian frequency and $G$ is the gravitational constant. For clarity, we drop the subscript zero hereafter. Cartesian coordinates $(x,y,z)$ in the box correspond to the radial, azimuthal, and vertical directions of the global disk. We ignore the vertical component of stellar gravity and consider an unstratified disk.

The governing gas equations are:
\begin{align}
    &\frac{\p\rho}{\p t} + \nabla\cdot\left(\rho\bm{v}\right) = 0 \label{eq_mass},\\
    &\frac{\p\bmv}{\p t} + \bmv\cdot\nabla\bmv = 3 \Omega^2 x \xhat - 2\Omega\zhat\times\bmv - \frac{\nabla P}{\rho} + \frac{\nabla\cdot\bm{\mathcal{T}}}{\rho}\label{eq_motion}, \\
        &\frac{\p e}{\p t} + \nabla\cdot\left(e\bmv\right) = -P\nabla\cdot\bmv + \kappaT\nabla^2T^\prime + Q_\mathrm{visc}^\prime \label{eq_energy},
\end{align}
where $\bm{v}$ is the total gas velocity in the box, $\kappaT$ is the constant thermal diffusion coefficient, and $^\prime$ denotes deviations from the equilibrium value (not necessarily small), derived below. The viscous stress tensor $\bm{\mathcal{T}}$ and the associated heating term $Q_\mathrm{visc}^\prime$ are described in \S\ref{viscosity_model}.

In our model, thermal diffusion acts on temperature perturbations rather than the total temperature, so we can construct equilibria with a prescribed buoyancy profile; see below. This approach is equivalent to introducing a steady sink to balance heat fluxes to achieve thermal equilibrium.

For reference, the corresponding temperature equation is
\begin{align}
         &\frac{\p T}{\p t} + \bmv\cdot\nabla T + (\gamma-1)T\nabla\cdot\bmv \notag \\ &= \frac{\mu(\gamma-1)}{\mathcal{R}\rho}\left(\kappaT\nabla^2 T^\prime + Q_\mathrm{visc}^\prime\right).
\end{align}

\subsection{Equilibrium}
The standard shearing box equilibrium consists of horizontally uniform density and pressure fields, in which case there can be no radial buoyancy effects. Here, we seek steady, axisymmetric equilibrium states with only azimuthal flow and non-uniform radial density and pressure equilibrium distributions to produce desired radial buoyancy profiles.

To do so, we first define the local buoyancy frequency similarly to the global one,
\begin{align}
    N^2 \equiv -\frac{1}{\rho}\frac{\p P}{\p x}\left(\frac{1}{\gamma}\frac{\p\ln{P}}{\p x} - \frac{\p\ln{\rho}}{\p x}\right),\label{local_nsq}
\end{align}
with the dimensionless equivalent
\begin{align}
    \mathcal{N}^2 \equiv \frac{N^2}{\Omega^2}.
\end{align}
We shall use $\mathcal{N}$, $N$, and $N_r$ interchangeably.

Next, we write the total velocity as
\begin{align}
    \bmv  = \bmu - \frac{3}{2}\Omega x\yhat,
\end{align}
{where $\bmu$ is the deviation from the linearized Keplerian shear flow. For reference, the squared epicycle frequency is  $\kappa^2~=~\Omega^2 + 2\Omega \p_x u_y$.}

From Eq. \ref{eq_motion}, we have, in equilibrium,
\begin{align}
    0 = 2\Omega u_y - \frac{1}{\rho}\frac{dP}{dx}.\label{eqm_geostrophic}
\end{align}
Our goal is to specify $\mathcal{N}^2(x)$ and obtain the corresponding $P(x)$ and $\rho(x)$ profiles. To this end, we write
\begin{align}
    u_y = -\eta(x) r \Omega, \label{eqm_uy_assumption}
\end{align}
where $\eta(x)$ is a dimensionless measure of sub-Keplerian flow, and assume
\begin{align}
    \eta(x) \equiv \frac{\eta_0}{c_{s0}^2}\frac{P}{\rho},\label{eqm_eta_model}
\end{align}
where $\eta_0$ is a constant input parameter, and $c_{s0}\equiv \sqrt{P_0/\rho_0}$ is the initial isothermal sound-speed at $x=0$. For convenience, we also write $c_{s0} \equiv H\Omega$, where $H$ is a characteristic scale height.

Combining Eqs. \ref{eqm_geostrophic}, \ref{eqm_uy_assumption}, \ref{eqm_eta_model}, and solving for the pressure profile yields
\begin{align}
    P(s) = P_0 \exp{\left(-2\Pi s \right)}. \label{eqm_pressure}
\end{align}
where the normalized coordinate
\begin{align}
    s \equiv \frac{x}{H},
\end{align}
and
\begin{align}
    \Pi \equiv \frac{\eta_0R}{H} \equiv \frac{\eta_0}{h}
\end{align}
is a reduced pressure gradient parameter, with $h\equiv H/R$ being a characteristic aspect ratio. We assume $\Pi >0$, so the pressure declines outward, which is typical for PPDs.

We insert Eq. \ref{eqm_pressure} in Eq. \ref{local_nsq} to obtain an equation for $\mathcal{V} \equiv \rho_0/\rho$:
\begin{align}
    \frac{d\mathcal{V} }{ds} - \frac{2\Pi}{\gamma}\mathcal{V}  = \frac{\mathcal{N}^2}{2\Pi}\exp{\left(2\Pi s \right)}.\label{chi_ode}
\end{align}
The general solution is
\begin{align}
    \mathcal{V}  (s) = \exp{\left(\frac{2\Pi s}{\gamma}\right)}\left[ 1 + \frac{f(s)}{2\Pi }\right],
\end{align}
where
\begin{align}
     f(s) & \equiv \int_0^s\mathcal{N}^2(\zeta)\exp{\left(b\zeta\right)}d\zeta,\label{fs_expression}\\
     b & \equiv 2\Pi\left(1 - \frac{1}{\gamma}\right). \label{fs_bdef}
\end{align}
The explicit expression for $\rho(s)$ is
\begin{align}
    \rho(s) = \frac{2\Pi \rho_0}{2\Pi + f(s)}\exp{\left(-\frac{2\Pi}{\gamma}s\right)}.
\end{align}
{We require $f(s) + 2\Pi > 0 $ to keep the density positive and finite}.  Since we need $\mathcal{N}^2<0$ (at least somewhere) to trigger the COS, $f(s)$ can become increasingly negative {as $s$ increases}. This can limit the above equilibrium solutions to a finite domain, particularly for constant $\nrsq$ models.

The above procedure yields convenient analytic pressure and density profiles for the buoyancy frequency profile below. By construction, the velocity profile ($u_y$) is smooth, which prevents shear-type instabilities, such as the Rossby Wave Instability \citep[RWI,][]{lovelace99,li00}, from complicating results.

However, our choice is not unique. Instead, one could explicitly specify $\eta(x)$, which is equivalent to the radial temperature profile, and solve a non-linear ordinary differential equation (ODE) for $P(x)$ through Eq. \ref{local_nsq} for a given $N^2(x)$, and then deduce $u_y(x)$ from Eq. \ref{eqm_geostrophic}. For gap profiles in $N^2(x)$, this will likely produce bumps in the shear, pressure, and density profiles as well, potentially triggering the RWI from the outset.

\subsection{Buoyancy profile}\label{buoyancy_profile}
We consider a general gap profile for $\mathcal{N}^2$ of the form:

\begin{align}
    \nrsq(s) = \nrsq_\infty - \left(\nrsq_\infty - \nrsq_0\right)\exp{\left(-\frac{s^2}{2D^2}\right)},
\end{align}
where $\nrsq_\infty$ is the constant buoyancy frequency as $|s|\to\infty$, $\nrsq_0$ is the buoyancy frequency at $s=0$, and $D$ is the dimensionless width of the buoyancy dip. For this profile, Eq. \ref{fs_expression} evaluates to
\begin{align}
    f(s) =& \frac{\nrsq_\infty}{b}\left[\exp{(b s)} - 1\right]\notag\\
        &-\sqrt{\frac{\pi}{2}}\left(\nrsq_\infty - \nrsq_0\right)D\exp{\left(\frac{b^2D^2}{2}\right)}\notag\\
        &\phantom{-}\times\left[\operatorname{erf}\left(\frac{bD}{\sqrt{2}}\right) - \operatorname{erf} \left(\frac{bD^2-s}{\sqrt{2}D}\right)\right],\label{f_s_explicit}
\end{align}
where $\operatorname{erf}(\tau)$ is the error function. {A constant buoyancy profile is obtained by setting $\mathcal{N}_0 = \mathcal{N}_\infty$.}

{Fig. \ref{f_s_example} shows the function $f(s)$ for both constant and gap $\mathcal{N}^2$ profiles (blue and orange, respectively) using fiducial parameter values given in \S\ref{parameters}. For constant $\mathcal{N}^2$,
$f = -2\Pi$ at
\begin{align}
    \frac{x_*}{H} = \frac{1}{b}\ln{\left(1 - \frac{2\Pi b}{\mathcal{N}^2}\right)} \quad \text{(const. $\mathcal{N}^2$)},
\end{align}
where the corresponding density diverges. For our fiducial, constant $\mathcal{N}^2$ setup below, this limits $x<x_*\simeq 3.6H$, while there is no limit on the minimum $x$.

For non-uniform $\mathcal{N}^2$, $x_*$ generally needs to be determined numerically, if it exists. However, the gap profiles we simulate have $f+2\Pi>0$, and the density is positive and finite for all finite $|x|$.

\begin{figure}
    \centering
    \includegraphics[width=\linewidth]{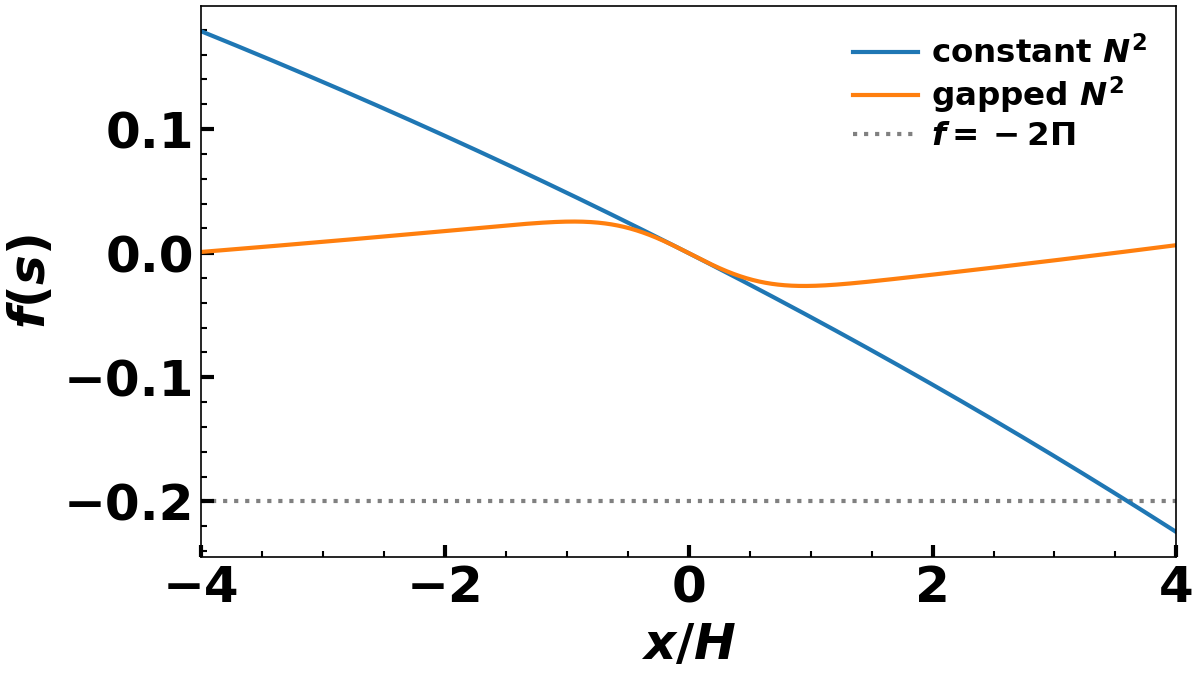}
    \caption{{The function $f(s)$, where $s=x/H$, defined by Eq. \ref{fs_expression} and evaluated for constant and gap buoyancy profiles (blue and orange, respectively), as given by Eq. \ref{f_s_explicit} with $\mathcal{N}_0^2=-0.05$, $\mathcal{N}_\infty^2=-0.05$ or $+0.01$, $D=0.5$, and $\Pi = 0.1$. The horizontal dashed line marks $f=-2\Pi$, where the corresponding density diverges.}
    \label{f_s_example}}
\end{figure}
}

\subsection{Viscosity profile}\label{viscosity_model}
The components of the viscous stress tensor $\bm{\mathcal{T}}$ are
\begin{align}
    \mathcal{T}_{ij} = \eta_\mathrm{visc}\left(\p_iv_j + \p_j v_i  - \frac{2}{3}\delta_{ij}\nabla\cdot\bmv\right),
\end{align}
where $\eta_\mathrm{visc}$ is the dynamical viscosity.
For the aforementioned pressure, density, and velocity fields to remain in dynamical equilibrium, we require $\mathcal{T}_{xy}$ to be a constant initially. We use this constraint to set
\begin{align}
    \eta_\mathrm{visc}(x) = \frac{\rho_0 \nu \left(\p_x v_y\right)_0}{\p_x v_y},
\end{align}
where $\nu$ is a constant kinematic viscosity and subscript $0$ denotes evaluation at $x=0$.
The explicit expression for $\p_x v_y$ is
\begin{align}
    \frac{d v_y}{d x} = \frac{d u_y}{d x} - \frac{3}{2}\Omega.
\end{align}
Using Eqs. \ref{eqm_uy_assumption} and \ref{eqm_eta_model}, we have
\begin{align}
    \frac{d u_y}{d x} = - \frac{\Pi}{c_{s0}} \left[\frac{1}{\rho}\frac{d P}{d x} + P\frac{d}{dx}\left(\frac{1}{\rho}\right)\right].
\end{align}
An alternative expression for $\p_x u_y$ can be obtained by utilizing Eq. \ref{eqm_geostrophic} and \ref{chi_ode} to replace the first and second terms in the square brackets, respectively.

To maintain thermal equilibrium in the presence of viscosity, we subtract the viscous heating associated with the background profile such that the total viscous heating source reads:
\begin{align}
    Q_\mathrm{visc}^\prime = \mathcal{T}_{ij}\p_j v_i - \left(\mathcal{T}_{ij}\p_j v_i\right)_\mathrm{init}\label{visc_cool}
\end{align}
where the second term is the initial value of the first. {In practice, $Q_\mathrm{visc}^\prime$ plays a negligible role in the thermodynamics because it is overwhelmed by thermal diffusion. We support this with an order-of-magnitude estimate in Appendix \ref{tvisc_vs_tcond} based on simulation results.}

\subsection{Boussinesq model}
We also consider a reduced model based on the Boussinesq approximation \citep{latter17b}. Here, gas motions are assumed to be well subsonic and treated as incompressible. One introduces the buoyancy variable $\theta$ (with dimensions of length) that tracks fractional density fluctuations, which are inversely correlated with fractional temperature fluctuations in the Boussinesq limit.

The Boussinesq shearing box equations, in terms of velocity deviations from equilibrium, $\vprime$, are:

\begin{align}                        &\nabla\cdot\vprime  = 0 \label{bouss_mass},\\
    &\frac{\p\vprime}{\p t}  + \vprime\cdot\nabla\vprime - q \Omega x\frac{\p\vprime}{\p y} =
    2\Omega \vyprime \xhat - (2-q)\Omega \vxprime\yhat
    -\nabla W \notag\\
    &\phantom{\frac{\p\vprime}{\p t}  + \vprime\cdot\nabla\vprime - \frac{3}{2}\Omega x\frac{\p\vprime}{\p y}=}
    - N^2\theta\xhat +\nu\nabla^2\vprime,\label{bouss_mom}\\
    &\frac{\p \theta}{\p t} + \vprime\cdot\nabla\theta - q\Omega x\frac{\p\theta}{\p y} = \vxprime + \xi \nabla^2\theta \label{bouss_energy}, \end{align}
where $q$ is the local shear rate in the global disk (see below); $W$ is the enthalpy, which is equivalent to the pressure deviation from equilibrium. Radial buoyancy is treated as a steady external forcing via the term $\propto N^2$. A similar approach has been taken in compressible boxes, though not self-consistently \citep[e.g.][]{lyra11}.

 In the energy equation (\ref{bouss_energy}), we include thermal diffusion with coefficient $\xi$. Equilibrium consists of zero velocity deviations and zero pressure and buoyancy variables: $\vprime = W = \theta = 0$. In the standard Boussinesq approach, $\nu$, $\xi$, and $N^2$ are constants. Thus, unlike in our locally global model, here the gas dynamics cannot provide feedback on the buoyant forcing.

Note that $\vprime$ is the velocity deviation from a predefined global equilibrium, in a rotating frame that coincides with the corresponding gas orbital frequency at the reference point, which can include a pressure offset. Thus, strictly speaking, $q$ and $\Omega$ are not necessarily the Keplerian values. However, for simplicity, we neglect this minor difference and set $q=3/2$ in practice.

\subsection{Dimensionless parameters}\label{parameters}
We summarize the main parameters defining both the compressible and Boussinesq models. Although the unstratified shearing box has no intrinsic length scale, we assume the box models a patch of the global disk on the scale of the local disk thickness $H$.

We consider either a constant $\nrsq$ or a buoyancy gap. In the former case, the fiducial value is $\mathcal{N}^2=-0.05$. In the latter case, the fiducial setup is $\nrsq_0=-0.05$, $\nrsq_\infty=+0.01$, and $D=0.5$. We fix $\Pi = 0.1$.

We use the P\'{e}clet number $\peclet$ to parameterize the constant thermal diffusion coefficients $\kappaT$ and $\xi$:
\begin{align}
    \peclet = \frac{\mathcal{R}\rho_0}{\mu (\gamma-1)}\frac{H^2\Omega}{\kappaT} = \frac{H^2\Omega}{\xi},
\end{align}
with a fiducial $\peclet=10$.

We parameterize the applied viscosity $\nu$ via the Reynolds number
\begin{align}
    \reynolds = \frac{H^2\Omega}{\nu},
\end{align}
and adopt a fiducial $\reynolds= 10^5$. In this case, $\reynolds^{-1}$ is equivalent to the {viscosity parameter $\alpha_\mathrm{visc}=10^{-5}$ used} to parameterize turbulent angular momentum transport in classical viscous accretion disks \citep{shakura73,pringle81}.

\subsection{Boundary conditions}

We apply periodic boundaries in $(y,z)$. For $x$, we apply a vanishing heat flux, rather than the standard shear-periodic boundaries. {The latter cannot} be applied to our compressible setup because the equilibrium density and pressure are non-uniform. In this case, we set the boundary velocity and density to their equilibrium values, while setting the boundary pressure such that $\p_xT^\prime=0$. In the Boussinesq model, we set $\vprime = \p_x\theta=0$ at the radial boundaries to match the compressible model.

Under standard shear-periodic radial boundaries, vortices and spiral density waves reaching one boundary would return from the other side. Preventing such a contamination requires large domains, {damping} zones, or both \citep[e.g.][]{lin18}. Instead, our zero-heat-flux boundary absorbs these features, although possibly with {some reflection; see \S\ref{caveats}}.

\subsection{Linear models}
In Appendix \ref{global_linear}, we derive the corresponding linearized stability problem for the compressible and Boussinesq models, allowing for a global radial dependence and non-axisymmetric perturbations. We use these to test the following code implementations.

\section{Numerical simulations}\label{numerical_methods}

We adapt the performance-portable Godunov code \textsc{idefix} \citep{lesur23b} to evolve the compressible model (Eqs. \ref{eq_mass}--\ref{eq_energy}). The thermal conduction module is slightly modified so that the thermal flux is proportional to the temperature perturbation $T^\prime$, rather than the total temperature. We use a Roe solver, piecewise parabolic reconstruction, and explicit, third-order Runge-Kutta time integration. We use super-time-stepping for the diffusive terms. We ran \textsc{idefix} on NVIDIA A100 and H200 and AMD Instinct MI210 GPUs.

We evolve the Boussinesq model (Eqs. \ref{bouss_mass}--\ref{bouss_energy}) using the \textsc{dedalus} spectral code on CPUs \citep{burns19}. In this case, the fields are expanded in Fourier modes in $z$ and $y$, and in Chebyshev polynomials in $x$. We also use a third-order Runge-Kutta time integration. Dissipative terms are integrated implicitly.

To trigger the COS, we add random perturbations to $\vyprime$ of amplitude $10^{-4}$ under axisymmetry and $10^{-2}$ in 3D to speed up the runs.

In Appendix \ref{code_test}, we test our \textsc{idefix} and \textsc{dedalus} setups against the linear COS problem defined in Appendix \ref{global_linear} by reproducing growth rates for axisymmetric and non-axisymmetric modes with constant and buoyancy gap profiles.

\subsection{Domain and units}\label{units}
For axisymmetric models, the fiducial domain is $x\in[-2,2]H$ and $z\in[-1,1]H$, with $N_x\times N_z = 1024 \times 512$ cells, respectively. This translates to $256$ cells per $H$.

In 3D with a uniform $\nrsq$, the fiducial domain is $x\in[-2,2]H$, $y\in[-8,8]H$, and $z\in[-1,1]H$, with  $N_x\times N_y \times N_z = 256\times 256\times 128$ to limit computational costs. This matches the grid size and resolution used by \cite{raettig21} in their COS simulations. However, for non-uniform $\nrsq$, we will find it necessary to adopt a wider radial domain with $x\in[-4,4]H$ and correspondingly use $N_x=512$, while the $(y,z)$ extent and resolution are unchanged.

Note that for fixed $\peclet$, the most unstable vertical wavelength of the COS is $L_\mathrm{max}= 2\pi \peclet^{-1/2}H$ \citepalias{teed21}. For a fiducial value of $\peclet=10$, the most unstable wavelength coincides with our vertical domain size.

We adopt computational units where $\rho_{0}=H=\Omega=\mathcal{R}=1$. Then $c_{s0}=1$ and one orbit is $2\pi$.

\subsection{Diagnostics}\label{diagnostics}
In addition to the primitive variables, we also examine the {dimensionless kinematic Reynolds stress} defined by
\begin{align}
    \bm{\alpha} \equiv \frac{v_x^\prime v_y^\prime}{c_{s0}^2},
\end{align}
recall $^\prime$ denotes the deviation from the initial equilibrium. {Positive (negative) $\alpha$ corresponds to outward (inward) angular momentum transport. Note that $\alpha$ is also distinct from the viscosity parameter $\alpha_\mathrm{visc}$ above.}

We also define the Rossby number $\rossby$ as
\begin{align}
    \rossby = \frac{\omega_z - \avg{\omega_z}_\phi}{2\Omega},
\end{align}
where $\omega_z\equiv \zhat\cdot\nabla\times\bm{v}$ is the vertical component of the vorticity.

%% file: results.tex
\section{Constant buoyancy}\label{results_constN}

\subsection{Axisymmetric simulations}

We first present a pair of axisymmetric runs of the compressible and Boussinesq models with fiducial parameter values: a constant $\nrsq=-0.05$, $\peclet=10$, and $\reynolds=10^5$.

\begin{figure}
    \centering
    \includegraphics[width=\linewidth]{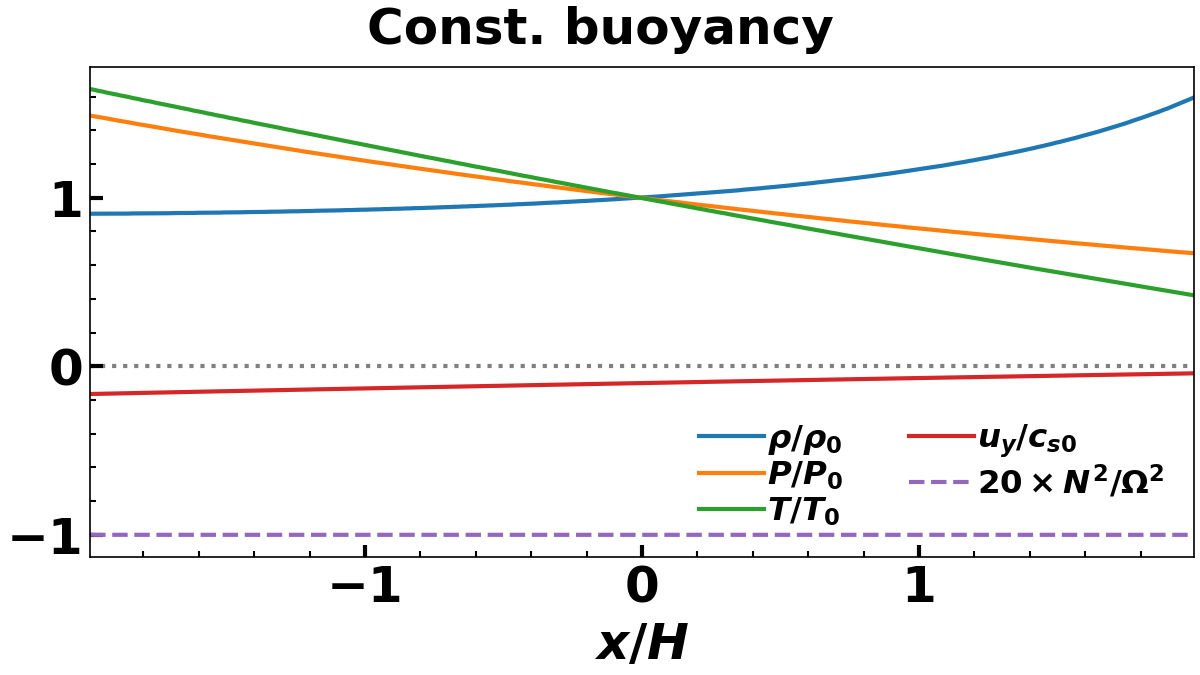}
    \caption{Equilibrium profiles of the fiducial setup for the compressible model and simulated with \textsc{idefix}.
    \label{idefix_eqm}}
\end{figure}

Fig. \ref{idefix_eqm} shows the equilibrium density, pressure, temperature, and azimuthal velocity offset from the Keplerian flow for the compressible model. By construction, the pressure declines outward, and the domain is sub-Keplerian everywhere ($u_y < 0$). The requirement for $\nrsq<0$ throughout results in a rising density profile. In the Boussinesq model, all fields vanish in equilibrium.

\begin{figure}
    \centering
    \includegraphics[width=\linewidth]{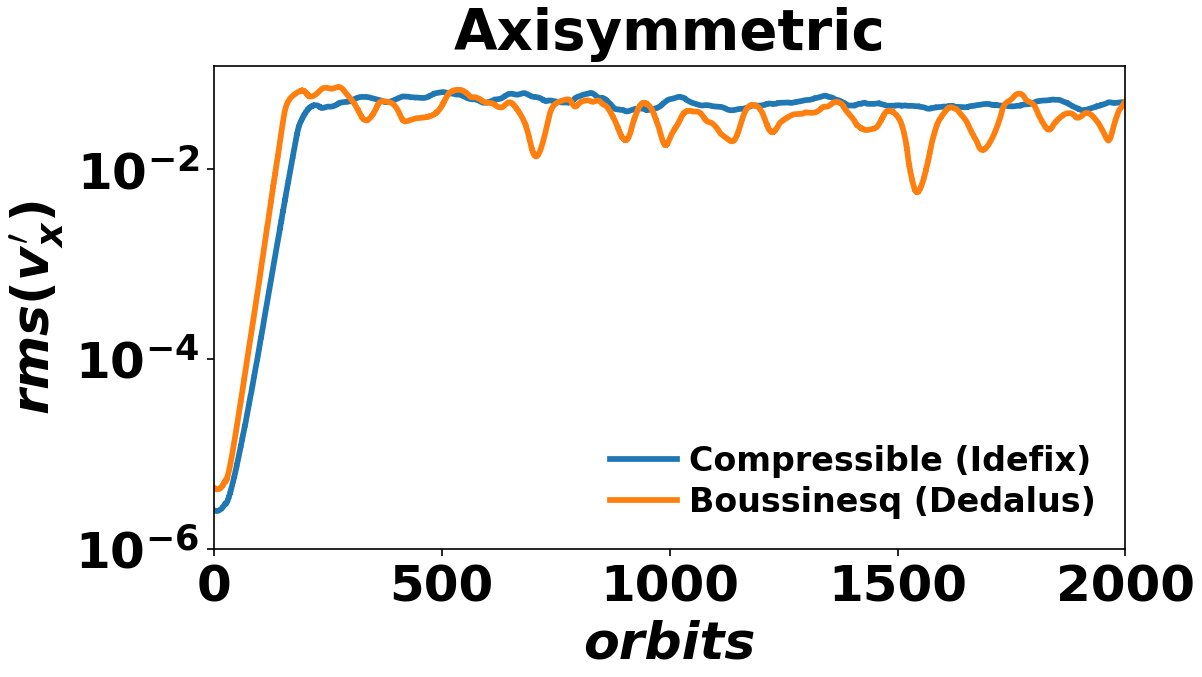}
    \caption{Time evolution of the RMS radial velocity, averaged over the domain, for the axisymmetric COS in the compressible model using \textsc{idefix} (blue) and the Boussinesq model using \textsc{dedalus} (orange).
    \label{axi_code_compare}}
\end{figure}

Fig. \ref{axi_code_compare} shows the evolution in the root-mean-squared (RMS) radial velocities. We smooth these over $10$ orbits. Both models behave similarly, with a linear growth phase for $t\lesssim 200$ orbits followed by a quasi-steady saturated state with {$\mathrm{RMS}(\vxprime)\sim 0.05$}. The Boussinesq model grows slightly faster than the compressible case, which is consistent with linear theory (Appendix \ref{code_test}). It also exhibits greater temporal variability, likely due to temporary disruptions of zonal flows, as described below.

\begin{figure*}
    \centering
        \includegraphics[width=\linewidth]{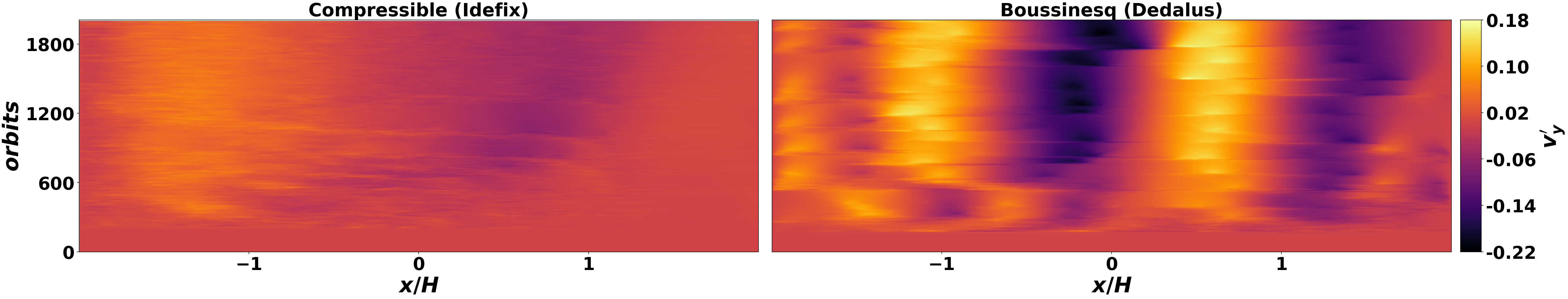}
    \caption{Space-time evolution of the vertically averaged azimuthal velocity relative to the Keplerian flow for the fiducial axisymmetric compressible (left) and Boussinesq (right) models.
    \label{axi_code_comapre_spacetime_uy}}
\end{figure*}

Fig. \ref{axi_code_comapre_spacetime_uy} compares the space-time evolution of the vertically averaged azimuthal velocity deviation from equilibrium, $\vyprime$. Both models produce zonal flows: bands of alternating $\mathrm{sgn}(\vyprime)$. In the Boussinesq model, clear, quasi-steady zonal flows with 3 maxima and minima are established after 300 orbits.
This is consistent with \citetalias{teed21}, who find persistent zonal flows at sufficiently large Reynolds numbers. For $\nrsq = -0.05$, they find a critical $\widetilde{\reynolds} \equiv L_z^2\Omega/\nu\gtrsim 3\times10^5$, where $L_z$ is the vertical box size. Our $\reynolds=10^5$ translates to $\widetilde{\reynolds}=4\times10^5$; hence, zonal flows are expected.

In contrast, zonal flows in the compressible model are less clearly defined. We observe only one broad maximum and minimum in $\vyprime$ established from about $750$ orbits. They are also weaker, with $|\vyprime|$ reaching half the Boussinesq values. This suggests that even minor compressibility (we find relative density perturbations $<10\%$) can mitigate zonal flow formation and sustenance.

\begin{figure*}
    \centering
        \includegraphics[width=\linewidth]{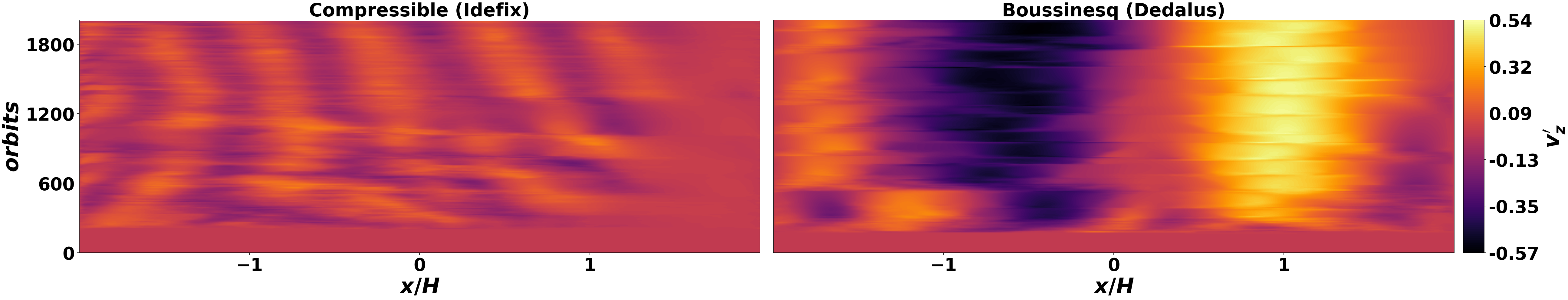}
    \caption{Similar to Fig. \ref{axi_code_comapre_spacetime_uy} but for the vertical velocity.
    \label{axi_code_comapre_spacetime_vz}}
\end{figure*}

Fig. \ref{axi_code_comapre_spacetime_vz} compares the space-time plots of the vertically averaged vertical velocities, $\vzprime$, between the two runs. The Boussinesq model produces persistent `elevator flows' that correlate with the zonal flows, as found by  \citetalias{teed21}. {Peak amplitudes are}  approximately twice those of the compressible model. If the box models a disk region of size $H$, then vertical velocities reach $\gtrsim 50\%$ of the sound speed, making the Boussinesq approximation questionable. In contrast, we do not find {persistent and} coherent elevator flows in the compressible run, and they show no correlation with the corresponding zonal flows.

\begin{figure}
    \centering
        \includegraphics[width=\linewidth]{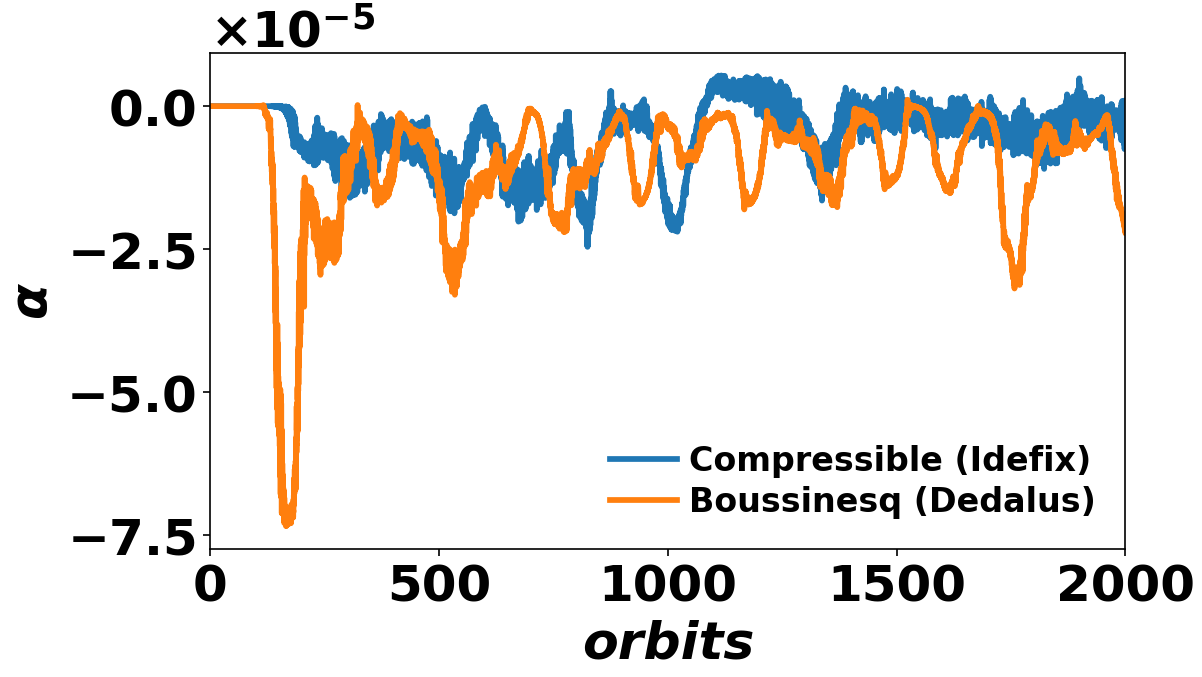}
    \caption{{Kinematic Reynolds stress $\alpha$} averaged over the domain for the fiducial axisymmetric runs of the compressible (blue) and Boussinesq (orange) models simulated by the \textsc{idefix} and \textsc{dedalus} codes, respectively.
        \label{axi_code_compare_AMF}}
\end{figure}

Fig. \ref{axi_code_compare_AMF} compares the box-averaged {Reynolds stress $\alpha$} between the fiducial runs\footnote{{Excluding a radial region of $0.4H$ next to the boundaries made negligible difference to the box-averaged stress.}}. Because {the instantaneous $\alpha$} fluctuates rapidly, we computed a running average over $50$ orbits to smooth the curves. We see that {$\alpha$} is predominantly negative, indicating inward angular momentum transport, as found by \citetalias{teed21}. While the Boussinesq model produces a large {negative $\alpha$} just upon saturation, in the saturated state ($t\gtrsim 200$ orbits), the compressible and Boussinesq models produce {Reynolds stresses} of similar order of magnitude, even though only the latter produces {strong}  zonal flows. It thus appears that zonal flow formation does not affect the {Reynolds stress}.

We also performed an additional compressible run at $\reynolds=10^{6}$ and found that clear zonal flows eventually do form after 1000 orbits{, as shown in Fig. \ref{spacetime_compressible_Re6}.} This is qualitatively consistent with \citetalias{teed21}'s finding of zonal flow formation at sufficiently low viscosity, but our results indicate that this transition occurs at higher $\reynolds$ under compressibility.

{
\begin{figure}
    \centering
    \includegraphics[width=\linewidth]{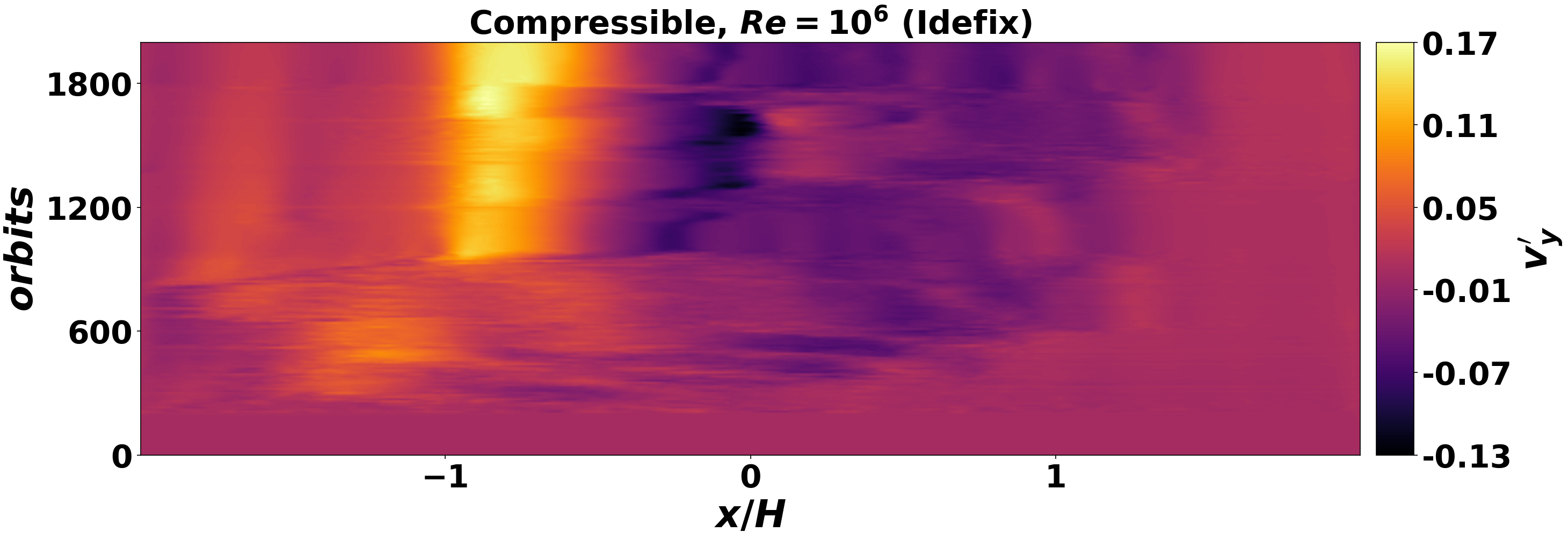}
    \caption{{Space-time evolution of the vertically averaged azimuthal velocity perturbation for a constant buoyancy compressible run with $\reynolds=10^6$.}}
    \label{spacetime_compressible_Re6}
\end{figure}
}

\subsection{Variable $\peclet$}

Our fiducial value, $\peclet=10$, maximizes the linear COS growth rates for a vertical domain size of $2H$ (see \S\ref{units}). Here, we compare our fiducial runs with one case of faster diffusion, $\peclet=1$, and two cases of slower diffusion, $\peclet=100$ and $1000$. We expect the COS to stabilize as $\peclet\to 0$, as buoyancy diminishes, and as $\peclet\to\infty$, when perturbations are adiabatic. {Note that for $\peclet=1$, the most unstable vertical wavelength is $L_\mathrm{max}\simeq 6H$, which is excluded by the box size; while for $\peclet=1000$, growth at $L_\mathrm{max}\simeq 0.2H$ is limited by viscosity.}

\begin{figure*}
    \centering
        \includegraphics[width=0.5\linewidth]{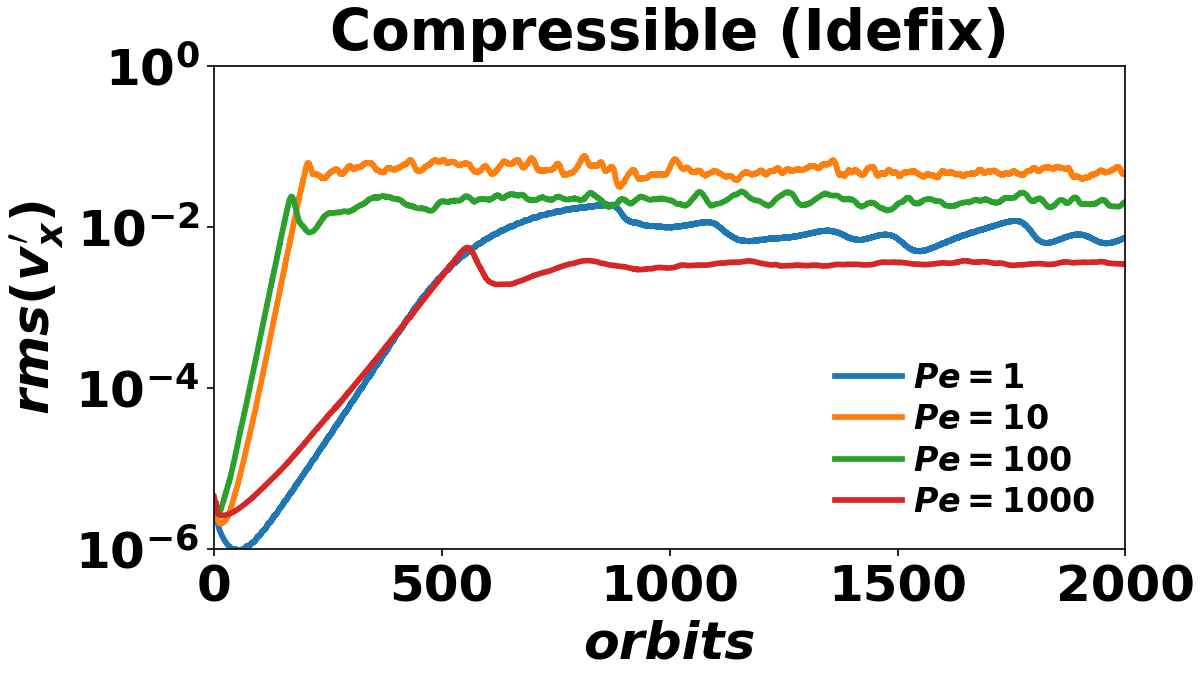}\includegraphics[width=0.5\linewidth]{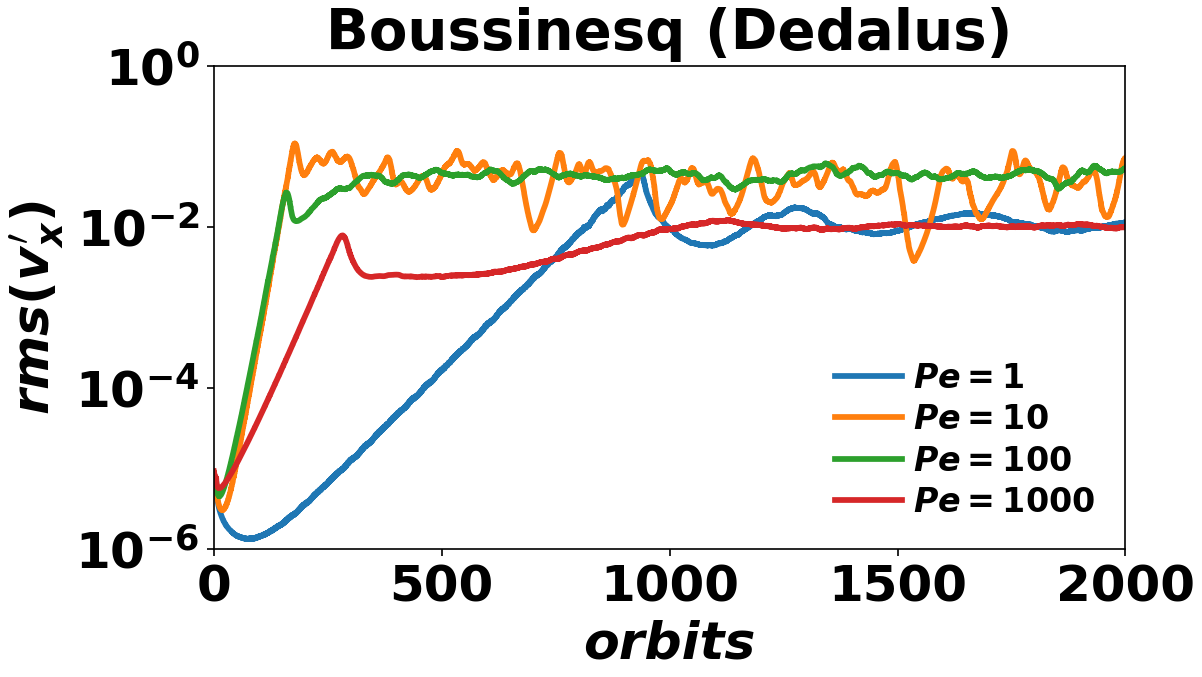}
    \caption{Time evolution of the rms radial velocities for axisymmetric simulations of the COS under the compressible (left) and Boussinesq (right) models, for a range of thermal diffusion coefficients characterized by the $\peclet$ number.
    \label{varPe_compare_vx_evol}}
\end{figure*}

Fig. \ref{varPe_compare_vx_evol} compares the evolution in RMS($\vxprime$) across $\peclet$ for the compressible (left) and Boussinesq (right) runs. In the compressible model, the saturation amplitude peaks at $\peclet=10$. The Boussinesq runs also show that activity peaks at intermediate $\peclet$, though less clearly, with $\peclet=10$ and $100$ reaching
{comparable values of $\mathrm{RMS}(\vxprime)\simeq 3.4\times10^{-2}$ and $4.4\times10^{-2}$, respectively.}

{The $\peclet=1$ and $1000$ runs produce the weakest activity. For the compressible model, linear growth rates are similar ($\real{\sigma}\simeq 3.1\times10^{-3}\Omega$ and $2.4\times10^{-3}\Omega$) for $\peclet=1$ and $1000$, respectively, but the former has noticeably higher saturation amplitudes than the latter ($\mathrm{RMS}(\vxprime)\simeq 7.9\times10^{-3}$ and $3.5\times10^{-3}$).

On the other hand, the Boussinesq models yield similar saturation amplitudes of $\mathrm{RMS}(\vxprime)\simeq 1.0\times10^{-2}$, but the $\peclet=1000$ run has a significantly higher growth rate of $\real{\sigma}\simeq 4.4\times10^{-3}\Omega$ than for $\peclet=1$ ($\real{\sigma}\simeq 2.0\times10^{-3}\Omega$).
}

A comparison between compressible and Boussinesq runs in Fig.~\ref{varPe_compare_vx_evol} {shows that the Boussinesq approximation  overestimates the saturation amplitude in most cases, with the largest discrepancies, by factors of $\sim 2$--$3$, found for $\peclet=100$ and $1000$.
}

{
We find that both compressible and Boussinesq models produce the most prominent zonal flows at  $\peclet=10$, and weaker ones at $\peclet=100$. Neither model forms persistent zonal flows at $\peclet=1$ or $1000$, as shown in Fig. \ref{fig:Pe1_Pe1000_xz_vy}. Instead, $\peclet=1$ saturates into a weakly nonlinear state \citepalias{teed21} for both models. The $\peclet=1000$ compressible run produces a wave-turbulent state, but the corresponding Boussinesq model saturates between these states, with a large-scale coherent pattern and superimposed small-scale structures.

\begin{figure*}
    \centering
    \includegraphics[width=\linewidth]{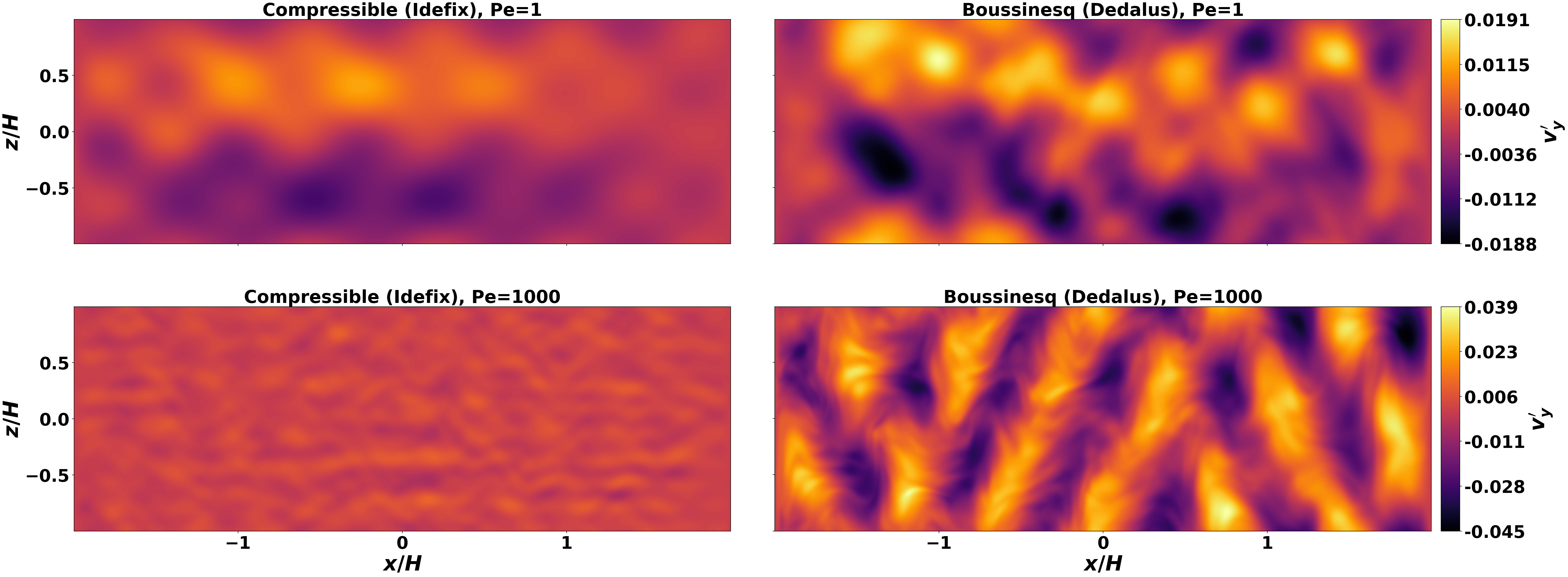}
    \caption{{Azimuthal velocity perturbation for the axisymmetric 2D runs with $\peclet=1$ (top) and $\peclet=1000$ (bottom) using the compressible model (left) and Boussinesq model (right), at 2000 orbits.}}
    \label{fig:Pe1_Pe1000_xz_vy}
\end{figure*}
}

\subsection{Three-dimensional simulations}\label{3D_runs}

We now turn to full 3D compressible simulations using \textsc{idefix}. {A compressible model is desirable in 3D because the COS can produce vortices that launch spiral density waves.} Furthermore, we found that \textsc{dedalus'} slower performance for our setup made it impractical to conduct 3D runs.

\begin{figure}
    \centering
    \includegraphics[width=\linewidth]{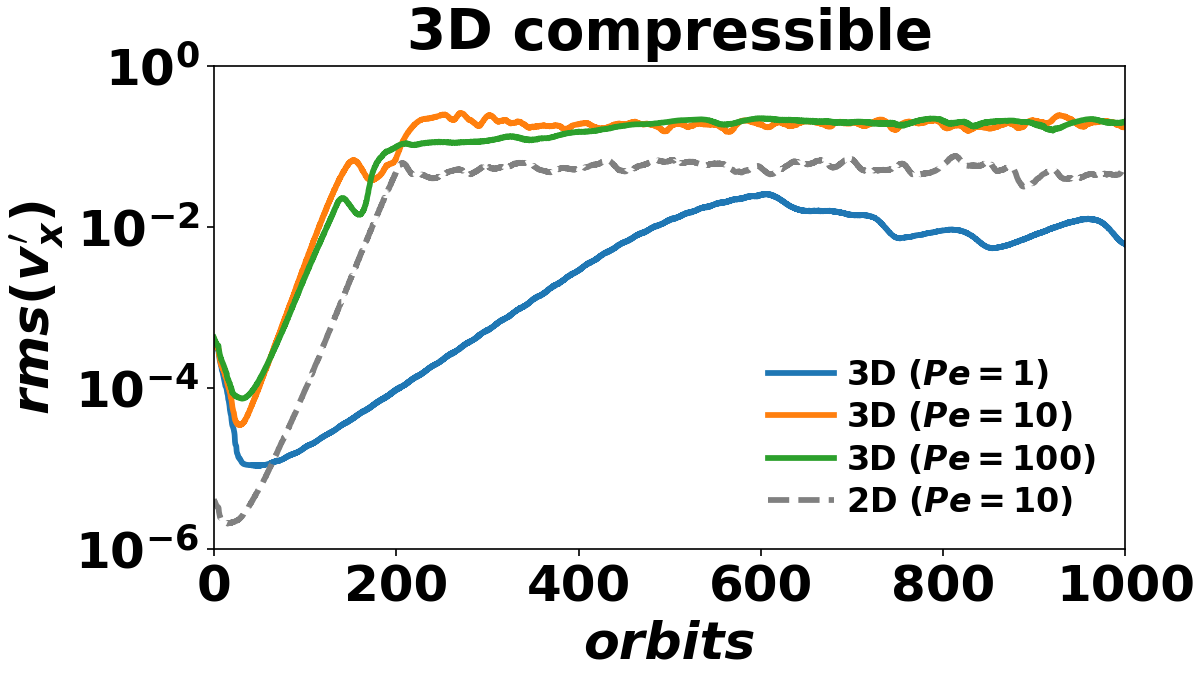}
        \caption{Time evolution of the domain-averaged rms radial velocities, $\mathrm{RMS}(v_{x}^\prime)$, for 3D compressible simulations with $\mathrm{Pe}=1$, $10$, and $100$, compared with the axisymmetric reference run at $\mathrm{Pe}=10$.
    \label{fig:3d_varPe_rmsx_compare}}
\end{figure}

We first present results for $\peclet=1$, $10$, and $100$. Figure~\ref{fig:3d_varPe_rmsx_compare} shows the evolution of the RMS radial velocities. We include the axisymmetric (2D) reference run with $\mathrm{Pe}=10$ for ease of comparison. For $\peclet=10$, the 2D and 3D runs (grey dashed and orange curves, respectively) show similar linear growth rates of $\sim 10^{-2}\Omega$ and initial saturation amplitudes $\mathrm{RMS}(v_x^\prime)\simeq 0.05$, but the 3D run jumps around 200 orbits to $\mathrm{RMS}(v_x^\prime)\simeq 0.2$ due to vortex formation. The 3D run with $\peclet=100$ (green curve) evolves similarly to $\peclet=10$; while the $\peclet=1$ saturates into a weakly nonlinear, axisymmetric state \citepalias{teed21} without a secondary amplitude jump due to lack of vortex formation.

\begin{figure*}
    \centering
    \includegraphics[scale=0.55,clip=true,trim=1cm 0cm 0cm 0cm]{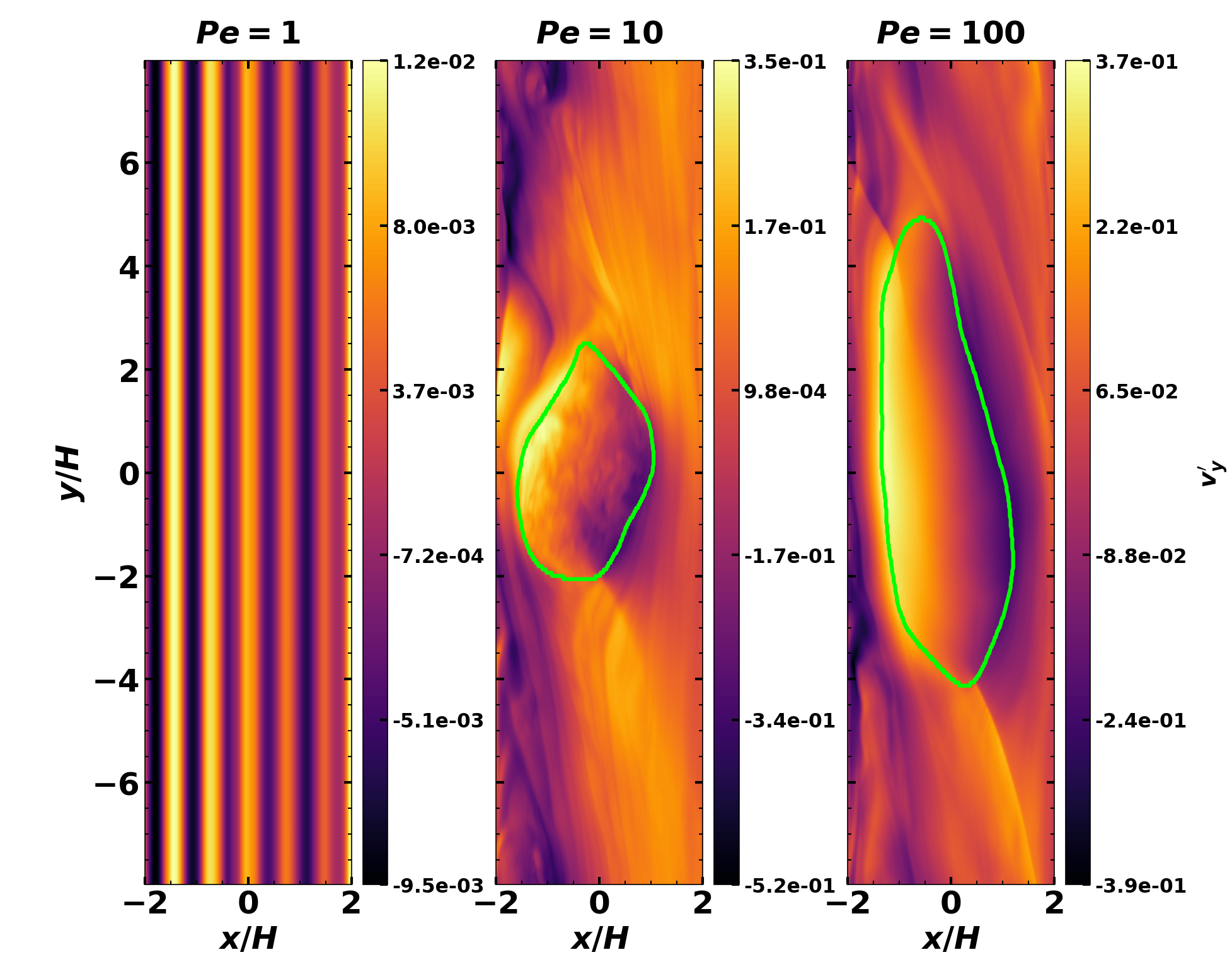}
    \caption{Midplane $v_y^\prime$ in the $(x,y)$ plane for $\mathrm{Pe}=1$, $10$, and $100$ at {1000 orbits}. {Green contours delineate the vortex boundaries, determined by inspection of the corresponding $Ro$ field.}
    \label{fig:3d_midplane_vy_pe110100}}
\end{figure*}

Fig. \ref{fig:3d_midplane_vy_pe110100} compares the midplane azimuthal velocity perturbations at $1000$ orbits. For the weakly unstable $\peclet=1$ run, the system remains axisymmetric {(note that the banded structure vertically averages to zero). Both $\peclet=10$ and $100$ exhibit anti-cyclonic vortex formation, but their properties and evolutions differ, discussed next.}

{
\subsection{Vortex properties and evolution}

Fig. \ref{fig:3d_varPe_roxy} compares representative vortices in the $\peclet=10$ and $100$ runs in terms of the midplane Rossby number and pressure $P$. We mark the vortex boundary in green by inspection using $\rossby$, and estimate its aspect ratio $\chi$ by fitting an ellipse. The $\peclet=10$ run yields a compact vortex with $\chi\simeq 3.0$. It is a saddle point in the absolute pressure, but has a $\sim 20\%$ pressure enhancement relative to the azimuthal average. In contrast, $\peclet=100$ produces a more elongated vortex ($\chi\simeq 4.4$) that is a true pressure maximum, with a $\sim 30\%$ azimuthal pressure enhancement.

\begin{figure}
    \centering
    \includegraphics[scale=0.4,clip=true,trim=0cm 0cm 0cm 0cm]{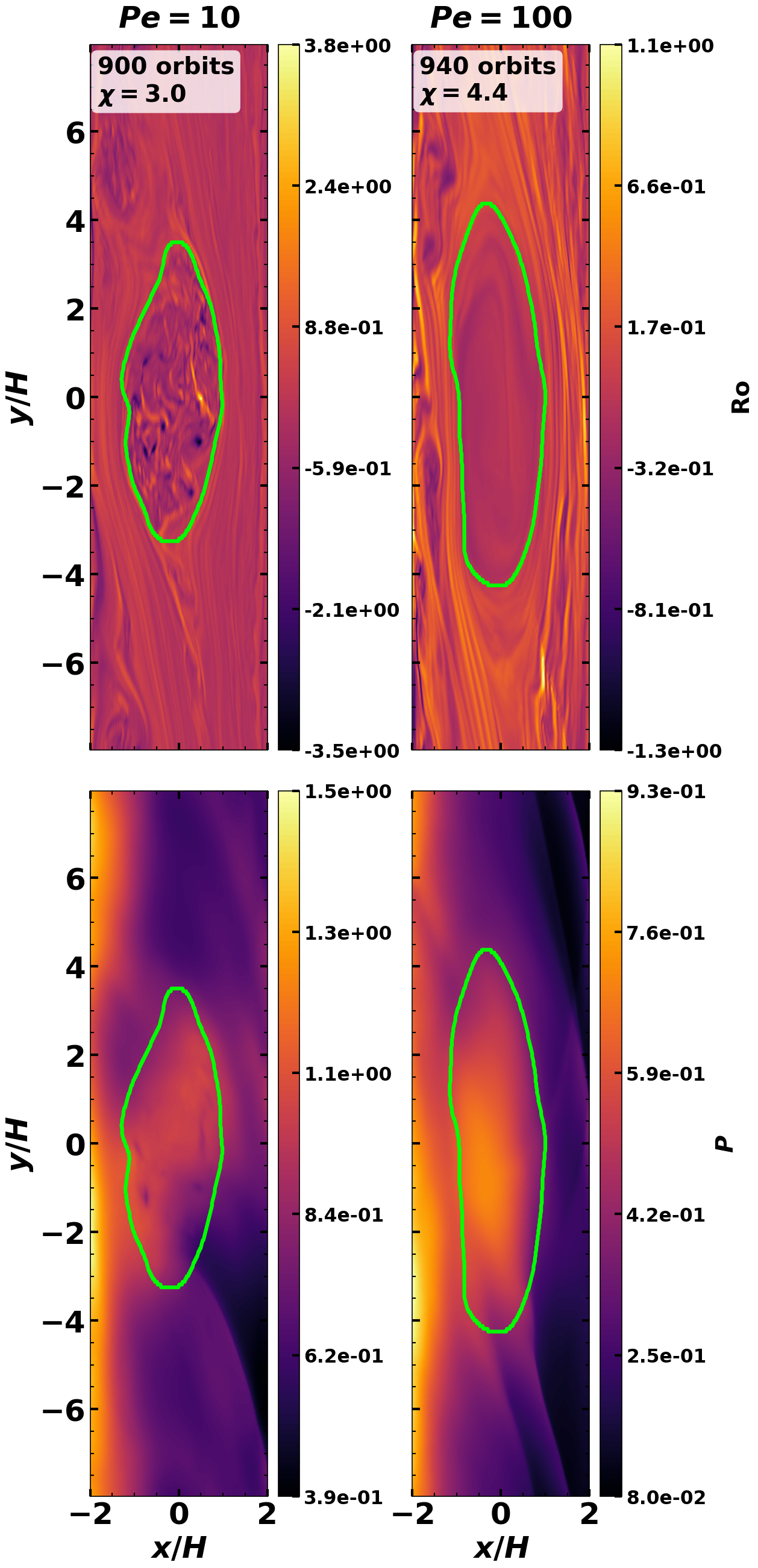}
    \caption{{Example vortices in the 3D compressible simulations with $\mathrm{Pe}=10$ (left) and $100$ (right).
    The Rossby number, $\rossby$ (top), and the total pressure, $P$ (bottom), at the midplane are shown. Green curves delineate the vortices, identified by inspection from $\rossby$.}
    \label{fig:3d_varPe_roxy}}
\end{figure}

Fig. \ref{chi_vz_evolution} shows the evolution of $\chi$ and the maximum vertical velocities in the vortices over the last 500 orbits of the simulations. The $\peclet=10$ vortex exhibits rapid oscillations with median  $\chi_\mathrm{med}\simeq 3.2$, even reaching $\chi \sim 1.7$. Compact vortices with $\chi\lesssim 4$ are expected to be strongly unstable to the Elliptic Instability \citep[EI,][]{lesur09b}. This is consistent with the small-scale internal turbulence observed in the vortex, with bursts of large $\mathrm{max}|v_z^\prime|$ that correlate with significant vortex elongation (e.g. around $800$ orbits). However, the vortex survives, likely sustained by the SBI \citep{peterson07a,peterson07b,lesur10}\footnote{Additional runs with $\reynolds=10^6$, and with double the grid resolution, produced similarly compact, turbulent vortices, suggesting the EI is not stabilized numerically to allow vortex survival.}.

Vortex cycles have also been observed in the local SBI simulations of \citet{lesur10} and in cylindrical COS simulations \citep{lehmann24}.   \citeauthor{lesur10} obtained $\chi\gtrsim 4$, likely due to their weaker baroclinic driving, roughly equivalent to our $\mathcal{N}^2\simeq -0.02$ and $\peclet\simeq 270$. Indeed, our  $\peclet=100$ vortex has $\chi_\mathrm{med}\simeq 4.4$ and only occasionally dips below $\chi=4$, along with much smaller vertical velocities, indicating reduced EI activity. Furthermore, resuming the $\peclet=10$ run with $\peclet\to 1000$ also replaced the compact vortex with elongated vortices.

\begin{figure}
    \centering
    \includegraphics[width=\linewidth]{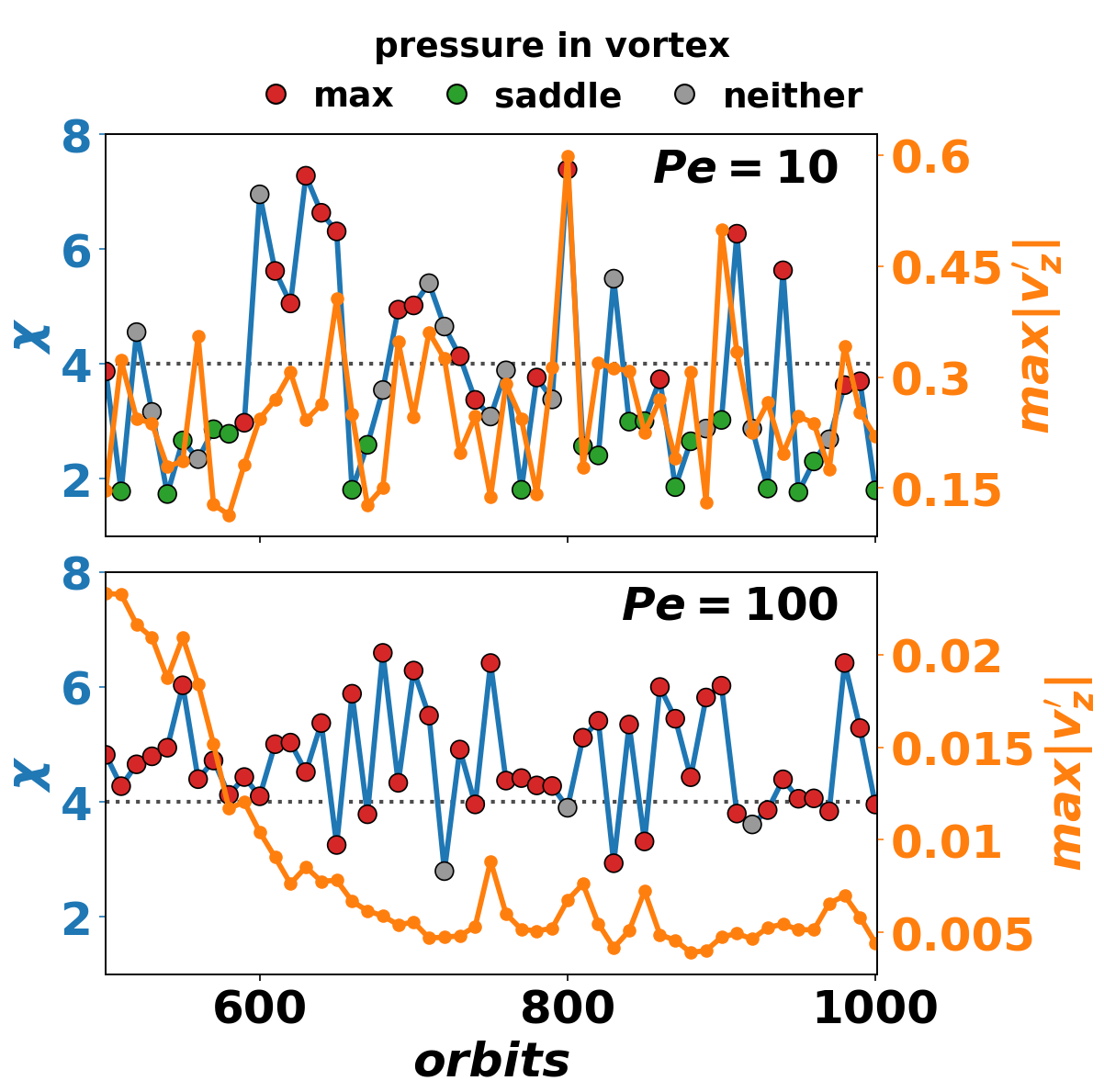}
    \caption{ {Vortex evolution in the constant buoyancy, 3D compressible runs with $\peclet=10$ (top) and $\peclet=100$ (bottom). The vortex aspect ratio $\chi$ (left, blue) and the maximum vertical velocity in the vortex (right, orange) are shown. Note the different range in $\mathrm{max}|v_z^\prime|$. We plot a theoretical limit on the vortex aspect ratio of $4$, below which strong EI is expected, for reference (dashed). The vortex pressure distribution is color-coded (red: pressure maximum, green: saddle point, grey: neither).}}
    \label{chi_vz_evolution}
\end{figure}

In Fig. \ref{chi_vz_evolution}, we also color-coded the vortex's midplane pressure distribution type based on its Hessian at pressure extrema (if it exists). We do not find pressure minima. As shown, the pressure in the $\peclet=10$ vortex is often associated with a saddle point when $\chi\lesssim 4$, while the $\peclet=100$ vortex, typically with $\chi\gtrsim 4$, tends to be a true pressure maximum. This distinction may affect its efficacy as dust traps (see \S\ref{dust_imply}).
}

{
\subsection{Stress and angular momentum transport}
Figure~\ref{fig:3d_varPe_amf_compare} shows the evolution of the domain-averaged Reynolds stresses for the 3D runs above. We find $\alpha>0$ in the presence of vortices. The $\peclet=10$ run generates $\alpha\sim 7\times10^{-3}$; whereas for $\peclet=100$ it reduces to $\alpha\sim 3\times10^{-3}$. For $\peclet=1$, which remains axisymmetric, $\alpha$ also remains slightly negative, as in the axisymmetric runs (see Fig. \ref{axi_code_compare_AMF}).

\begin{figure}
    \centering
    \includegraphics[width=\linewidth]{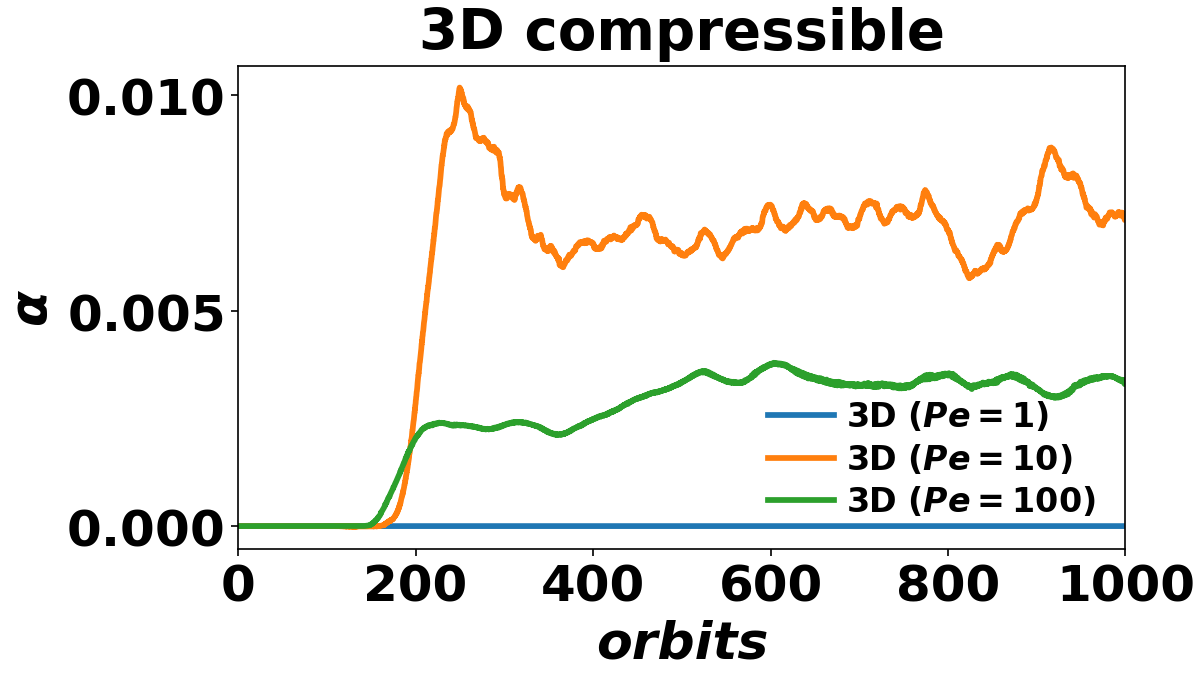}
    \caption{Time evolution of the domain-averaged {kinematic Reynolds stress, $\alpha$}, for 3D compressible simulations with $\mathrm{Pe}=1$, $10$, and $100$.
    \label{fig:3d_varPe_amf_compare}}
\end{figure}

Fig. \ref{fig:3d_varPe_alphaxy} shows the midplane $\alpha$ for the representative vortices in Fig. \ref{fig:3d_varPe_roxy}. Stresses are typically largest in the vortex core. Table \ref{tab:core_stress} compares midplane core and external stresses, showing a core-to-external stress ratio of $2$--$3$; thus, the vortex core contributes substantially to the overall stress within the domain.

\begin{figure}
    \centering
    \includegraphics[scale=0.4,clip=true,trim=0cm 0cm 0cm 0cm]{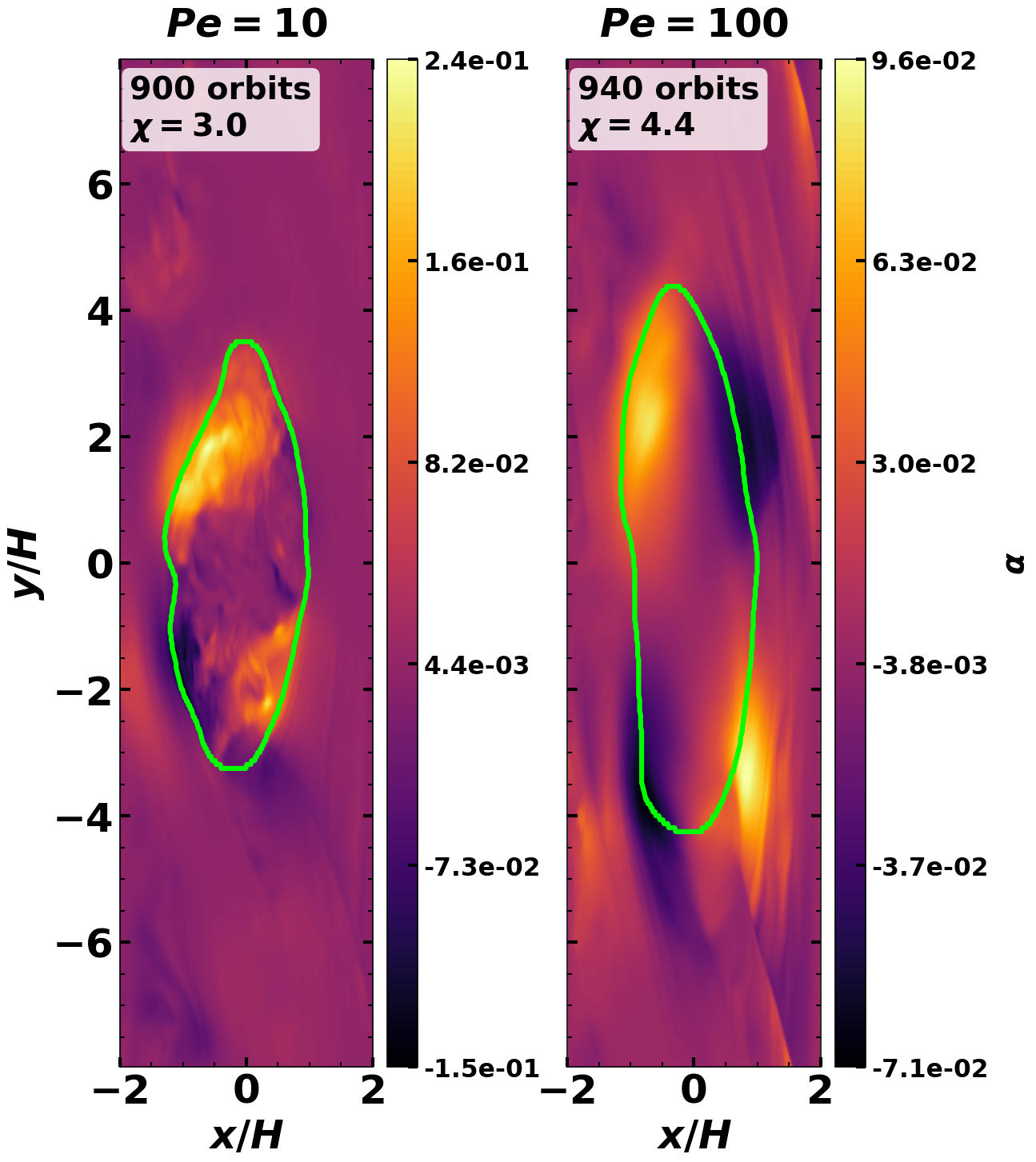}
    \caption{{Similar to Fig. \ref{fig:3d_varPe_roxy} but for the midplane Reynolds stress $\alpha$.}
    \label{fig:3d_varPe_alphaxy}}
\end{figure}

In Table \ref{tab:core_stress}, we also decompose the core stress ($\alpha_\mathrm{core}$) into contributions from a mean drift, a coherent internal flow, and residuals, as detailed in Appendix \ref{app:core_stress}. Most of the stress is associated with the vortex's large-scale coherent flow, as reflected by the roughly 180-degree symmetry of the stress pattern in the core.

For an ideal steady vortex, e.g., the Kida solution \citep{kida81}, its internal symmetry would yield $\alpha_\mathrm{core}^{\mathrm{(coherent)}}\equiv 0$. Here, deviations from a perfectly  aligned, steady ellipse yield significant stress.  \cite{raettig13} reported a similar finding. The residual contribution, which includes turbulence from the EI, is secondary, while the mean drift is negligible. Thus, the vortex transports angular momentum outward through its bulk flow.

\begin{deluxetable*}{lccccc}
\tablecaption{{Time-averaged midplane Reynolds stresses in the exterior region and the vortex core, and the decomposition of the latter into drift, coherent, and residual contributions (Appendix \ref{app:core_stress}), for the 3D compressible simulations with $\peclet=10$ and $100$. We determined vortex boundaries by inspecting the $\rossby$ field at each snapshot (e.g., the top panels of Fig. \ref{fig:3d_varPe_roxy}). Averages are taken between $500$ and $1000$ orbits, and uncertainties are standard errors of the mean.} \label{tab:core_stress}}
\tablehead{
\colhead{$\peclet$} &
\colhead{$\alpha_\mathrm{ext}$} &
\colhead{$\alpha_\mathrm{core}$} &
\colhead{$\alpha_\mathrm{core}^\mathrm{(drift)}$} &
\colhead{$\alpha_\mathrm{core}^\mathrm{(coherent)}$} &
\colhead{$\alpha_\mathrm{core}^\mathrm{(residual)}$}
}
\startdata
10  & $(5.8\pm0.3)\times10^{-3}$ & $(1.7\pm0.1)\times10^{-2}$ & $(6.4\pm3.2)\times10^{-4}$ & $(1.5\pm0.2)\times10^{-2}$ & $(1.9\pm0.2)\times10^{-3}$ \\
100 & $(2.6\pm0.2)\times10^{-3}$ & $(4.8\pm0.6)\times10^{-3}$ & $(0.8\pm1.6)\times10^{-4}$ & $(3.9\pm0.6)\times10^{-3}$ & $(8.2\pm1.2)\times10^{-4}$ \\
\enddata
\end{deluxetable*}

To examine the impact of the measured stress, we use the azimuthally and vertically averaged $y$-momentum equation (denoted here by $\avg{\cdot}$):
\begin{align}
    \frac{\p\avg{\rho v_y^\prime}}{\p t}  + \frac{\kappa_0^2}{2\Omega}\avg{\rho v_x} = -\frac{\p F}{\p x},\label{mass_amf}
\end{align}
where $\kappa_0$ is the equilibrium epicycle frequency ($\simeq \Omega$) and $F=\avg{\rho v_x v_y^\prime}$ is the angular momentum flux (AMF). We measure the terms in Eq. \ref{mass_amf} for a high-cadence rerun of the $\peclet=10$ case from $900$ to $1000$ orbits, and time-average the results.

Fig. \ref{fig:pe10_massflux} shows that, on average, $F$ declines linearly outwards. Thus, while the AMF is positive, it produces a constant \emph{outward} mass flux. The density flattens near the vortex region ($\p_x\ln\rho$ drops from $\simeq 0.12H^{-1}$ to nearly zero), qualitatively similar to the flattened density profiles observed by \cite{lehmann24}, where outward mass transport also results from a stress that decreases outward.

We find no net change in $\langle\rho v_y'\rangle$ over 900 to 1000 orbits.  However, the vortex nutates about its equilibrium shape \citep{kida81}, with its aspect ratio and angular momentum oscillating on orbital timescales, with the latter exchanged with the surrounding disk; the COS and EI modulate the vortex structure over 10--20 orbit timescales. These fluctuations average out, and overall the vortex simply mediates angular momentum transport from the inner to the outer disk.

\begin{figure}
    \centering
    \includegraphics[width=\linewidth]{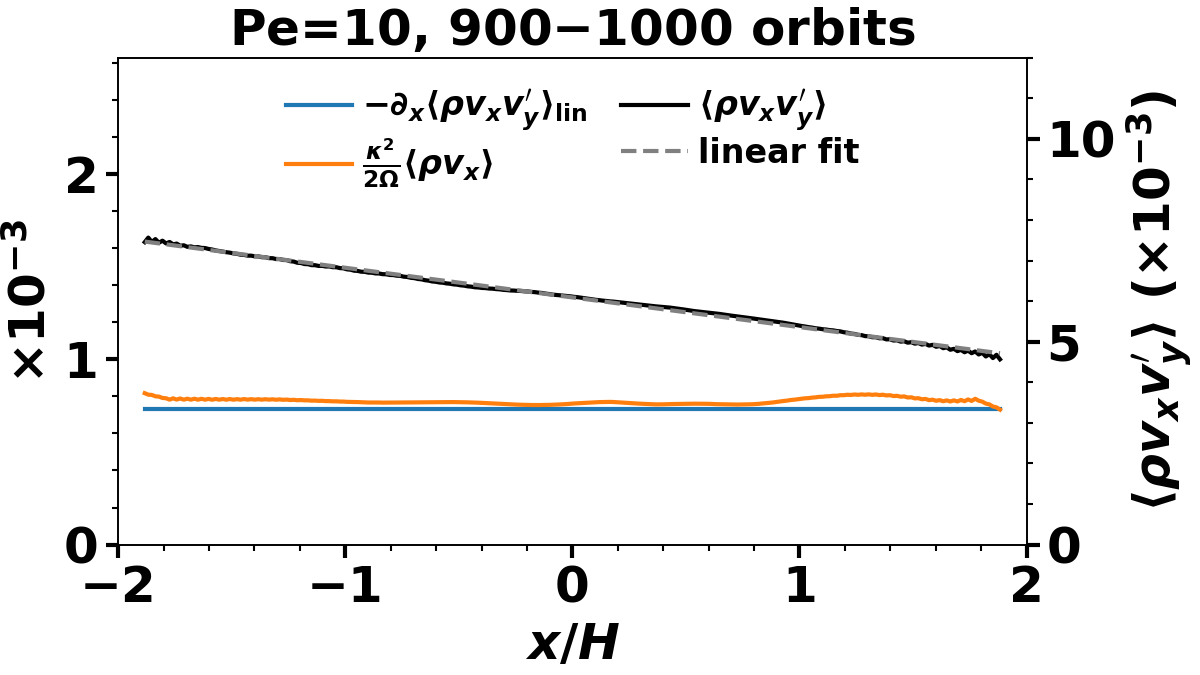}
    \caption{{Azimuthal, vertical, and time-averages of the scaled mass flux and the divergence of angular momentum flux (orange, blue, respectively) from a high-cadence run of the final 100 orbits of the $\peclet =10$ model. The angular momentum flux (black) and its linear fit (grey dashed) are shown on the right axis. We used the linear fit to calculate the derivative.}}
    \label{fig:pe10_massflux}
\end{figure}
}

\section{Non-uniform buoyancy}\label{results_gap}
\begin{figure}
    \centering
    \includegraphics[scale=0.4,clip=true,trim=0cm 0cm 0cm 0cm]{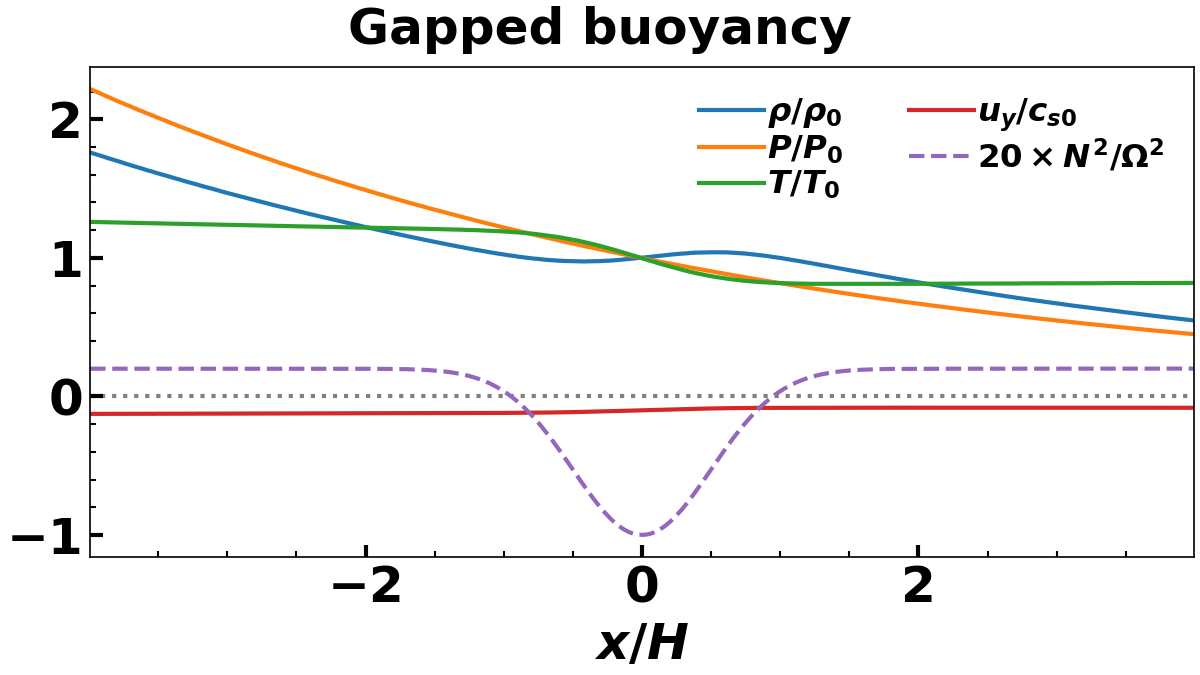}
    \caption{Equilibrium profile for a disk with a gapped buoyancy profile.
    \label{fig:gap_N2_profile}}
\end{figure}

We now simulate buoyancy profiles with $\nrsq<0$ in a finite radial interval about $x=0$ and tending to a constant positive value at large $|x|$. Fig. \ref{fig:gap_N2_profile} shows the equilibrium disk structure for our fiducial radial buoyancy gap, where $\nrsq<0$ for $|x|\lesssim H$, reaching $\nrsq = -0.05$ at the gap center, and $\nrsq \to +0.01$ outside.
This models a disk region that is, traditionally speaking, locally susceptible to the COS (where $\nrsq<0$), but is embedded within a wider, stable disk with $\nrsq>0$.

Our fiducial setup corresponds to a slight density bump and temperature drop. We checked that {all disk profiles considered below are stable} against the RWI \citep{lovelace99,li00} as they contain no extrema in the generalized vortensity $\mathcal{L}^{-1}=\omega_\mathrm{abs}\mathcal{S}^{-2/\gamma}/\rho$, where $\omega_\mathrm{abs}$ is the vertical component of the absolute vorticity and $\mathcal{S}=P/\rho^\gamma$. We also checked {that they are RWI-stable according to the `halfway to Rayleigh' criterion} ($\kappa^2\lesssim0.5\Omega^2$) recently determined by \cite{chang24}. This is not surprising since the shear profile is smooth by construction.

\subsection{Linear theory}
We first examine the linear stability of the fiducial buoyancy gap profile shown in Fig. \ref{fig:gap_N2_profile}. To this end, we discretize the linearized compressible equations and boundary conditions as described in Appendix \ref{linear_compressible} (Eqs. \ref{linear_compress_mass}--\ref{linear_compress_energy}) and solve them as a generalized matrix eigenvalue problem to find all unstable modes (c.f. the shooting method for a single mode in Appendix \ref{code_test}). We solve for axisymmetric modes with $16$ and $32$ cells per $H$, and retain only those that persist at the higher resolution to eliminate spurious modes. For each $L_x$, we maximize growth rates over the vertical wave number $k_z$.

\begin{figure}
    \centering
    \includegraphics[width=\linewidth]{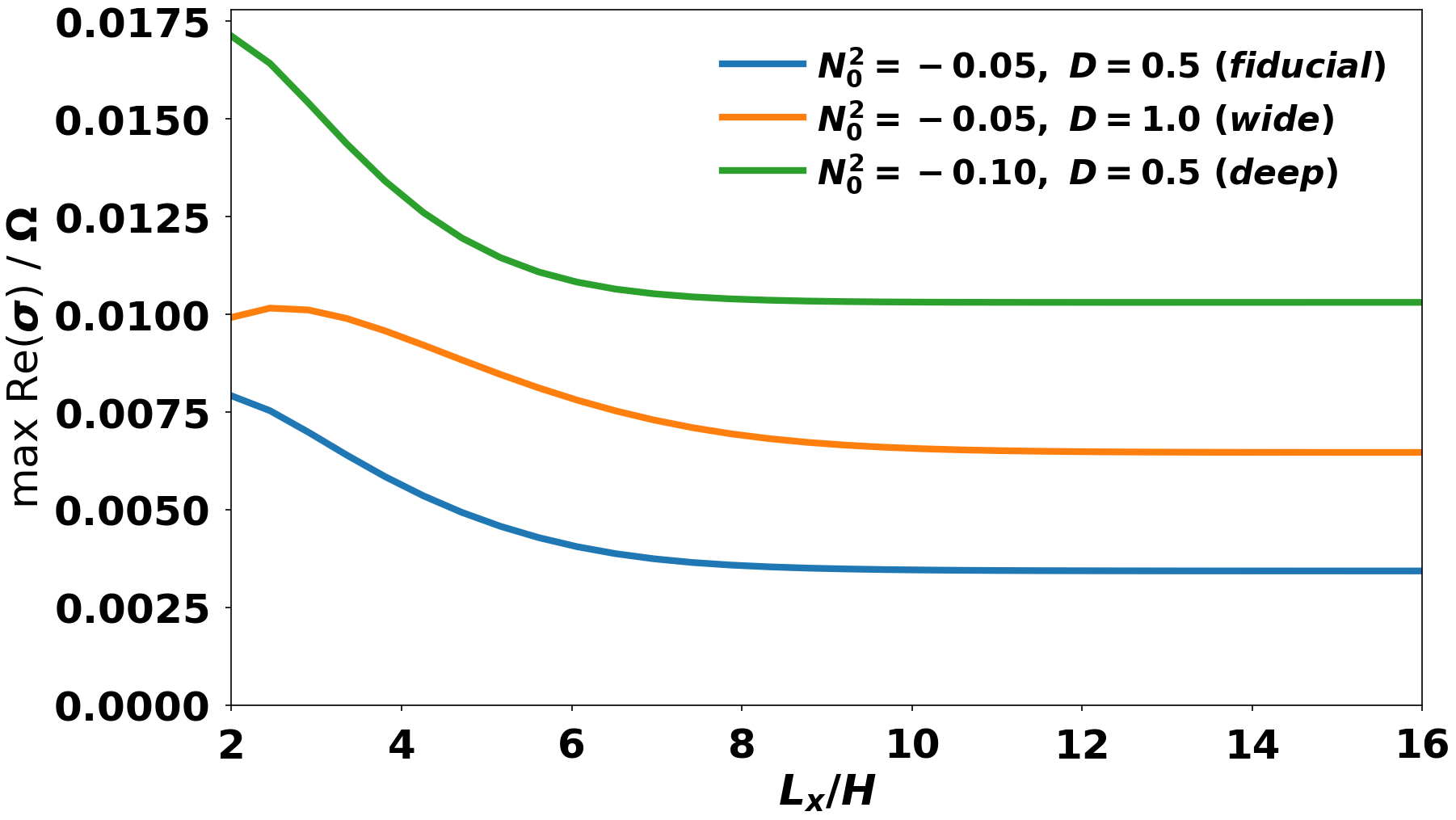}
    \caption{Maximum COS growth rates in a disk with gapped $\nrsq$ profile with increasing domain size $L_x$.
    \label{fig:gap_linear_vs_Lx}}
\end{figure}

Fig. \ref{fig:gap_linear_vs_Lx} shows growth rates for domain sizes from $L_x = 2H$ to $L_x=16H$. In addition to the fiducial profile, we also consider:
\begin{inparaenum}[1)]
\item a `wide' gap with $\nrsq_0=-0.05$ and $D=1$;
\item a `deep' gap with $\nrsq_0=-0.1$ and $D=0.5$.
\end{inparaenum}
In each case, increasing $L_x$ effectively `pads' the mid-layer of $\nrsq<0$ with larger flanks of $\nrsq>0$ on either side. This clearly has a stabilizing effect. Growth rates drop from $\real{\sigma}\simeq 0.008\Omega$ for $L_x=2H$, where the entire domain effectively has $\nrsq<0$, to $\real{\sigma}\lesssim 0.004\Omega$ for $L_x\gtrsim 8H$, where the mid-layer with negative $\nrsq$ occupies only $\sim 25\%$ of the domain. This shows that COS growth rates are dependent on the global disk structure. The optimum vertical wavenumber lies in the range $k_zH\simeq 3$--$6$.

Unsurprisingly, a deeper or wider gap increases growth rates, but its decrease with domain size, i.e., more stable padding, persists. Convergence is approximately achieved for $L_x\gtrsim 6.5H$ for the deep gap, and $L_x\gtrsim{9}H$ for the wide gap, or about $4$--$6$ times the characteristic full width of the mid-layer.

\begin{figure}
    \centering
    \includegraphics[width=\linewidth]{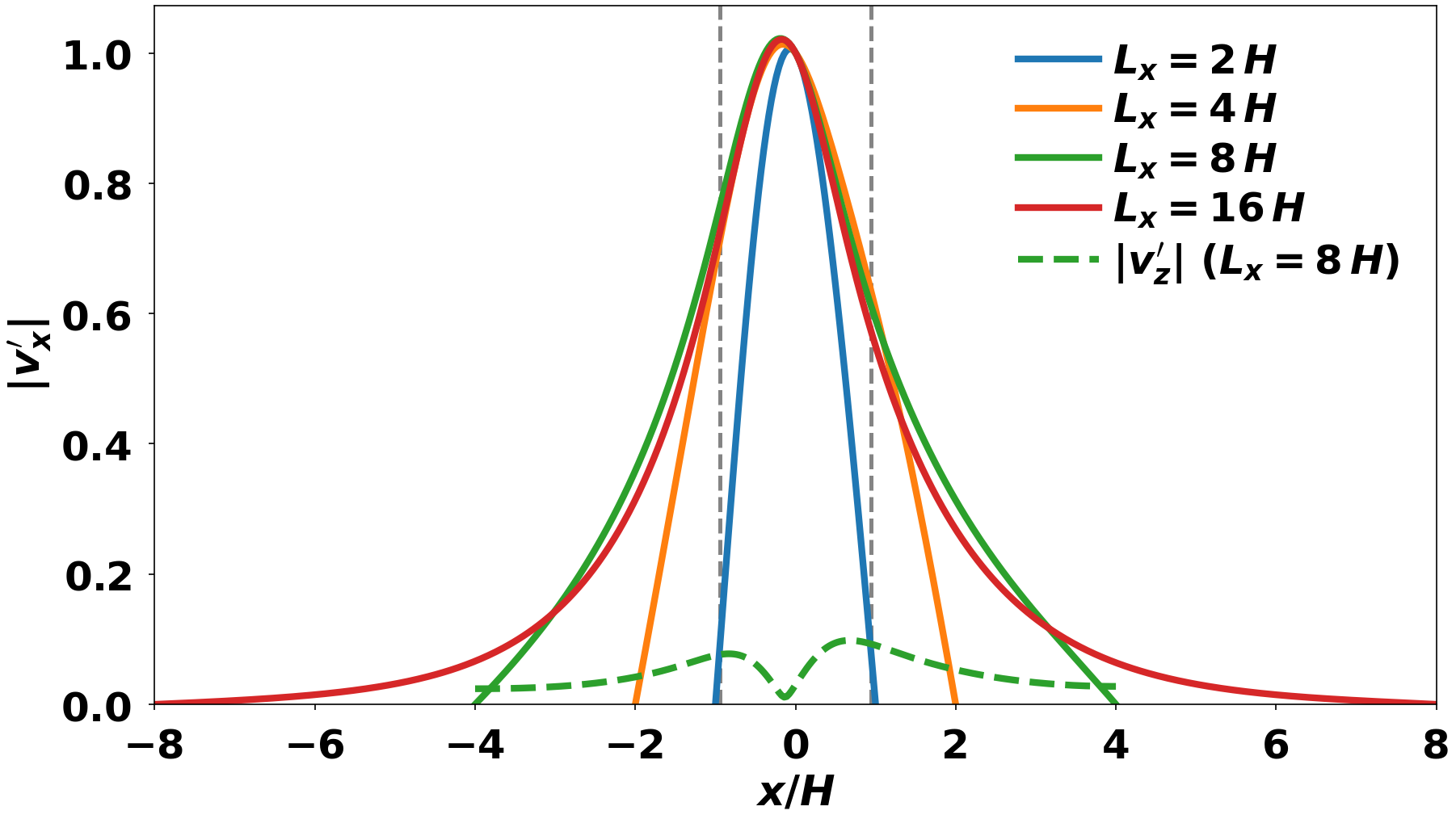}
    \caption{Magnitude of the radial velocity perturbation of linear COS modes in a disk with the fiducial buoyancy gap profile (solid). For $L_x=8H$, the corresponding solution for the vertical velocity perturbation is also shown (dashed).
    \label{fig:gap_vx_vs_Lx}}
\end{figure}

In Fig. \ref{fig:gap_vx_vs_Lx}, we compare the linear radial velocity perturbations between different domain sizes for the fiducial gap profile. Here, we normalize the eigenfunctions such that $|v_x^\prime|=1$ at $x=0$. As expected,  activity is maximal in the mid-layer where $\nrsq < 0$, demarcated by the vertical dashed lines. However, we find non-negligible amplitude outside the mid-layer that increases with $L_x$, only converging when $L_x\gtrsim 8H$. For $L_x=8H$, we also plot the corresponding vertical velocity perturbation $|v_z^\prime|$, which is much smaller than $|v_x^\prime|$, but also less peaked in the mid-layer.

The fact that perturbations extend across the entire domain demonstrates the global impact of the COS, even when $\nrsq<0$ is met only locally; \cite{lehmann24} found a similar result in their cylindrical analysis.

\subsection{Nonlinear simulations}
\begin{figure}
    \centering
    \includegraphics[width=\linewidth]{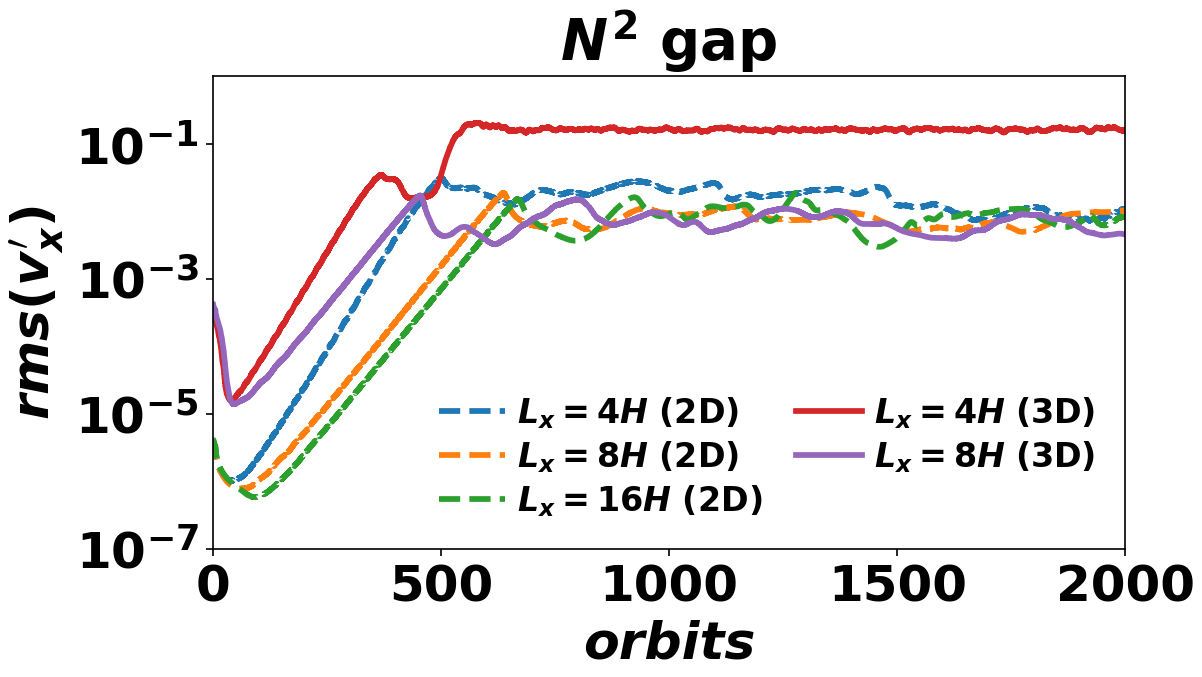}
    \caption{RMS radial velocity evolution for identical $N^2$ gap profiles but varying the domain size $L_x$ under axisymmetry (2D, dashed) and full 3D (solid).
    \label{fig:gap_vx_compare}}
\end{figure}

We present simulations with identical $\nrsq$ gap profiles but increasing radial domains, $L_x=4H$, $8H$, and $16H$. Fig. \ref{fig:gap_vx_compare} shows the $\mathrm{RMS}(v_x^\prime)$ evolution for the axisymmetric (2D) runs as the dashed curves. Consistent with linear theory, a constrained domain with $L_x=4H$ yields artificially higher growth rates and saturation amplitudes. Convergence is approximately obtained for $L_x\gtrsim 8H$ as in linear theory.

\begin{figure}
    \centering
    \includegraphics[scale=0.38,clip=true,trim=2.25cm 0cm 0cm 0cm]{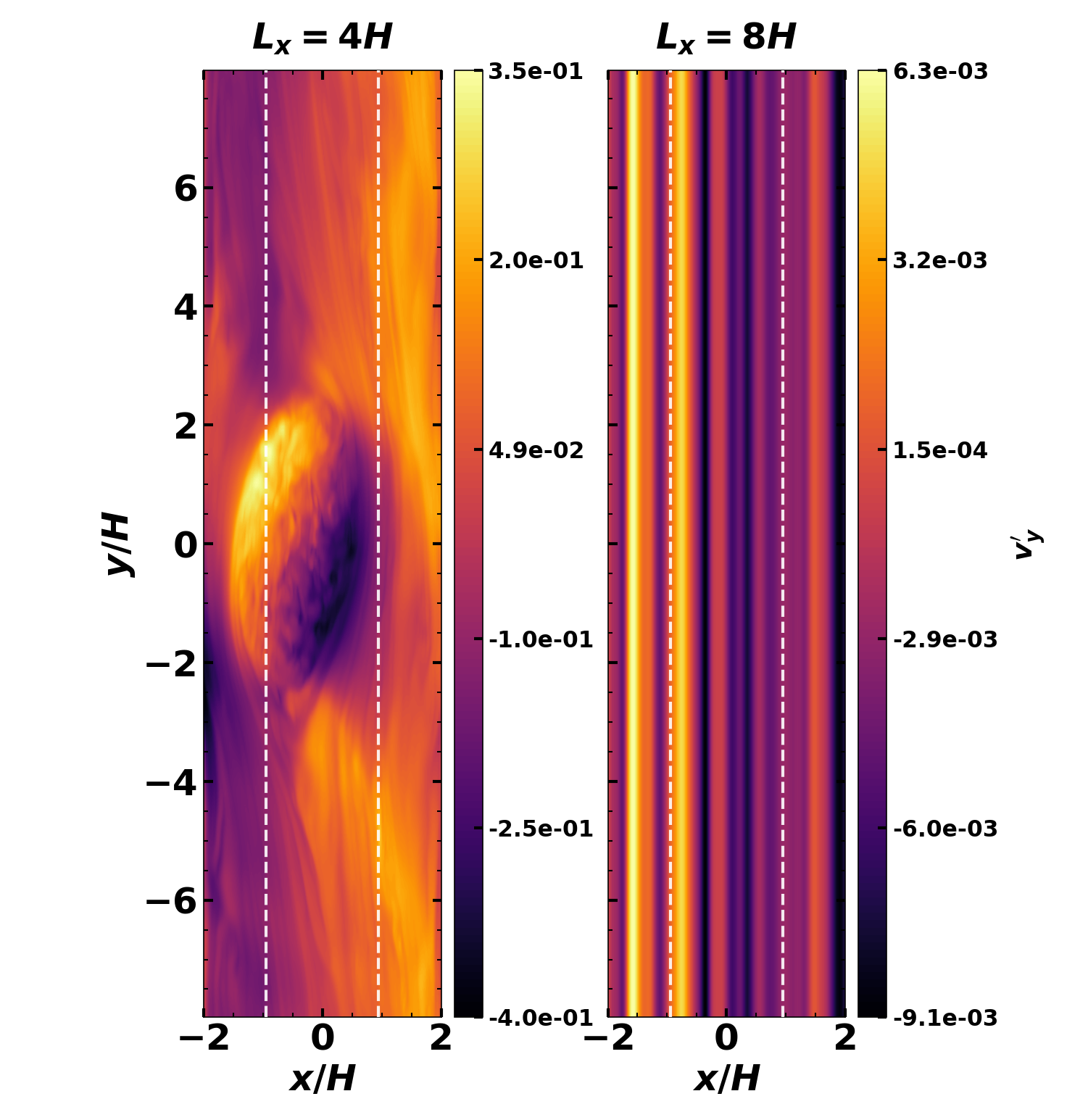}
    \caption{Midplane azimuthal velocity perturbations from 3D simulations with the same $N^2$ gap profile, but for a total domain size of $L_x=4H$ (left) and $L_x=8H$ (right), at $1000$ orbits. White dashed lines mark where the equilibrium $\nrsq=0$.
    \label{fig:gap_3D_vy}}
\end{figure}

We repeat the $L_x=4H$ and $8H$ runs in 3D, shown as solid curves in Fig. \ref{fig:gap_vx_compare}. We find that the domain size can have a significant impact on the nonlinear outcome: for $L_x=4H$, vortex formation is observed, reflected in a jump in $\mathrm{RMS}(v_x^\prime)$ from its initial saturation at $\sim 10^{-2}$ to $\sim 10^{-1}$. However, the $L_x=8H$ run remains at a similar amplitude to its axisymmetric counterpart (comparing the purple solid to the orange dashed curves), {since the system does not form vortices, as shown in Fig. \ref{fig:gap_3D_vy} by the midplane azimuthal velocity perturbation.}

\subsection{Propensity for vortex formation across gap profiles}

\begin{figure*}
    \centering
    \includegraphics[width=\linewidth]{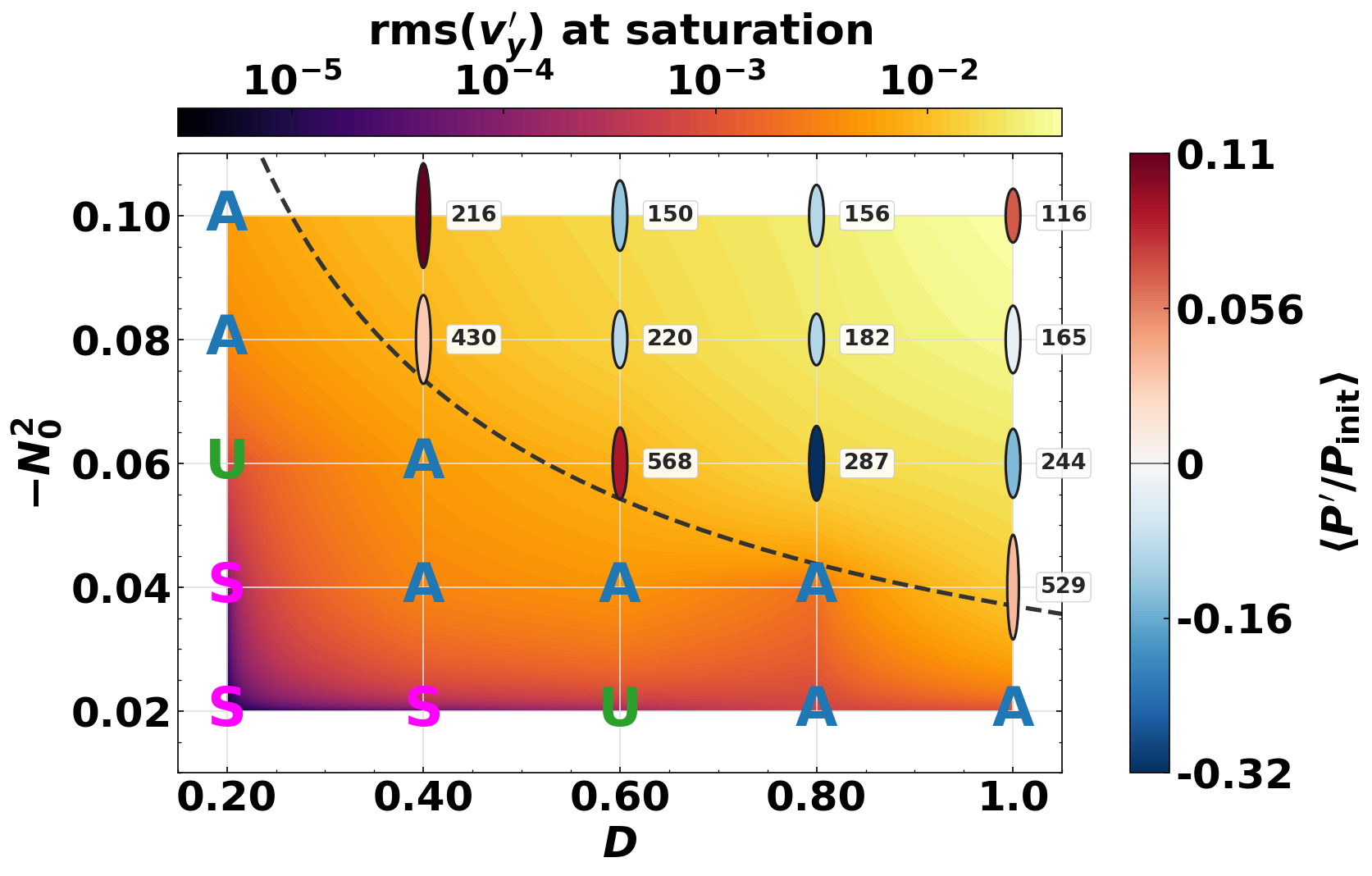}
    \caption{State of 3D simulations for disks with different buoyancy gap profiles in terms of the dimensionless gap depth ($\mathcal{N}_0^2$) and width ($D$). Here, `S' indicates stability; `U' indicates the run remained in the linear growth phase at the end of the simulation; `A' indicates saturation into an axisymmetric state; the remaining cases above the dashed curve produce vortices; see the main text for details.
    \label{fig:3Dsurvey}}
\end{figure*}

We now conduct a parameter survey across the gap depth $\mathcal{N}_0^2\in[-0.1,-0.02]$ and width $D\in[0.2,1.0]$ at fixed $L_x=8H$. Fig. \ref{fig:3Dsurvey} classifies 4 nonlinear outcomes: `S' for stable runs where perturbations decay; `U' for unstable runs that remain in the linear growth phase at 2000 orbits; `A' for runs that grow and saturate but remain axisymmetric; the remaining runs produce vortices, which are identified by inspection (based on $\rossby$) and represented by ellipses with corresponding aspect ratios. Each ellipse is colored by the average fractional pressure perturbation {($P^\prime/P_\mathrm{init}$, where $P^\prime \equiv P - P_\mathrm{init}$ and $P_\mathrm{init}$ is the initial pressure profile)} in the vortex.

{We further annotate the time at which the averaged stress $\alpha$ flips from negative to positive, which was found to empirically mark the transition from axisymmetric to non-axisymmetric flow and approximately track the onset of vortex formation. Finally, the} background color scale shows the box-averaged $\mathrm{RMS}(v_y^\prime)$ measured over 100 orbits after the end of the exponential growth phase (`A' and vortex runs) or at the end of the simulations (for `S' and `U' runs).

We find vortex formation requires a sufficiently deep or wide gap with an empirical boundary:
\begin{align}
\left|\mathcal{N}^2_0\right| > 0.037 D^{-0.75}.\label{vortex_condition}
\end{align}
This boundary approximately coincides with a critical saturation amplitude of
\begin{align}
    \mathrm{RMS}(v_y^\prime) \gtrsim 7\times 10^{-3}.
\end{align}
Axisymmetric (A) runs saturate at
$\mathrm{RMS}(v_y^\prime) \le 5.4\times 10^{-3}$, whereas
vortex-forming runs all exceed $\mathrm{RMS}(v_y^\prime)\ge 8.2\times 10^{-3}$. Stable (S) and unsaturated (U) cases
remain far below this threshold with $\mathrm{RMS}(v_y^\prime)\lesssim 5\times 10^{-4}$.

We measure vortex aspect ratios $3.5\lesssim \chi \lesssim 9$, but find no clear trend between $\chi$ and the gap shape. However, roughly speaking, late-forming vortices in deep and narrow gaps, as well as shallow but wide gaps, appear most elongated. Strongly unstable profiles, e.g., $N_0^2=-0.1$ and $D=1$, quickly produce large (radial size of order $H$) but compact vortices.

We find that no vortices are true pressure maxima. Pressure gradients are dominated by the radial component, which remains negative when averaged over each vortex. Vortices formed close to the empirical threshold tend to produce pressure enhancements, but these remain weak {with $P^\prime/P_\mathrm{init}\lesssim 0.1$ in the core}.

\begin{figure*}
    \centering
    \includegraphics[width=\linewidth]{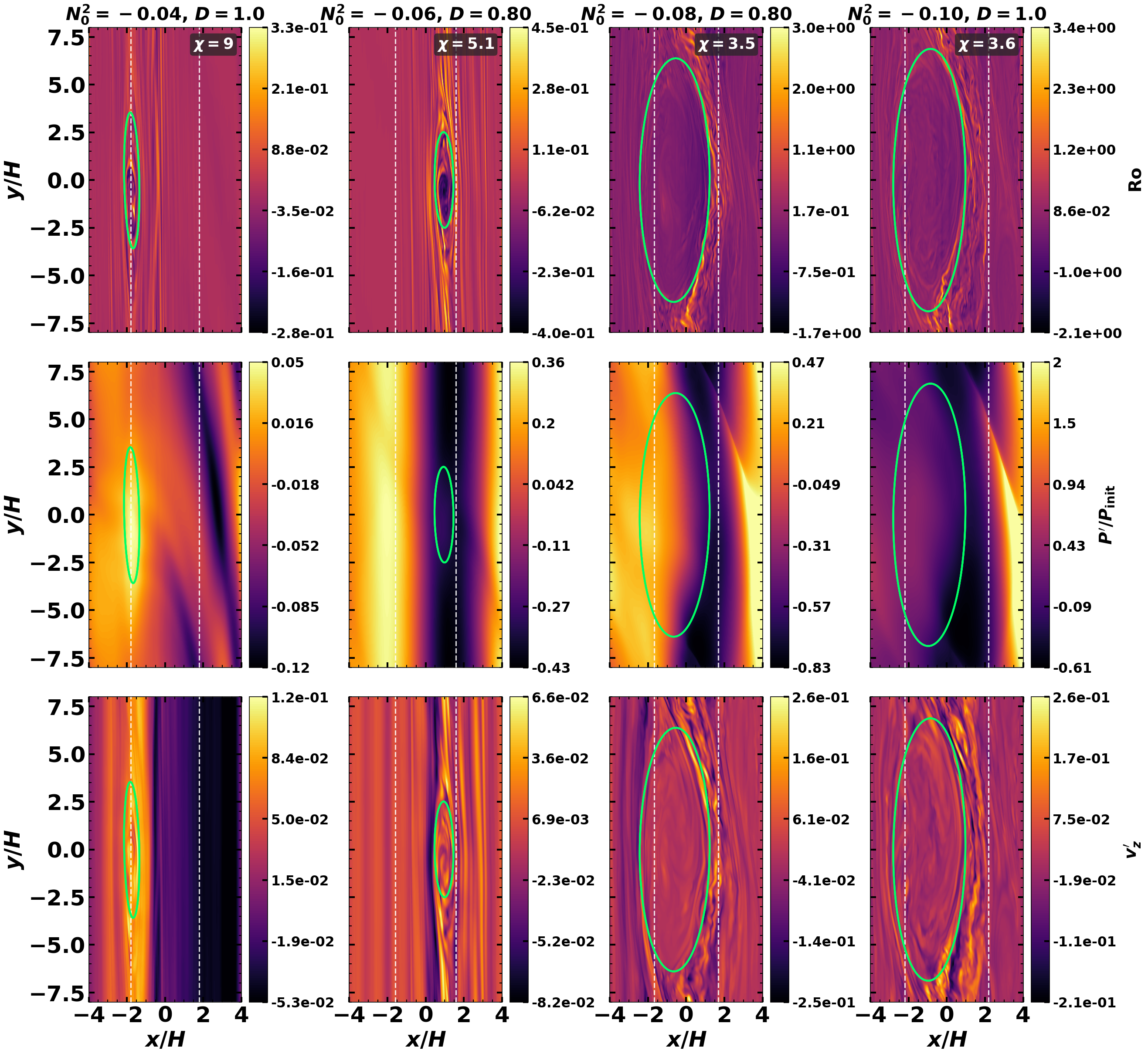}
    \caption{Midplane Rossby number (top), fractional pressure perturbations (middle), and vertical velocities (bottom) for four selected vortex-forming runs from
    the $(\mathcal{N}_0^2,D)$ survey (Fig.~\ref{fig:3Dsurvey}), at
    $t\simeq2000$ orbits. White dashed lines mark where the equilibrium $\nrsq=0$. Green contours are vortex boundaries determined by inspection and refined by fitting an ellipse with the stated aspect ratios ($\chi$).
    \label{fig:3Dsurvey_ro_selected}}
\end{figure*}

Fig.~\ref{fig:3Dsurvey_ro_selected} shows the midplane $\rossby$ (top),  fractional pressure perturbation {($P^\prime/P_\mathrm{init}$}, middle), and vertical velocities (bottom) for four selected vortex-forming runs. We overplot the best-fitting ellipses to the vortex boundaries and label their aspect ratios. Here, we show $P^\prime/P_\mathrm{init}$ to accentuate the {vortex pressure perturbation, which is weak compared to the background.} The white dashed lines mark locations where the equilibrium $\nrsq=0$.

We find that dominant vortices form and remain largely within the negative-$\nrsq$ layer. Vortices form out of a radially smooth disk, rather than being triggered by radial features such as vortensity extrema \citep[c.f. the RWI, e.g.][]{li00}. In fact, by examining the sequence of events, we found that radial vortensity extrema develop \textit{after} vortex formation, suggesting the latter may induce the former.

Starting from the leftmost column with $\mathcal{N}_0^2=-0.04$, $D=1$, which sits just above the empirical boundary (Fig. \ref{fig:3Dsurvey}), the COS only produces a narrow anticyclonic feature with $|\rossby|\lesssim0.3$. The vortex produces a minor pressure enhancement, but is insufficient to overcome the background pressure gradient. A moderately deeper gap ($\mathcal{N}_0^2=-0.06$, $D=0.8$) produces a {small,} negative-$\rossby$ core, with some internal turbulence, as reflected by $v_z^\prime$. However, the vortex corresponds to a pressure deficit and leaves the pressure distribution largely axisymmetric.
The most unstable profiles in the right two columns ($\mathcal{N}_0^2=-0.08$, $D=0.8$ and $\mathcal{N}_0^2=-0.10$, $D=1$) produce large-scale vortices, but neither is a pressure maximum. Notice that small-scale turbulent activity (in $v_z^\prime)$ develops outside of the vortex cores.

\begin{figure}
    \centering
    \includegraphics[width=\linewidth]{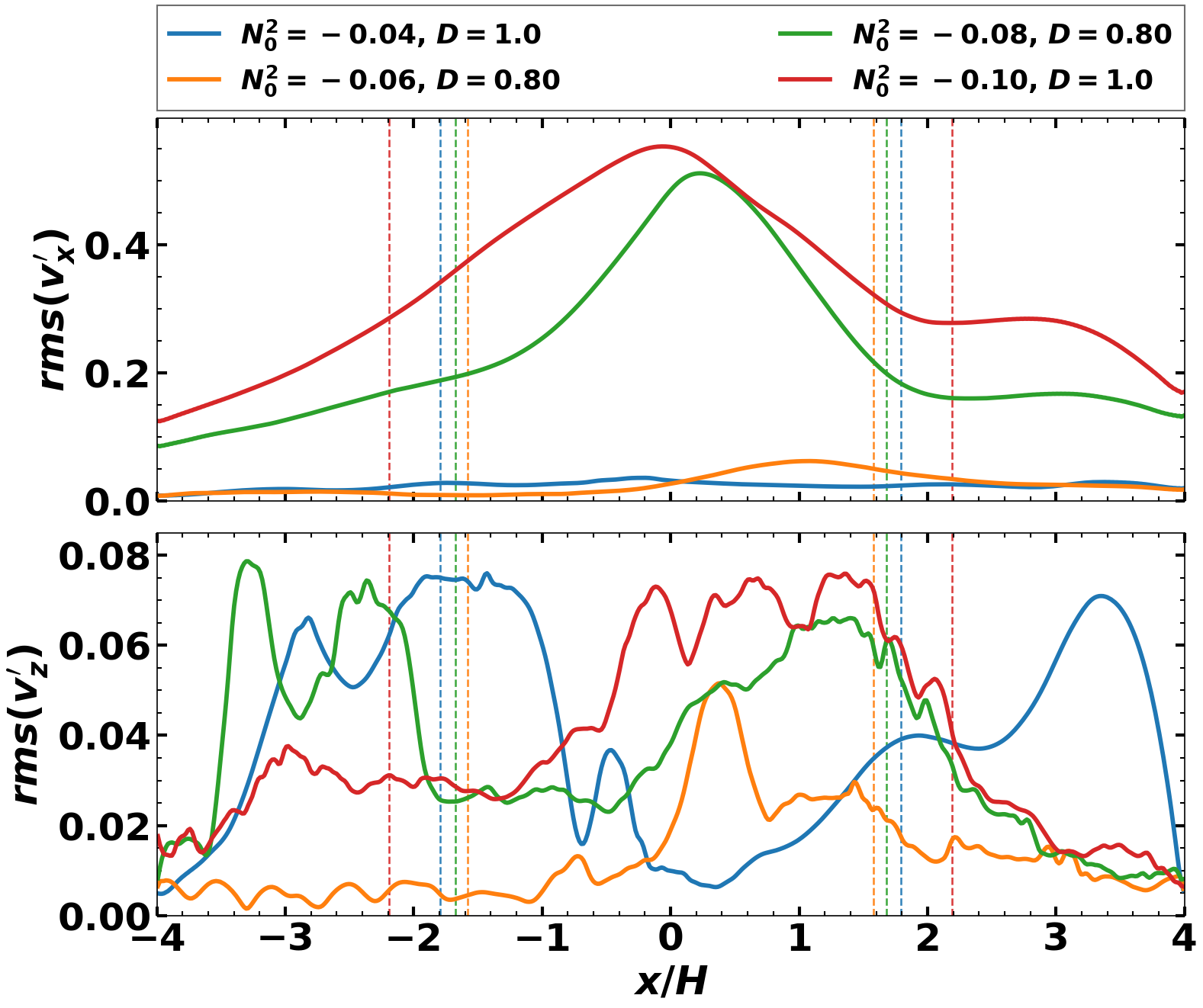}
    \caption{Radial profiles of $\mathrm{RMS}(v_x^\prime)$ (top) and
    $\mathrm{RMS}(v_z^\prime)$ (bottom) for the four selected vortex-forming
    runs in Fig.~\ref{fig:3Dsurvey_ro_selected}, at 2000 orbits.
    Vertical dashed lines mark where the equilibrium $\nrsq=0$, color-matched to each case.
    \label{fig:rmsxz_leak}}
\end{figure}

Fig.~\ref{fig:rmsxz_leak} compares the azimuthal and vertically averaged radial profiles of $\mathrm{RMS}\left(v_{x,z}^\prime\right)$ at the end of the selected vortex runs above. We find $\mathrm{RMS}(v_x^\prime)$  correlates with the buoyancy gap profile: amplitudes are largest around the center and increase with $|\mathcal{N}_0^2|$ and $D$, reaching $\mathrm{RMS}(v_x^\prime)\sim 0.5$ in the most unstable case (red curve). Radial motions decay smoothly into the $\nrsq>0$ zones, but can remain appreciable, with $\mathrm{RMS}(v_x^\prime)\sim0.1$ sustained near the boundaries {in the two most unstable cases}.

Vertical motions are smaller than $\mathrm{RMS}(v_x^\prime)$ for the more unstable cases (red and green curves), but for weaker COS, vertical motion can be comparable to or even dominate over radial ones (blue and orange curves). We also find that more unstable gaps do not always produce the largest vertical velocities. In fact, the most stable (blue) and unstable (red) profiles produce comparable vertical motions.

We also find $\mathrm{RMS}(v_z^\prime)$ is not smooth or centrally peaked, with significant activity developing in the stable flanks (green and blue cases). Thus, meridional activity associated with the COS is radially non-local even when the vortices themselves are confined to $\nrsq\lesssim 0$.

%% file: summary.tex
\section{Discussion}\label{discussion}

\subsection{Utility of the Boussinesq approximation}
We find that the Boussinesq approximation applies best to axisymmetric configurations with constant buoyancy. In this case, linear growth rates match well with the locally global, compressible model (Appendix \ref{code_test}). They saturate at comparable velocity amplitudes and produce similarly negative {Reynolds stresses}. However, the Boussinesq model tends to overestimate zonal-flow strength. Unlike the Boussinesq model, strong, persistent elevator flows do not appear in the compressible runs at the same Reynolds number ($10^5$). However, elevator flows do form in the inviscid, compressible cylindrical models of \citet{lehmann24}. This could suggest viscosity more easily suppresses elevator flows under compressibility.
We find small but noticeable discrepancies in linear growth rates between Boussinesq and compressible models for non-axisymmetric modes, particularly in disks with non-uniform buoyancy profiles. This is not surprising, since the formal derivation of the Boussinesq approximation assumes constant buoyancy \citep{latter17}.

We could not run full 3D Boussinesq simulations with \textsc{dedalus} because they proved computationally expensive for these setups. Nevertheless, we can compare our 3D compressible results to the 3D Boussinesq simulations of \citet{teed25} using the \textsc{snoopy} code \citep{lesur07}. \citeauthor{teed25} find a negative Reynolds stress even when vortices form, indicating inward angular momentum transport. \cite{lesur10} obtained similar results for the SBI in 3D.

We only find a negative {Reynolds stress} for systems that largely remain axisymmetric. We find positive {stresses} for all our vortex-forming runs, reaching {$\alpha$ a few times} $10^{-3}$ on average, which is similar to previous compressible simulations \citep[e.g.][]{lyra14}.

{A positive stress is conventionally attributed to spiral density waves induced by the vortex in the wider disk, which are only possible under compressibility \citep{paardekooper10}. However, in our simulations, the radial domain size limits the propagation of spiral density waves, particularly when the vortex approaches the domain size, leaving little room for the waves. Nevertheless, our compressible runs still produce $\alpha>0$ in such cases, in contrast with the Boussinesq models of \citet{teed25}. This suggests that the incompressible approximation is inadequate even when one is concerned only with vortex-core evolution.
}

We recommend the Boussinesq formulation for a first assessment of a disk's susceptibility to the COS based on linear theory. Modeling the nonlinear COS in the Boussinesq approximation is only accurate in parameter regimes where the system remains axisymmetric without vortex formation, i.e., the weakly nonlinear or wave-turbulence states described by \cite{teed21,teed25}.

\subsection{Vortex formation in realistic disks}
We find that the COS need not always saturate into vortices, specifically when the COS is weaker, e.g., at low $\peclet$ (rapid thermal diffusion). This is consistent with \cite{teed25}'s findings, but differs from previous compressible COS simulations from \cite{lyra14,raettig21}, where vortices appear to be the norm. This likely stems from the latter applying zero physical viscosity. While PPDs have negligible molecular viscosity, they may still possess an effective, floor viscosity provided by another instability, e.g., a weakened form of the VSI. In this scenario, the COS may saturate into axisymmetric zonal flows.

In the more plausible scenario where the midplane $N_r^2$ drops below zero only over a finite radial interval, vortex formation requires a sufficiently deep or wide region of negative $N_r^2$ (Fig. \ref{fig:3Dsurvey}). If we estimate $|N_r^2|\sim O(h^2\Omega^2)$, take $h\simeq 0.05$, and extrapolate from our empirical boundary (Eq. \ref{vortex_condition}), we find a required width of $\gtrsim 36H$, i.e., $N_r^2$ would need to be negative on the global disk scale to trigger vortex formation. Even for $h\simeq0.1$, the {width requirement $\gtrsim 6H$} is still significant. Thus, if $|N_r^2|$ remains small, the COS is likely to saturate in an axisymmetric state, possibly with zonal flows.

{Alternatively, vortices can form over a narrower width of order $H$ if the disk exhibits a strong buoyancy dip with $N_r^2\lesssim -0.05\Omega^2$. Our simulations suggest that the resulting vortex will largely be confined to such regions.}

Interestingly, the condition for vortex formation here is opposite to that through the RWI, which requires a sufficiently peaked vortensity minimum \citep{chang24}. When triggered by a density bump, the minimum bump amplitude increases with increasing bump width \citep{ono16}, making narrow features more susceptible to the RWI. By contrast, COS-induced vortices can develop in a smooth disk provided there is a sufficiently \textit{wide} region with negative $N_r^2$.

\subsection{Implications for dust dynamics}\label{dust_imply}
{Vortices may facilitate planetesimal formation by trapping dust \citep{barge95}. These dust traps are conventionally attributed to pressure maxima, which is sufficient but not strictly necessary. More fundamentally, provided the vortex aspect ratio is large enough \citep[$\chi > 2$, ][]{lyra13}, drag forces cause dust to lose angular momentum and spiral inward to the vortex center. Indeed, previous simulations show that COS-induced vortices concentrate dust effectively, possibly to the point of self-gravitational collapse \citep{raettig21,lyra24,lehmann25}.

The vortices in our simulations generally do not correspond to a steady, smooth flow with persistent pressure maxima. For strong COS, the vortex aspect ratio can drop to $1.7 \lesssim \chi\lesssim 3$, where the midplane pressure becomes a saddle point, which is qualitatively consistent with local vortex models when they are compact \citep{railton14}. While this does not technically prohibit dust trapping, it is susceptible to vigorous EI  \citep{lesur09b}. Together with rapid oscillations in the vortex's large-scale structure, dust trapping may become less efficient.

In this regard, elongated vortices ($\chi\gtrsim 4$), obtained in models with higher $\peclet$ or with buoyancy dips just above the vortex-formation threshold, offer better prospects for planetesimal formation, as these are subject to weaker EI. However, the COS necessarily involves a non-zero background radial gradient, which drives a global dust drift. In particular, vortices in buoyancy dips present at most a weak local pressure enhancement (and often a deficit) that cannot overcome the background profile.
Whether dust can be efficiently trapped then depends on the trapping and drift timescales across the vortex.
}

We also find significant vertical motions, approaching $10\%$ of the sound speed. If we assume a turbulent correlation time of $0.1\Omega^{-1}$ and take $|v_z|\sim 0.05c_s$, we can estimate the vertical diffusion coefficient as $D_z\sim 10^{-4} c_s H $. For grains with stopping times $\taus \sim 0.01\Omega^{-1}$ to $0.1\Omega^{-1}$, this would imply a particle scale height of $H_\mathrm{d}/H\simeq \sqrt{D_z/\taus c_s^2}\sim 0.03$--$0.1$.
{This is comparable to the dust scale heights measured by \cite{lehmann25} in their cylindrical, dusty COS simulations, where they find $H_\mathrm{d}/H\simeq 0.02$--$0.05$ at solar metallicity $Z=0.01$. Our inferred $H_\mathrm{d}$} already prevents the midplane dust-to-gas ratio $\epsilon = Z/(H_\mathrm{d}/H) \simeq 0.1$--$0.3$ from reaching unity, as required for triggering strong clumping via the streaming instability \citep[e.g.][]{lim25}.

\subsection{Caveats and outlook}\label{caveats}
Our unstratified models neglect vertical buoyancy and vertical shear, which are generally non-zero off of the disk midplane. In this case, the Goldreich–Schubert–Fricke Instability, or VSI, becomes applicable \citep[e.g.][]{nelson13,barker15,lin15}. In fact, in stratified models, $N_r^2$ need not be negative for instability \citep{klahr26a}. Future work will generalize our setup to stratified disks by utilizing the current equilibrium solutions as midplane profiles. These will serve as local 3D versions of the axisymmetric global simulations (albeit limited domain) recently presented in \cite{klahr26b}. This will allow us to study how realistic stratification and finite thermal diffusion affect vortex formation and evolution.
Our simulations include {explicit} viscous dissipation with an equivalent {$\alpha_\mathrm{visc}=10^{-5}$}.
\citetalias{teed21} found that for sufficiently low viscosity, the axisymmetric COS saturates into persistent zonal flows; and the results of \cite{teed25} further suggest such states would likely break up into vortices. Future work should thus examine how the vortex-forming boundary depends on the floor viscosity, particularly for buoyancy gaps{, i.e. whether vortices can develop for shallower and narrower gaps with decreasing viscosity.}

{Finally, our radial boundary treatment, where we fix the density and velocities while imposing vanishing heat flux, does not remove reflections completely. A test run with damping zones \citep{valborro06} applied to the fiducial 3D run presented in \S\ref{3D_runs} (constant $\nrsq=-0.05$ and $\peclet=10$) in fact produced saturated RMS velocities and stresses that were $\sim 25\%$ and $\sim 60\%$ larger, likely due to the continuous restoration of the unstable buoyancy profile near the boundaries. Vortex formation, its properties, and evolution were qualitatively similar. Nevertheless, future work should quantify the effect of radial boundary conditions.
}

\section{Summary}\label{summary}
In this paper, we present nonlinear simulations of the COS in the midplane of PPDs when the squared radial buoyancy frequency $N_r^2<0$. We develop a novel \textit{locally global} approach based on the compressible shearing box approximation. Our model enables precise control of the disk's initial $N_r^2$ profile, which then evolves freely. This is unlike the standard Boussinesq approximation, in which buoyancy is treated as a fixed external driving source. Axisymmetric compressible and Boussinesq simulations evolve similarly, but the latter tends to overestimate zonal flow amplitudes.

In full 3D with an initially uniform buoyancy frequency, the COS saturates into vortices for sufficiently unstable disk parameters, consistent with previous work. Strong instability produces a compact, internally turbulent vortex, {often corresponding to a pressure saddle point}, whereas weaker instability (here obtained with slower thermal diffusion) produces an elongated, internally smooth vortex with {a true pressure maximum}.

We then investigate profiles in which $N_r^2$ drops below zero only in a finite disk region. We find that these buoyancy gaps produce vortices only when they are sufficiently deep or wide. {Such vortices do not constitute genuine pressure maxima due to the background radial pressure gradient. Their dust-trapping efficiency against the radial drift across the vortex needs to be clarified with explicit simulations including dust grains.
}

%% file: appendix.tex
{
\section{Viscous heating timescales}\label{tvisc_vs_tcond}
In \S\ref{viscosity_model}, we introduced a time-independent sink to define thermal equilibrium with viscous heating (Eq. \ref{visc_cool}). This can be regarded as an additional cooling term to thermal diffusion. The ratio of these terms, to order-of-magnitude, is
\begin{align}
\left|\frac{\kappaT\nabla^2 T^\prime}{Q_\mathrm{visc}^\prime}\right|
\sim
\frac{K}{1 + K|\bmv^\prime/c_{s0}|}
\cdot\left|
\frac{T^\prime/T}{\bmv^\prime/c_{s0}}\right|
\cdot
\frac{\reynolds}{\peclet},
\end{align}
where $K=kH$ is a dimensionless wavenumber. On the box scales ($K\sim 1$) and for the subsonic, nearly incompressible dynamics observed, with $ \left|T^\prime/T\right|\sim \left|\bmv^\prime/c_s\right|\sim 0.1$, the above ratio is $\sim \reynolds/\peclet$, which is $\gtrsim 10^2$ for runs considered. Thus, the viscous heating term is negligible. It is only needed to establish the basic state.
}

\section{Global linear COS modes}\label{global_linear}

We derive a radially global linear model of the COS in the shearing-box geometry, without applying shearing-periodic radial boundary conditions. These are similar to the cylindrical analysis of \cite{lehmann24}, with the main difference being
\begin{inparaenum}[(a)]  \item the adoption of thermal diffusion; and
\item the allowance of non-axisymmetric modes
\end{inparaenum}
in the current analysis. For simplicity, we neglect viscosity in the linear models, which would increase the order of the final ordinary differential equations.

We consider Eulerian perturbations $f^\prime$ and let
\begin{align}
   f^\prime \to \operatorname{Re}\left[f^\prime(x)\exp{\left(\sigma t + \ii k_y y + \ii k_z z \right)}\right],
\end{align}
where $f^\prime(x)$ is a complex eigenfunction, $\sigma$ is the complex growth rate, and $k_{y,z}$ are real azimuthal and vertical wavenumbers. We take $k_{y,z}>0$ without loss of generality.

\subsection{Compressible model}\label{linear_compressible}
Inserting the above perturbations in the compressible model (Eqs. \ref{eq_mass}--\ref{eq_energy}) without viscosity and linearizing, we obtain:

\begin{align}
                &\sbar\frac{\rho^\prime}{\rho} + v_x^\prime \frac{d\ln{\rho}}{d x} + \nabla\cdot\bmv^\prime = 0,\label{linear_compress_mass}\\
     &\sbar \bmv^\prime + v_x^\prime \frac{d u_y}{dx}\yhat = 2\Omega v_y^\prime \xhat - \frac{\Omega}{2}v_x^\prime \yhat + \frac{\rho^\prime}{\rho^2}\frac{dP}{dx}\xhat - \frac{P^\prime}{\rho}\frac{d\ln{\rho}}{dx}\xhat - \nabla \left(\frac{P^\prime}{\rho}\right),\label{linear_compress_mom}\\
     &\sbar\frac{T^\prime}{T} + v_x^\prime \frac{d\ln{T}}{d x} + (\gamma-1)\nabla\cdot\bmv^\prime = \mathcal{D}(x) \frac{\nabla^2 T^\prime}{T}, \label{linear_compress_energy}
\end{align}
with
\begin{align}
&\sbar = \sigma + \ii k_y v_y,\\
&\nabla\cdot\bmv^\prime = \frac{d v_x^\prime}{dx} + \ii k_y v_y^\prime + \ii k_z v_z^\prime,\\
&\mathcal{D}(x) = \frac{\mu\kappaT(\gamma-1)}{\mathcal{R}\rho(x)}.
\end{align}
The quantity $\sbar$ is also termed the Doppler-shifted frequency. Note that the thermal diffusion coefficient $\mathcal{D}$ is non-uniform. Defining the variables
\begin{align}
    W^\prime \equiv \frac{P^\prime}{\rho}, \quad \Theta^\prime \equiv \frac{T^\prime}{T},
\end{align}
the above constitutes the following fourth-order linear differential equation eigenvalue problem for $(W^\prime, \Theta^\prime, \Theta_x^\prime, v_x^\prime)$:
\begin{align}
   & \frac{d v_x^\prime}{dx}
     =  - \left(\sbar Q^\prime + v_x^\prime\frac{d\ln{\rho}}{dx}  +\ii k_y v_y^\prime + \ii k_z v_z^\prime \right),\\
    &\frac{dW^\prime}{dx} = 2\Omega v_y^\prime + \frac{1}{\rho}\frac{d P}{dx}Q^\prime - \frac{d\ln{\rho}}{dx}W^\prime - \sbar v_x^\prime,\\
    & \frac{d\Theta^\prime}{dx} = \Theta_x^\prime\\
    & \frac{d\Theta_x^\prime}{dx} = \left(\frac{\sbar}{\mathcal{D}} - \frac{1}{T}\frac{d^2T}{dx^2} + k_y^2+k_z^2\right)\Theta^\prime + \frac{d\ln{T}}{dx}\left(\frac{v_x^\prime}{\mathcal{D}} - 2 \Theta_x^\prime \right) - \frac{(\gamma-1)}{\mathcal{D}}\left(\sbar Q^\prime + v_x^\prime \frac{d\ln{\rho}}{dx}\right),
\end{align}
with
\begin{align}
    &Q^\prime  = \frac{\rho^\prime}{\rho} =  \frac{\rho}{P}W^\prime - \Theta^\prime \\
    &v_y^\prime = - \frac{1}{\sbar}\left[\left(\frac{\Omega}{2}+ \frac{du_y}{dx}\right)v_x^\prime + \ii k_y W^\prime\right],\\
    & v_z^\prime = - \frac{\ii k_z}{\sbar}W^\prime.
\end{align}
We solve this linear eigenvalue problem subject to $v_x^\prime = \Theta_x^\prime=0$ at the radial boundaries.

\subsection{Boussinesq model}\label{linear_Bouss}

Similarly, we linearize the Boussinesq model in the inviscid limit (Eqs. \ref{bouss_mass}--\ref{bouss_energy}) to obtain
\begin{align}
    & \nabla\cdot\vprime = 0,\\
     &\sbar \vprime = 2\Omega \vyprime \xhat - \frac{\Omega}{2}\vxprime \yhat - N^2 \theta^\prime \xhat  - \nabla W^\prime,\\
     &\sbar\theta^\prime = \vxprime + \xi \nabla^2\theta^\prime,
\end{align}
or equivalently
\begin{align}
     & \frac{d \vxprime}{dx}
     =  - \left(\ii k_y \vyprime + \ii k_z \vzprime \right),\\
     &\frac{dW^\prime}{dx} = 2\Omega \vyprime -N^2\theta^\prime - \sbar \vxprime,\\
     & \frac{d\theta^\prime}{dx} = \theta_x^\prime\\
    & \frac{d\theta_x^\prime}{dx} = \left(\frac{\sbar}{\xi} + k_y^2+k_z^2\right)\theta^\prime - \frac{\vxprime}{\xi},
\end{align}
with
\begin{align}
    \sbar &= \sigma - \frac{3}{2}\ii k_y\Omega x, \\
    v_y^\prime &= -\frac{1}{\sbar}\left(\frac{\Omega}{2}\vxprime + \ii k_y W^\prime\right),\\
    v_z^\prime &= -\frac{\ii k_z W^\prime}{\sbar}.
\end{align}
We apply $\vxprime = \theta_x^\prime=0$ at the radial boundaries for consistency with the compressible model.

\section{Code test}\label{code_test}

We test our COS implementation in the \textsc{idefix} and \textsc{dedalus} codes by initializing the simulations with a clean eigenmode as a perturbation. To do so, we solve the ODEs defined in \S\ref{linear_compressible} and \S\ref{linear_Bouss} using a standard shooting method from the inner radial boundary and to the outer boundary, subject to the boundary conditions defined above. We also apply these in the \textsc{idefix} and \textsc{dedalus} simulations. For \textsc{idefix}, we achieve this by setting the velocity fields in the ghost zones to their equilibrium values, and setting the pressure and density fields such that $d\left(P^\prime/P\right)/dx = d\left(\rho^\prime/\rho\right)/dx = 0$. In both codes, we use $\reynolds=10^9${, which is essentially the inviscid limit.}  We measure growth rates over the first 50 orbits. Table \ref{tab:growth_rates2} summarizes the code-test runs. The growth rates agree to {within about $1\%$}.

\begin{deluxetable*}{llcccc}
\tablecaption{Comparison of simulation and theoretical growth rates of axisymmetric and non-axisymmetric COS modes. Theoretical growth rates are obtained in the inviscid limit ($\reynolds\to\infty$). All simulations use $\reynolds = 10^9$. \label{tab:growth_rates2}}
\tablehead{
\colhead{Mode} &
\colhead{Code} &
\colhead{$N^2$} &
\colhead{Model} &
\colhead{Simulation Growth Rate$/\Omega$} &
\colhead{Theory Growth Rate$/\Omega$}
}
\startdata
Axisymmetric & \textsc{idefix} & Constant & Compressible & 9.926404347878873e-03 & 9.950621163545118e-03 \\
Axisymmetric & \textsc{dedalus} & Constant & Boussinesq & 1.052468432295640e-02 & 1.052639703665898e-02 \\
Axisymmetric & \textsc{idefix} & Gap & Compressible & 7.045745615998450e-03 & 7.075561060209062e-03 \\
Axisymmetric & \textsc{dedalus} & Gap & Boussinesq & 7.912582711087843e-03 & 7.914002006283873e-03 \\
Non-axisymmetric & \textsc{idefix} & Constant & Compressible & 9.827221535624254e-03 & 9.820417222130708e-03 \\
Non-axisymmetric & \textsc{dedalus} & Constant & Boussinesq & 8.850828288909474e-03 & 8.849644598637950e-03 \\
Non-axisymmetric & \textsc{idefix} & Gap & Compressible & 3.510623037897526e-03 & 3.550151962599600e-03 \\
Non-axisymmetric & \textsc{dedalus} & Gap & Boussinesq & 4.936479161661075e-03 & 4.930141479047124e-03 \\
\enddata
\end{deluxetable*}

\subsection{Axisymmetric modes}
We first test the codes with axisymmetric perturbations ($k_y=0$) and $k_z = \pi/H$. The box size is $L_x = L_z = 2H$, which encloses one vertical wavelength. We adopt a resolution of $N_x\times N_z = 128\times 128$. We consider two buoyancy profiles: a constant $\mathcal{N}^2=-0.05$ and a gap profile with $\mathcal{N}_0^2=-0.05$, $\mathcal{N}^2_\infty=0.01$, and $D=0.5$.

\begin{figure*}
    \centering
    \includegraphics[scale=0.45]{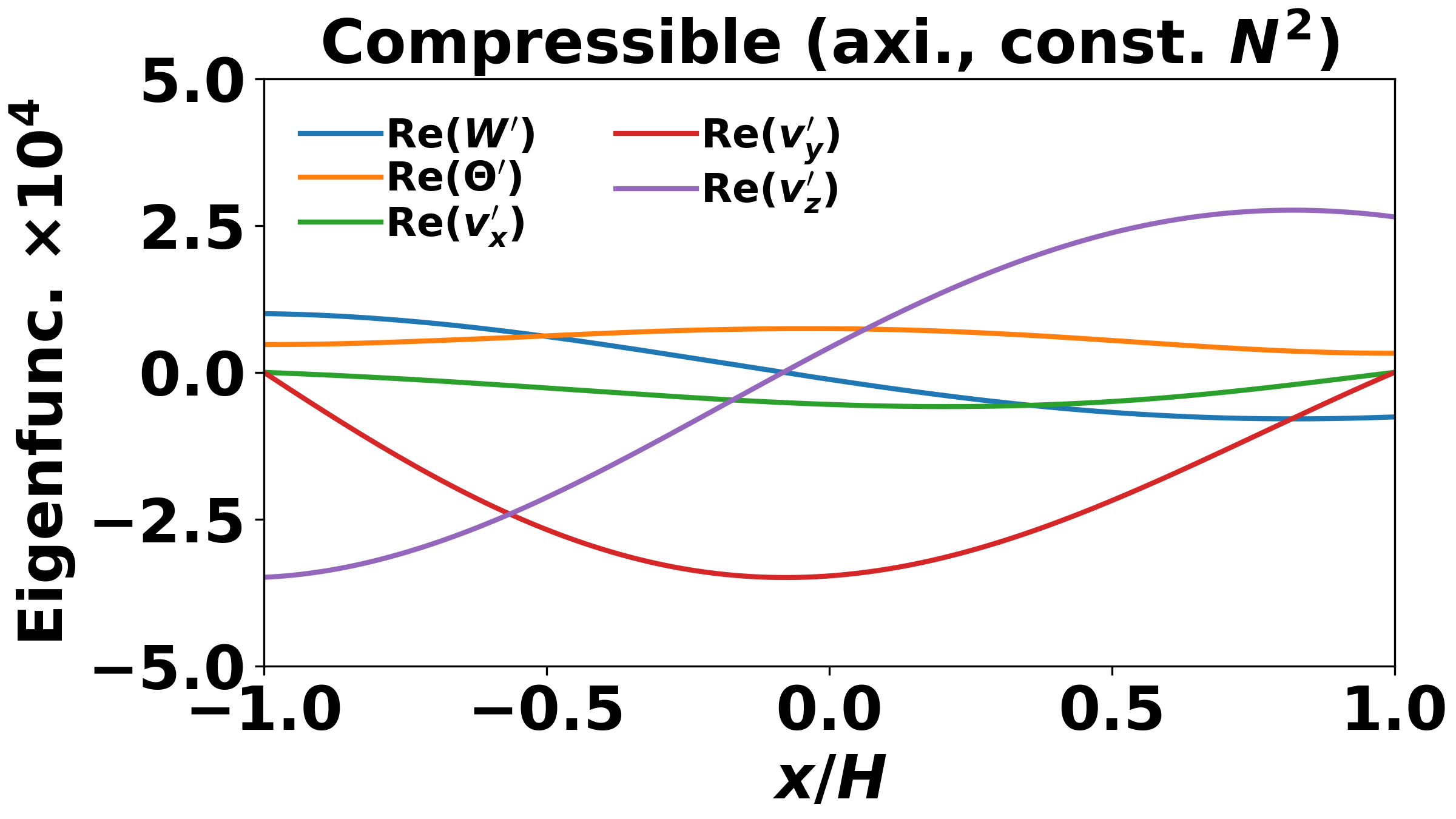}\includegraphics[scale=0.45,clip=true,trim=2cm 0cm 0cm 0cm]{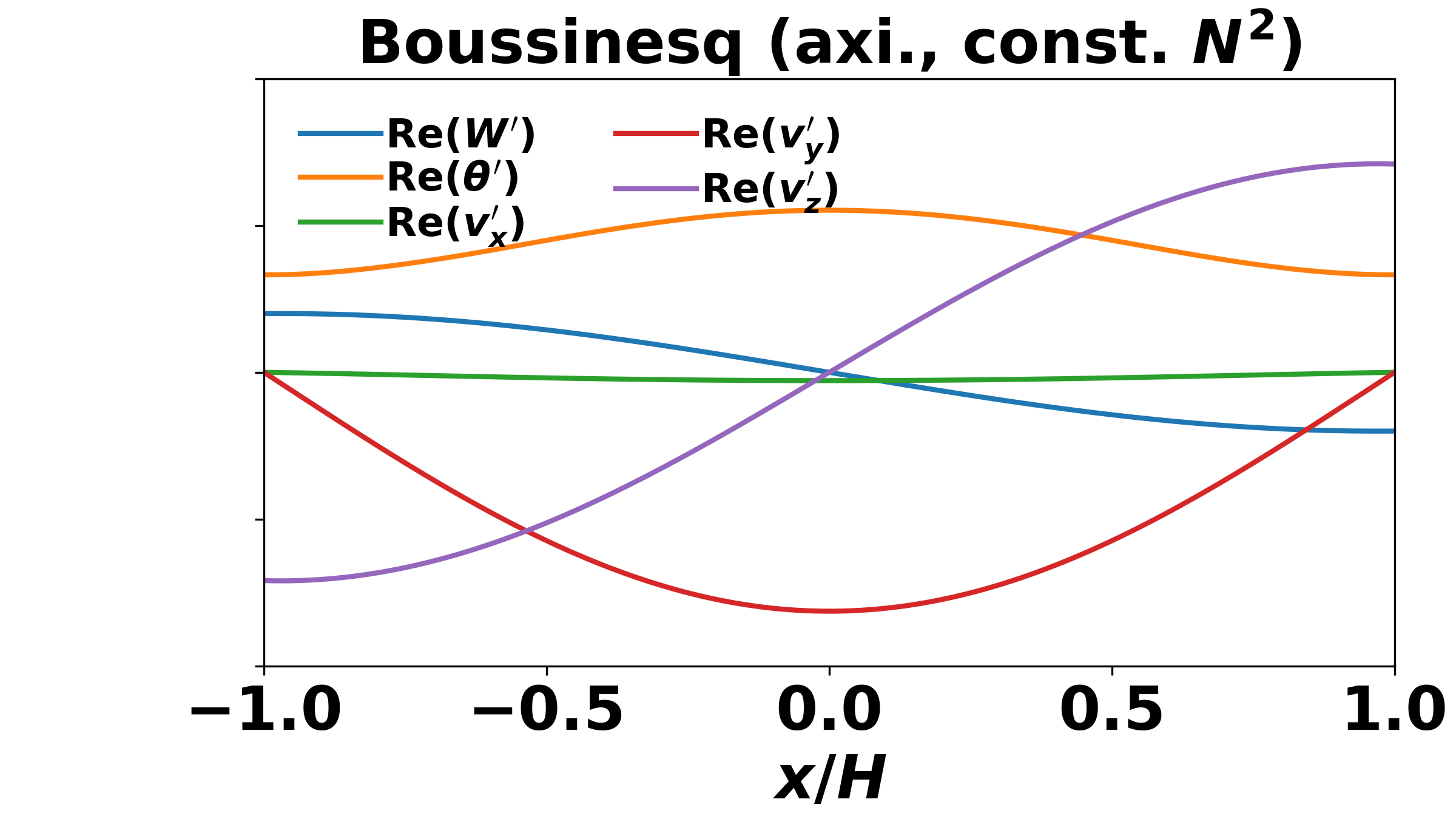}
    \caption{Computed eigenfunctions as used to initialize the axisymmetric code tests for the compressible setup using \textsc{idefix} (left) and the Boussinesq setup using \textsc{dedalus} (right), both with a constant $\nrsq$.
    \label{code_test_axi_eigenmodes}}
\end{figure*}

In Fig. \ref{code_test_axi_eigenmodes}, we plot the (real) eigenfunctions computed from the linearized compressible and Boussinesq equations for the constant $\nrsq$ cases. These are normalized such that $W^\prime=10^{-4}$ at $x=-L_x/2$. The Boussinesq amplitudes and growth rates are slightly larger than in the compressible case. Nevertheless, the resemblance between the two panels lends confidence to the equivalence of the two approaches in modeling the COS in the linear regime. Results for a $\nrsq$ gap are similar.

\begin{figure}
    \centering
    \includegraphics[width=\linewidth]{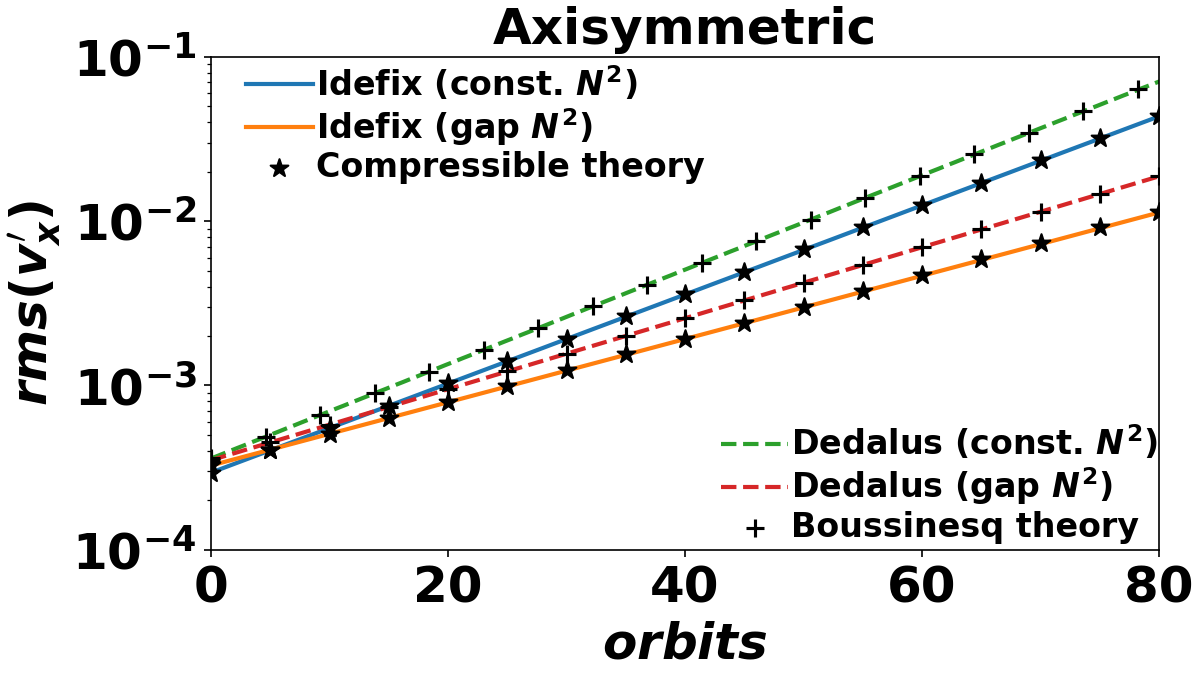}
    \caption{Axisymmetric code tests. The $\mathrm{RMS}(v_x^\prime)$ evolution (lines) are compared with the expected growth based on linear theory (symbols). Both the compressible model run with \textsc{idefix} (solid curves, stars) and the Boussinesq model run with \textsc{dedalus} (dashed, pluses) are shown.
    \label{code_test_axi}}
\end{figure}

Fig. \ref{code_test_axi} shows the evolution of the $\mathrm{RMS}(v_x^\prime)$ for the \textsc{idefix} (compressible) and \textsc{dedalus} (Boussinesq) runs compared to that expected from linear theory, which shows a good match.

\subsection{Non-axisymmetric modes}

We next test a non-axisymmetric mode with $k_y = \pi/10H$. We set $L_y = 20H$ to cover one azimuthal wavelength and use a resolution of $N_y = 128$. We choose these elongated perturbations so the growth rates remain non-negligible. We retain $k_z=\pi/H$ and the same meridional domain and resolution as above.

\begin{figure*}
    \centering
    \includegraphics[scale=0.45]{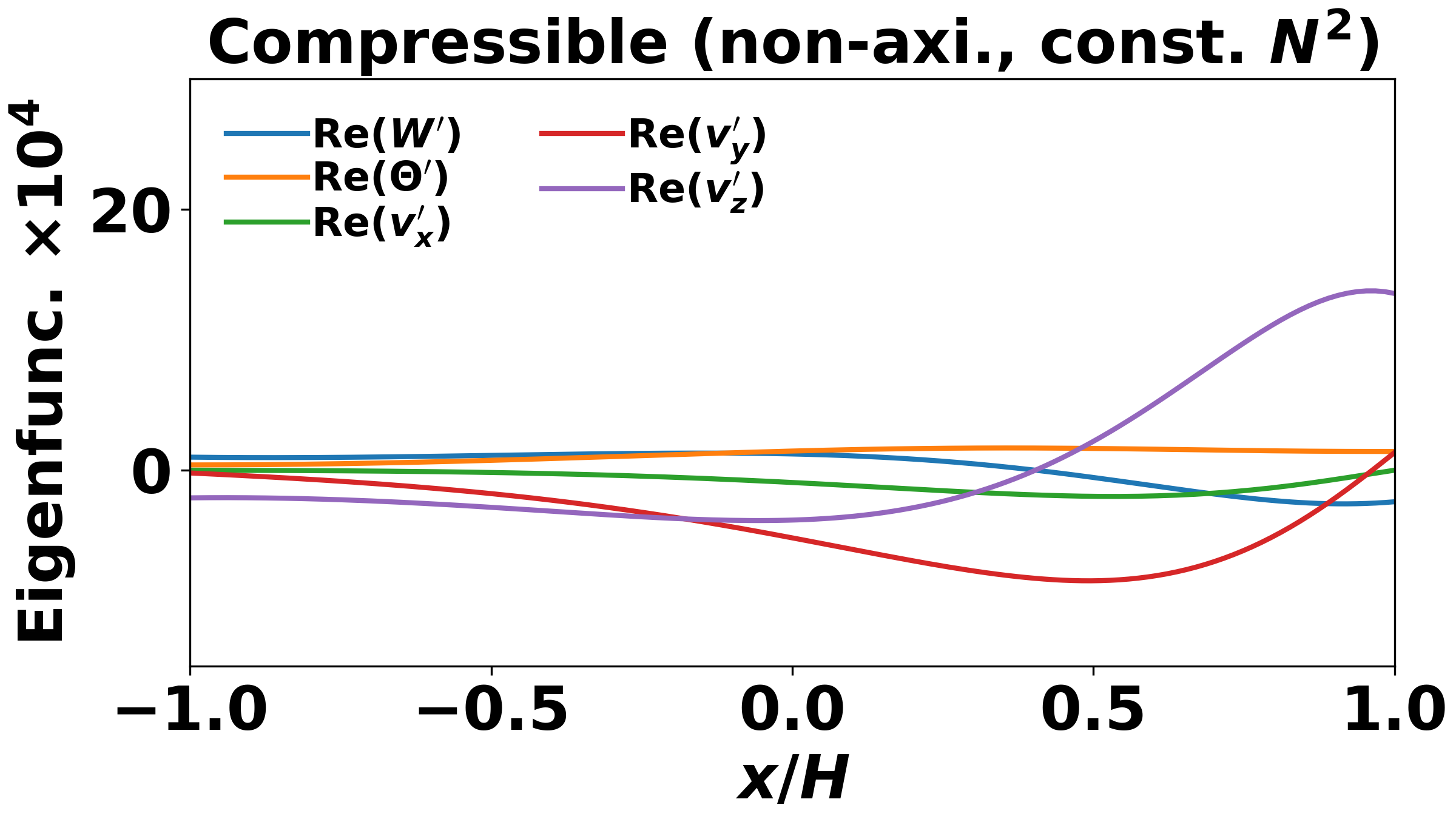}\includegraphics[scale=0.45,clip=true,trim=2cm 0cm 0cm 0cm]{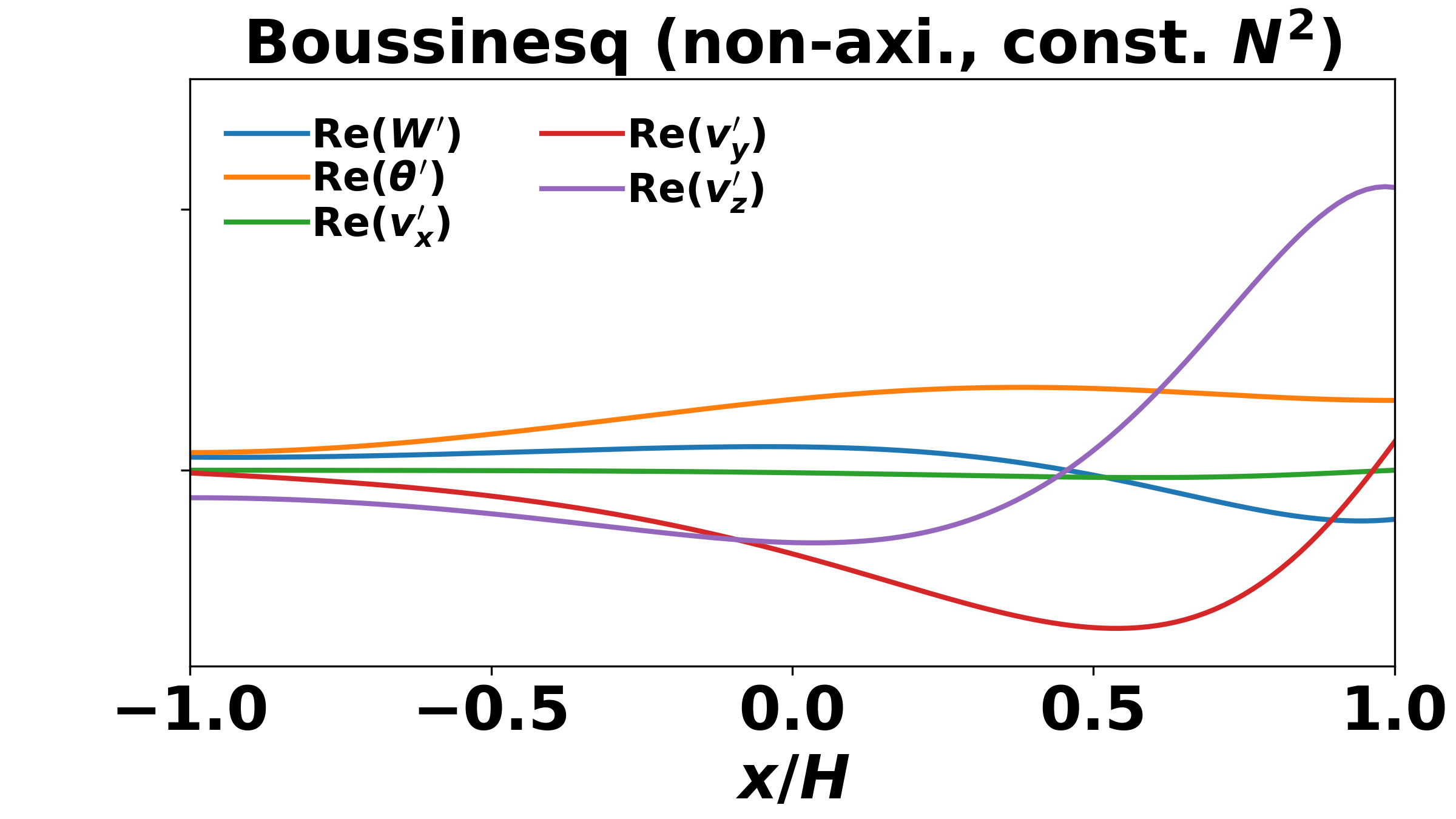}
    \caption{Similar to Fig. \ref{code_test_axi_eigenmodes}, but for the non-axisymmetric code tests with constant $\nrsq$.
    \label{code_test_nonaxi_eigenmodes}}
\end{figure*}

Fig. \ref{code_test_nonaxi_eigenmodes}  compares the real part of the linear eigenfunctions between the compressible and Boussinesq cases, which are again qualitatively similar. The amplitudes in the Boussinesq case are somewhat larger than in the compressible case, though the latter has a slightly larger growth rate (see Table \ref{tab:growth_rates2}). The main difference from the axisymmetric mode is the loss of symmetry about $x=0$, with vertical velocity perturbations maximizing at the outer boundary.

\begin{figure}
    \centering
    \includegraphics[width=\linewidth]{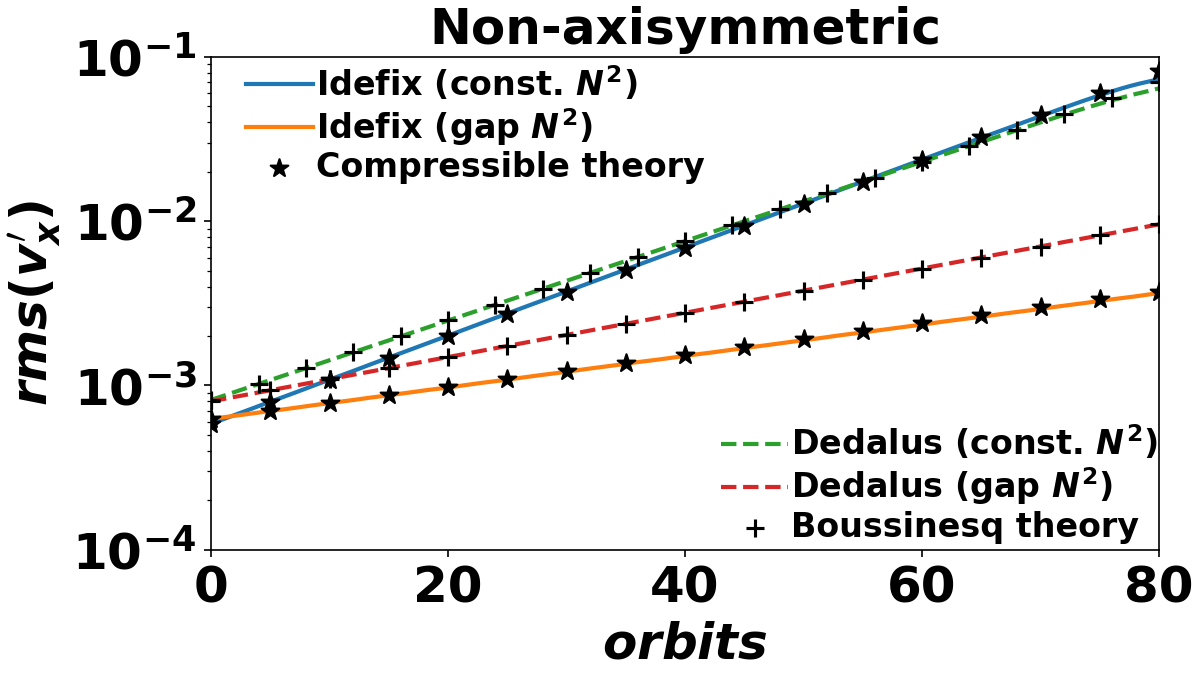}
    \caption{Similar to Fig. \ref{code_test_axi} but for non-axisymmetric code tests.}
    \label{code_test_nonaxi}
\end{figure}

Fig. \ref{code_test_nonaxi} compares the evolution of $\mathrm{RMS}(v_x^\prime)$ as measured in the simulations to that expected from linear theory. We again find a close match between them. The largest discrepancy occurs for the compressible case with a buoyancy gap, but even then, the error is only $\simeq1\%$.

{
\section{Vortex core stress decomposition}\label{app:core_stress}

To trace the origin of the stress measured in the vortex core ($\alpha_\mathrm{core}$), we first decompose velocity deviations $\bm{v}^\prime$ into three components: a mean vortex drift, a coherent linear flow, and residual motions. For this exercise, we focus only on the horizontal velocities and will eventually apply the procedure to the vortex midplane.

We write the velocity deviation as:
\begin{align}
    \bm{v}^\prime = \bm{U} + \mathsf{L}\,\Delta\bm{x} + \tilde{\bm{v}}, \label{app_linear_fit}
\end{align}
where $\bm{U}$ is the mean velocity, $\mathsf{L}$ is a constant $2\times2$ tensor, $\Delta\bm{x} \equiv (x - x_c, y - y_c)$ is the horizontal displacement from the vortex centroid at $(x_c, y_c)$ such that $\avg{\Delta\bm{x}} = 0$. Here, $\avg{\cdot}$ denotes an average over the vortex core, which is identified by inspection. The residual is $\tilde{\bm{v}}$.

We choose $\bm{U}$ and $\mathsf{L}$ to minimize  $\avg{|\tilde{\bm{v}}|^2}$, which gives
\begin{align}
    \bm{U} = \avg{\bm{v}^\prime}, \qquad
    \mathsf{L} = \avg{\bm{v}^\prime\Delta\bm{x}^\mathrm{T}}\,\mathsf{M}^{-1}, \qquad
    \mathsf{M} \equiv \avg{\Delta\bm{x}\,\Delta\bm{x}^\mathrm{T}}.
\end{align}
By construction, $\avg{\tilde{\bm{v}}} = \avg{\tilde{\bm{v}}\,\Delta\bm{x}^\mathrm{T}} = 0$. The core stress then splits as
\begin{align}
    \alpha_\mathrm{core} &= \alpha_\mathrm{core}^\mathrm{(drift)} + \alpha_\mathrm{core}^\mathrm{(coherent)} + \alpha_\mathrm{core}^\mathrm{(residual)},\label{app_split}\\
    \alpha_\mathrm{core}^\mathrm{(drift)} &\equiv \frac{U_xU_y}{c_{s0}^2},\\
    \alpha_\mathrm{core}^\mathrm{(coherent)} &\equiv \frac{\avg{(\mathsf{L}\Delta\bm{x})_x(\mathsf{L}\Delta\bm{x})_y}}{c_{s0}^2},\label{app_coherent}\\
    \alpha_\mathrm{core}^\mathrm{(residual)} &\equiv \frac{\avg{\tilde{v}_x\tilde{v}_y}}{c_{s0}^2}.
\end{align}
The drift contribution stems from the vortex moving as a whole relative to the equilibrium flow; the coherent term is its bulk internal flow; and the residual accounts for internal variations of the bulk flow, non-elliptical distortions, and turbulence.
}

%% file: paper.bbl
\begin{thebibliography}{}
\expandafter\ifx\csname natexlab\endcsname\relax\def\natexlab#1{#1}\fi
\providecommand{\url}[1]{\href{#1}{#1}}
\providecommand{\dodoi}[1]{doi:~\href{http://doi.org/#1}{\nolinkurl{#1}}}
\providecommand{\doeprint}[1]{\href{http://ascl.net/#1}{\nolinkurl{http://ascl.net/#1}}}
\providecommand{\doarXiv}[1]{\href{https://arxiv.org/abs/#1}{\nolinkurl{https://arxiv.org/abs/#1}}}

\bibitem[{P. {Barge} \& J. {Sommeria}(1995){Barge} \& {Sommeria}}]{barge95}
{Barge}, P., \& {Sommeria}, J. 1995, \bibinfo{title}{{Did planet formation
  begin inside persistent gaseous vortices?},} \aap, 295, L1

\bibitem[{A.~J. {Barker} \& H.~N. {Latter}(2015){Barker} \&
  {Latter}}]{barker15}
{Barker}, A.~J., \& {Latter}, H.~N. 2015, \bibinfo{title}{{On the
  vertical-shear instability in astrophysical discs},} \mnras, 450, 21,
  \dodoi{10.1093/mnras/stv640}

\bibitem[{J.~A. {Barranco} {et~al.}(2018){Barranco}, {Pei}, \&
  {Marcus}}]{barranco2018}
{Barranco}, J.~A., {Pei}, S., \& {Marcus}, P.~S. 2018, \bibinfo{title}{{Zombie
  Vortex Instability. III. Persistence with Nonuniform Stratification and
  Radiative Damping},} \apj, 869, 127, \dodoi{10.3847/1538-4357/aaec80}

\bibitem[{C. {Baruteau} {et~al.}(2011){Baruteau}, {Fromang}, {Nelson}, \&
  {Masset}}]{baruteau11c}
{Baruteau}, C., {Fromang}, S., {Nelson}, R.~P., \& {Masset}, F. 2011,
  \bibinfo{title}{{Corotation torques experienced by planets embedded in weakly
  magnetized turbulent discs},} \aap, 533, A84,
  \dodoi{10.1051/0004-6361/201117227}

\bibitem[{K.~J. {Burns} {et~al.}(2020){Burns}, {Vasil}, {Oishi}, {Lecoanet}, \&
  {Brown}}]{burns19}
{Burns}, K.~J., {Vasil}, G.~M., {Oishi}, J.~S., {Lecoanet}, D., \& {Brown},
  B.~P. 2020, \bibinfo{title}{{Dedalus: A flexible framework for numerical
  simulations with spectral methods},} Physical Review Research, 2, 023068,
  \dodoi{10.1103/PhysRevResearch.2.023068}

\bibitem[{E. {Chang} \& A.~N. {Youdin}(2024){Chang} \& {Youdin}}]{chang24}
{Chang}, E., \& {Youdin}, A.~N. 2024, \bibinfo{title}{{``Halfway to Rayleigh''
  and Other Insights into the Rossby Wave Instability},} \apj, 976, 100,
  \dodoi{10.3847/1538-4357/ad81f6}

\bibitem[{M. {de Val-Borro} {et~al.}(2006){de Val-Borro}, {Edgar},
  {Artymowicz}, {Ciecielag}, {Cresswell}, {D'Angelo}, {Delgado-Donate},
  {Dirksen}, {Fromang}, {Gawryszczak}, {Klahr}, {Kley}, {Lyra}, {Masset},
  {Mellema}, {Nelson}, {Paardekooper}, {Peplinski}, {Pierens}, {Plewa}, {Rice},
  {Sch{\"a}fer}, \& {Speith}}]{valborro06}
{de Val-Borro}, M., {Edgar}, R.~G., {Artymowicz}, P., {et~al.} 2006,
  \bibinfo{title}{{A comparative study of disc-planet interaction},} \mnras,
  370, 529, \dodoi{10.1111/j.1365-2966.2006.10488.x}

\bibitem[{J. {Dra{\.z}kowska} {et~al.}(2023){Dra{\.z}kowska}, {Bitsch},
  {Lambrechts}, {Mulders}, {Harsono}, {Vazan}, {Liu}, {Ormel}, {Kretke}, \&
  {Morbidelli}}]{drazkowska23}
{Dra{\.z}kowska}, J., {Bitsch}, B., {Lambrechts}, M., {et~al.} 2023,
  \bibinfo{title}{{Planet Formation Theory in the Era of ALMA and Kepler: from
  Pebbles to Exoplanets},} in Astronomical Society of the Pacific Conference
  Series, Vol. 534, Protostars and Planets VII, ed. S.~{Inutsuka}, Y.~{Aikawa},
  T.~{Muto}, K.~{Tomida}, \& M.~{Tamura}, 717,
  \dodoi{10.48550/arXiv.2203.09759}

\bibitem[{P. {Goldreich} \& D. {Lynden-Bell}(1965){Goldreich} \&
  {Lynden-Bell}}]{goldreich65}
{Goldreich}, P., \& {Lynden-Bell}, D. 1965, \bibinfo{title}{{II. Spiral arms as
  sheared gravitational instabilities},} \mnras, 130, 125

\bibitem[{A. {Johansen} {et~al.}(2014){Johansen}, {Blum}, {Tanaka}, {Ormel},
  {Bizzarro}, \& {Rickman}}]{johansen14}
{Johansen}, A., {Blum}, J., {Tanaka}, H., {et~al.} 2014, \bibinfo{title}{{The
  Multifaceted Planetesimal Formation Process},} Protostars and Planets VI,
  547, \dodoi{10.2458/azu_uapress_9780816531240-ch024}

\bibitem[{S. {Kida}(1981){Kida}}]{kida81}
{Kida}, S. 1981, \bibinfo{title}{{Motion of an elliptic vortex in a uniform
  shear flow},} Journal of the Physical Society of Japan, 50, 3517

\bibitem[{H. {Klahr}(2026){Klahr}}]{klahr26a}
{Klahr}, H. 2026, \bibinfo{title}{{Thermal Baroclinic Instabilities in
  Accretion Disks. I. Combined Dispersion Relation for
  Goldreich─Schubert─Fricke Instability and Convective Overstability in
  Disks around Young Stars},} \apj, 998, 140, \dodoi{10.3847/1538-4357/ae0f9c}

\bibitem[{H. {Klahr} {et~al.}(2026){Klahr}, {Baehr}, \& {Melon
  Fuksman}}]{klahr26b}
{Klahr}, H., {Baehr}, H., \& {Melon Fuksman}, J.~D. 2026,
  \bibinfo{title}{{Thermal Baroclinic Instabilities in Accretion Disks. II.
  Numerical Experiments for the Goldreich─Schubert─Fricke Instability and
  the Convective Overstability in Disks around Young Stars},} \apj, 998, 211,
  \dodoi{10.3847/1538-4357/ae0f9d}

\bibitem[{H. {Klahr} \& A. {Hubbard}(2014){Klahr} \& {Hubbard}}]{klahr14}
{Klahr}, H., \& {Hubbard}, A. 2014, \bibinfo{title}{{Convective Overstability
  in Radially Stratified Accretion Disks under Thermal Relaxation},} \apj, 788,
  21, \dodoi{10.1088/0004-637X/788/1/21}

\bibitem[{H.~N. {Latter}(2016){Latter}}]{latter16}
{Latter}, H.~N. 2016, \bibinfo{title}{{On the convective overstability in
  protoplanetary discs},} \mnras, 455, 2608, \dodoi{10.1093/mnras/stv2449}

\bibitem[{H.~N. {Latter} \& J. {Papaloizou}(2017){Latter} \&
  {Papaloizou}}]{latter17b}
{Latter}, H.~N., \& {Papaloizou}, J. 2017, \bibinfo{title}{{Local models of
  astrophysical discs},} \mnras, 472, 1432, \dodoi{10.1093/mnras/stx2038}

\bibitem[{H.~N. {Latter} \& R. {Rosca}(2017){Latter} \& {Rosca}}]{latter17}
{Latter}, H.~N., \& {Rosca}, R. 2017, \bibinfo{title}{{On dust-gas
  gravitational instabilities in protoplanetary discs},} \mnras, 464, 1923,
  \dodoi{10.1093/mnras/stw2455}

\bibitem[{M. {Lehmann} \& M.-K. {Lin}(2023){Lehmann} \& {Lin}}]{lehmann23}
{Lehmann}, M., \& {Lin}, M.-K. 2023, \bibinfo{title}{{Instabilities in dusty
  non-isothermal protoplanetary discs},} \mnras, 522, 5892,
  \dodoi{10.1093/mnras/stad1349}

\bibitem[{M. {Lehmann} \& M.-K. {Lin}(2024){Lehmann} \& {Lin}}]{lehmann24}
{Lehmann}, M., \& {Lin}, M.-K. 2024, \bibinfo{title}{{Convective Overstability
  in Radially Global Protoplanetary Disks. I. Pure Gas Dynamics},} \apj, 970,
  15, \dodoi{10.3847/1538-4357/ad496c}

\bibitem[{M. {Lehmann} \& M.-K. {Lin}(2025){Lehmann} \& {Lin}}]{lehmann25}
{Lehmann}, M., \& {Lin}, M.-K. 2025, \bibinfo{title}{{Convective Overstability
  in Radially Global Protoplanetary Disks. II. Impact on Planetesimal
  Formation},} \apj, 983, 135, \dodoi{10.3847/1538-4357/adbf06}

\bibitem[{M. {Lehmann} \& M.-K. {Lin}(2026){Lehmann} \& {Lin}}]{lehmann26}
{Lehmann}, M., \& {Lin}, M.-K. 2026,
  \bibinfo{title}{{Planet{\ensuremath{-}}Disk Interactions and the Convective
  Overstability. I. Low-mass Planets},} \apj, 1000, 293,
  \dodoi{10.3847/1538-4357/ae4d15}

\bibitem[{G. {Lesur}(2020){Lesur}}]{lesur20}
{Lesur}, G. 2020, \bibinfo{title}{{Magnetohydrodynamics of protoplanetary
  discs},} arXiv e-prints, arXiv:2007.15967.
\newblock \doarXiv{2007.15967}

\bibitem[{G. {Lesur} \& P.-Y. {Longaretti}(2007){Lesur} \&
  {Longaretti}}]{lesur07}
{Lesur}, G., \& {Longaretti}, P.-Y. 2007, \bibinfo{title}{{Impact of
  dimensionless numbers on the efficiency of magnetorotational instability
  induced turbulent transport},} \mnras, 378, 1471,
  \dodoi{10.1111/j.1365-2966.2007.11888.x}

\bibitem[{G. {Lesur} \& J.~C.~B. {Papaloizou}(2009){Lesur} \&
  {Papaloizou}}]{lesur09b}
{Lesur}, G., \& {Papaloizou}, J.~C.~B. 2009, \bibinfo{title}{{On the stability
  of elliptical vortices in accretion discs},} \aap, 498, 1,
  \dodoi{10.1051/0004-6361/200811577}

\bibitem[{G. {Lesur} \& J.~C.~B. {Papaloizou}(2010){Lesur} \&
  {Papaloizou}}]{lesur10}
{Lesur}, G., \& {Papaloizou}, J.~C.~B. 2010, \bibinfo{title}{{The subcritical
  baroclinic instability in local accretion disc models},} \aap, 513, A60,
  \dodoi{10.1051/0004-6361/200913594}

\bibitem[{G. {Lesur} {et~al.}(2023){Lesur}, {Flock}, {Ercolano}, {Lin}, {Yang},
  {Barranco}, {Benitez-Llambay}, {Goodman}, {Johansen}, {Klahr}, {Laibe},
  {Lyra}, {Marcus}, {Nelson}, {Squire}, {Simon}, {Turner}, {Umurhan}, \&
  {Youdin}}]{lesur23}
{Lesur}, G., {Flock}, M., {Ercolano}, B., {et~al.} 2023,
  \bibinfo{title}{{Hydro-, Magnetohydro-, and Dust-Gas Dynamics of
  Protoplanetary Disks},} in Astronomical Society of the Pacific Conference
  Series, Vol. 534, Protostars and Planets VII, ed. S.~{Inutsuka}, Y.~{Aikawa},
  T.~{Muto}, K.~{Tomida}, \& M.~{Tamura}, 465

\bibitem[{G.~R.~J. {Lesur} {et~al.}(2023){Lesur}, {Baghdadi},
  {Wafflard-Fernandez}, {Mauxion}, {Robert}, \& {Van den Bossche}}]{lesur23b}
{Lesur}, G.~R.~J., {Baghdadi}, S., {Wafflard-Fernandez}, G., {et~al.} 2023,
  \bibinfo{title}{{IDEFIX: A versatile performance-portable Godunov code for
  astrophysical flows},} \aap, 677, A9, \dodoi{10.1051/0004-6361/202346005}

\bibitem[{H. {Li} {et~al.}(2000){Li}, {Finn}, {Lovelace}, \& {Colgate}}]{li00}
{Li}, H., {Finn}, J.~M., {Lovelace}, R.~V.~E., \& {Colgate}, S.~A. 2000,
  \bibinfo{title}{{Rossby Wave Instability of Thin Accretion Disks. II.
  Detailed Linear Theory},} \apj, 533, 1023, \dodoi{10.1086/308693}

\bibitem[{H. {Li} {et~al.}(2009){Li}, {Lubow}, {Li}, \& {Lin}}]{li09}
{Li}, H., {Lubow}, S.~H., {Li}, S., \& {Lin}, D.~N.~C. 2009,
  \bibinfo{title}{{Type I Planet Migration in Nearly Laminar Disks},} \apjl,
  690, L52, \dodoi{10.1088/0004-637X/690/1/L52}

\bibitem[{J. {Lim} {et~al.}(2025){Lim}, {Simon}, {Li}, {Carrera}, {Baronett},
  {Youdin}, {Lyra}, \& {Yang}}]{lim25}
{Lim}, J., {Simon}, J.~B., {Li}, R., {et~al.} 2025, \bibinfo{title}{{Probing
  Conditions for Strong Clumping by the Streaming Instability: Small Dust
  Grains and Low Dust-to-gas Density Ratio},} \apj, 981, 160,
  \dodoi{10.3847/1538-4357/adb311}

\bibitem[{M.-K. {Lin} \& M. {Lehmann}(2025){Lin} \& {Lehmann}}]{lin25}
{Lin}, M.-K., \& {Lehmann}, M. 2025, \bibinfo{title}{{Dust Dynamics in Radially
  Convective Regions of Protoplanetary Disks},} \apj, 980, 94,
  \dodoi{10.3847/1538-4357/adabe6}

\bibitem[{M.-K. {Lin} \& J.~C.~B. {Papaloizou}(2010){Lin} \&
  {Papaloizou}}]{lin10}
{Lin}, M.-K., \& {Papaloizou}, J.~C.~B. 2010, \bibinfo{title}{{Type III
  migration in a low-viscosity disc},} \mnras, 405, 1473,
  \dodoi{10.1111/j.1365-2966.2010.16560.x}

\bibitem[{M.-K. {Lin} \& A. {Pierens}(2018){Lin} \& {Pierens}}]{lin18}
{Lin}, M.-K., \& {Pierens}, A. 2018, \bibinfo{title}{{Vortex survival in 3D
  self-gravitating accretion discs},} \mnras, 478, 575,
  \dodoi{10.1093/mnras/sty947}

\bibitem[{M.-K. {Lin} \& A.~N. {Youdin}(2015){Lin} \& {Youdin}}]{lin15}
{Lin}, M.-K., \& {Youdin}, A.~N. 2015, \bibinfo{title}{{Cooling Requirements
  for the Vertical Shear Instability in Protoplanetary Disks},} \apj, 811, 17,
  \dodoi{10.1088/0004-637X/811/1/17}

\bibitem[{R.~V.~E. {Lovelace} {et~al.}(1999){Lovelace}, {Li}, {Colgate}, \&
  {Nelson}}]{lovelace99}
{Lovelace}, R.~V.~E., {Li}, H., {Colgate}, S.~A., \& {Nelson}, A.~F. 1999,
  \bibinfo{title}{{Rossby Wave Instability of Keplerian Accretion Disks},}
  \apj, 513, 805, \dodoi{10.1086/306900}

\bibitem[{W. {Lyra}(2014){Lyra}}]{lyra14}
{Lyra}, W. 2014, \bibinfo{title}{{Convective Overstability in Accretion Disks:
  Three-dimensional Linear Analysis and Nonlinear Saturation},} \apj, 789, 77,
  \dodoi{10.1088/0004-637X/789/1/77}

\bibitem[{W. {Lyra} \& H. {Klahr}(2011){Lyra} \& {Klahr}}]{lyra11}
{Lyra}, W., \& {Klahr}, H. 2011, \bibinfo{title}{{The baroclinic instability in
  the context of layered accretion. Self-sustained vortices and their magnetic
  stability in local compressible unstratified models of protoplanetary
  disks},} \aap, 527, A138, \dodoi{10.1051/0004-6361/201015568}

\bibitem[{W. {Lyra} \& M.-K. {Lin}(2013){Lyra} \& {Lin}}]{lyra13}
{Lyra}, W., \& {Lin}, M.-K. 2013, \bibinfo{title}{{Steady State Dust
  Distributions in Disk Vortices: Observational Predictions and Applications to
  Transitional Disks},} \apj, 775, 17, \dodoi{10.1088/0004-637X/775/1/17}

\bibitem[{W. {Lyra} \& O.~M. {Umurhan}(2019){Lyra} \& {Umurhan}}]{lyra19}
{Lyra}, W., \& {Umurhan}, O.~M. 2019, \bibinfo{title}{{The Initial Conditions
  for Planet Formation: Turbulence Driven by Hydrodynamical Instabilities in
  Disks around Young Stars},} \pasp, 131, 072001,
  \dodoi{10.1088/1538-3873/aaf5ff}

\bibitem[{W. {Lyra} {et~al.}(2024){Lyra}, {Yang}, {Simon}, {Umurhan}, \&
  {Youdin}}]{lyra24}
{Lyra}, W., {Yang}, C.-C., {Simon}, J.~B., {Umurhan}, O.~M., \& {Youdin}, A.~N.
  2024, \bibinfo{title}{{Rapid Protoplanet Formation in Vortices:
  Three-dimensional Local Simulations with Self-gravity},} \apjl, 970, L19,
  \dodoi{10.3847/2041-8213/ad5af6}

\bibitem[{P.~S. {Marcus} {et~al.}(2015){Marcus}, {Pei}, {Jiang}, {Barranco},
  {Hassanzadeh}, \& {Lecoanet}}]{marcus15}
{Marcus}, P.~S., {Pei}, S., {Jiang}, C.-H., {et~al.} 2015,
  \bibinfo{title}{{Zombie Vortex Instability. I. A Purely Hydrodynamic
  Instability to Resurrect the Dead Zones of Protoplanetary Disks},} \apj, 808,
  87, \dodoi{10.1088/0004-637X/808/1/87}

\bibitem[{P.~S. {Marcus} {et~al.}(2013){Marcus}, {Pei}, {Jiang}, \&
  {Hassanzadeh}}]{marcus13}
{Marcus}, P.~S., {Pei}, S., {Jiang}, C.-H., \& {Hassanzadeh}, P. 2013,
  \bibinfo{title}{{Three-Dimensional Vortices Generated by Self-Replication in
  Stably Stratified Rotating Shear Flows},} Physical Review Letters, 111,
  084501, \dodoi{10.1103/PhysRevLett.111.084501}

\bibitem[{C.~P. {McNally} {et~al.}(2019){McNally}, {Nelson}, {Paardekooper}, \&
  {Ben{\'\i}tez-Llambay}}]{mcnally19}
{McNally}, C.~P., {Nelson}, R.~P., {Paardekooper}, S.-J., \&
  {Ben{\'\i}tez-Llambay}, P. 2019, \bibinfo{title}{{Migrating super-Earths in
  low-viscosity discs: unveiling the roles of feedback, vortices, and laminar
  accretion flows},} \mnras, 484, 728, \dodoi{10.1093/mnras/stz023}

\bibitem[{R.~P. {Nelson} {et~al.}(2013){Nelson}, {Gressel}, \&
  {Umurhan}}]{nelson13}
{Nelson}, R.~P., {Gressel}, O., \& {Umurhan}, O.~M. 2013,
  \bibinfo{title}{{Linear and non-linear evolution of the vertical shear
  instability in accretion discs},} \mnras, 435, 2610,
  \dodoi{10.1093/mnras/stt1475}

\bibitem[{R.~P. {Nelson} \& J.~C.~B. {Papaloizou}(2004){Nelson} \&
  {Papaloizou}}]{nelson04}
{Nelson}, R.~P., \& {Papaloizou}, J.~C.~B. 2004, \bibinfo{title}{{The
  interaction of giant planets with a disc with MHD turbulence - IV. Migration
  rates of embedded protoplanets},} \mnras, 350, 849,
  \dodoi{10.1111/j.1365-2966.2004.07406.x}

\bibitem[{T. {Ono} {et~al.}(2016){Ono}, {Muto}, {Takeuchi}, \&
  {Nomura}}]{ono16}
{Ono}, T., {Muto}, T., {Takeuchi}, T., \& {Nomura}, H. 2016,
  \bibinfo{title}{{Parametric Study of the Rossby Wave Instability in a
  Two-dimensional Barotropic Disk},} \apj, 823, 84,
  \dodoi{10.3847/0004-637X/823/2/84}

\bibitem[{S. {Paardekooper} {et~al.}(2023){Paardekooper}, {Dong}, {Duffell},
  {Fung}, {Masset}, {Ogilvie}, \& {Tanaka}}]{paardekooper23}
{Paardekooper}, S., {Dong}, R., {Duffell}, P., {et~al.} 2023,
  \bibinfo{title}{{Planet-Disk Interactions and Orbital Evolution},} in
  Astronomical Society of the Pacific Conference Series, Vol. 534, Protostars
  and Planets VII, ed. S.~{Inutsuka}, Y.~{Aikawa}, T.~{Muto}, K.~{Tomida}, \&
  M.~{Tamura}, 685, \dodoi{10.48550/arXiv.2203.09595}

\bibitem[{S. {Paardekooper} {et~al.}(2010){Paardekooper}, {Lesur}, \&
  {Papaloizou}}]{paardekooper10}
{Paardekooper}, S., {Lesur}, G., \& {Papaloizou}, J.~C.~B. 2010,
  \bibinfo{title}{{\phantom{z}Vortex Migration in Protoplanetary Disks},} \apj,
  725, 146, \dodoi{10.1088/0004-637X/725/1/146}

\bibitem[{M.~R. {Petersen} {et~al.}(2007{\natexlab{a}}){Petersen}, {Julien}, \&
  {Stewart}}]{peterson07a}
{Petersen}, M.~R., {Julien}, K., \& {Stewart}, G.~R. 2007{\natexlab{a}},
  \bibinfo{title}{{Baroclinic Vorticity Production in Protoplanetary Disks. I.
  Vortex Formation},} \apj, 658, 1236, \dodoi{10.1086/511513}

\bibitem[{M.~R. {Petersen} {et~al.}(2007{\natexlab{b}}){Petersen}, {Stewart},
  \& {Julien}}]{peterson07b}
{Petersen}, M.~R., {Stewart}, G.~R., \& {Julien}, K. 2007{\natexlab{b}},
  \bibinfo{title}{{Baroclinic Vorticity Production in Protoplanetary Disks. II.
  Vortex Growth and Longevity},} \apj, 658, 1252, \dodoi{10.1086/511523}

\bibitem[{J.~E. {Pringle}(1981){Pringle}}]{pringle81}
{Pringle}, J.~E. 1981, \bibinfo{title}{{Accretion discs in astrophysics},}
  \araa, 19, 137, \dodoi{10.1146/annurev.aa.19.090181.001033}

\bibitem[{N. Raettig {et~al.}(2015)Raettig, Klahr, \& Lyra}]{raettig15}
Raettig, N., Klahr, H., \& Lyra, W. 2015, \bibinfo{title}{Particle Trapping and
  Streaming Instability in Vortices in Protoplanetary Disks,} \apj, 804, 35.
\newblock \url{http://stacks.iop.org/0004-637X/804/i=1/a=35}

\bibitem[{N. {Raettig} {et~al.}(2013){Raettig}, {Lyra}, \& {Klahr}}]{raettig13}
{Raettig}, N., {Lyra}, W., \& {Klahr}, H. 2013, \bibinfo{title}{{A Parameter
  Study for Baroclinic Vortex Amplification},} \apj, 765, 115,
  \dodoi{10.1088/0004-637X/765/2/115}

\bibitem[{N. {Raettig} {et~al.}(2021){Raettig}, {Lyra}, \& {Klahr}}]{raettig21}
{Raettig}, N., {Lyra}, W., \& {Klahr}, H. 2021, \bibinfo{title}{{Pebble
  Trapping in Vortices: Three-dimensional Simulations},} \apj, 913, 92,
  \dodoi{10.3847/1538-4357/abf739}

\bibitem[{A.~D. {Railton} \& J.~C.~B. {Papaloizou}(2014){Railton} \&
  {Papaloizou}}]{railton14}
{Railton}, A.~D., \& {Papaloizou}, J.~C.~B. 2014, \bibinfo{title}{{On the local
  stability of vortices in differentially rotating discs},} \mnras, 445, 4409,
  \dodoi{10.1093/mnras/stu2060}

\bibitem[{N.~I. {Shakura} \& R.~A. {Sunyaev}(1973){Shakura} \&
  {Sunyaev}}]{shakura73}
{Shakura}, N.~I., \& {Sunyaev}, R.~A. 1973, \bibinfo{title}{{Black holes in
  binary systems. Observational appearance.},} \aap, 24, 337

\bibitem[{R.~J. {Teed} \& H.~N. {Latter}(2021){Teed} \& {Latter}}]{teed21}
{Teed}, R.~J., \& {Latter}, H.~N. 2021, \bibinfo{title}{{Axisymmetric
  simulations of the convective overstability in protoplanetary discs},}
  \mnras, 507, 5523, \dodoi{10.1093/mnras/stab2311}

\bibitem[{R.~J. {Teed} \& H.~N. {Latter}(2025){Teed} \& {Latter}}]{teed25}
{Teed}, R.~J., \& {Latter}, H.~N. 2025, \bibinfo{title}{{Local
  three-dimensional simulations of the convective overstability in
  protoplanetary discs},} \mnras, 542, 456, \dodoi{10.1093/mnras/staf1239}

\bibitem[{Y. {Wu} {et~al.}(2024){Wu}, {Chen}, \& {Lin}}]{wu24b}
{Wu}, Y., {Chen}, Y.-X., \& {Lin}, D. N.~C. 2024, \bibinfo{title}{{Chaotic Type
  I migration in turbulent discs},} \mnras, 528, L127,
  \dodoi{10.1093/mnrasl/slad183}

\end{thebibliography}
